\documentclass[11pt,a4paper]{article}
\usepackage[margin=25mm,top=26mm,bottom=26mm,headheight=14pt,headsep=14pt,footskip=28pt]{geometry}
\usepackage{amsmath,amsfonts,amsthm,mathptmx}
\usepackage{booktabs,graphicx}
\usepackage{microtype}
\usepackage[round,authoryear]{natbib}
\usepackage{caption}
\usepackage{fancyhdr}
\usepackage{titlesec}
\usepackage{xcolor,xurl}
\definecolor{ink}{RGB}{25,62,88}
\usepackage[unicode,bookmarksnumbered,linktoc=all,colorlinks,linkcolor=ink,citecolor=ink,urlcolor=ink]{hyperref}
\hypersetup{pdftitle={Consistent regression involving random effects without retaining individual records},
  pdfauthor={Takahiro Hoshino}, pdfsubject={Regression involving random effects}}
\titleformat{\section}{\large\bfseries\color{ink}}{\thesection}{.75em}{}
\titleformat{\subsection}{\normalsize\bfseries}{\thesubsection}{.75em}{}
\titlespacing*{\section}{0pt}{15pt plus 2pt minus 2pt}{5pt}
\titlespacing*{\subsection}{0pt}{11pt plus 2pt minus 1pt}{4pt}
\newtheorem{theorem}{Theorem}
\newtheorem{proposition}{Proposition}
\newcommand{\E}{\mathrm E}
\newcommand{\V}{\mathrm{var}}
\newcommand{\tp}{\mathrm{\scriptscriptstyle T}}
\newcommand{\D}{\mathcal D}
\newcommand{\R}{\mathbb R}
\newcommand{\Gm}{\Gamma}
\newcommand{\one}{\mathbf 1}
\AtBeginDocument{\lefthyphenmin=3\relax\righthyphenmin=3\relax\emergencystretch=1em}

\renewenvironment{abstract}{\par\bigskip\noindent\textbf{\color{ink}Abstract}\par\smallskip\noindent}{\par}
\newenvironment{keywords}{\par\medskip\small\noindent\textbf{Keywords.} }{\par}
\providecommand{\theHtheorem}{\arabic{theorem}}
\providecommand{\theHproposition}{\arabic{proposition}}
\newcommand{\paperheading}{Consistent regression involving random effects\\without retaining individual records}
\begin{document}
\thispagestyle{plain}
\pdfbookmark[1]{Abstract}{summary}
\begin{center}
{\fontsize{19}{22}\selectfont\bfseries\paperheading\par}
\vspace{10pt}
{\large Takahiro Hoshino\par}
\vspace{4pt}
{\small Faculty of Economics, Keio University, 2-15-45 Mita, Minato-ku, Tokyo 108-8345, Japan\\
\href{mailto:hoshino@econ.keio.ac.jp}{hoshino@econ.keio.ac.jp}\par}
\end{center}
\begin{abstract}
With few individuals per cluster, treating predicted random effects as observations in a subsequent regression can yield inconsistent coefficient estimates even as the number of clusters grows. We develop consistent, asymptotically normal estimators for polynomial regressions of one random effect on others and on cluster characteristics without requiring cluster sizes to grow. We show which cluster summaries to save alongside predicted random effects to incorporate new cluster characteristics without retaining or sharing individual records. The joint distribution of random effects may vary freely with cluster characteristics. Under known sampling and reporting rules and suitable support conditions, we show that identifying any fixed nonzero linear combination of coefficients requires the same joint moments of random effects and cluster characteristics as identifying all coefficients. For conditionally independent responses with linear means and otherwise unrestricted distributions, we characterize the covariate designs for which weighted products of responses from distinct individuals within clusters estimate these moments without bias. The regression can thus be estimated consistently even when the joint distribution of random effects is unidentified. Consider regressing each random slope on cluster characteristics and a polynomial in the random intercept. When designs in general position may depend on random effects, the minimum cluster size for identifying all these regressions equals the number of individual covariates plus twice the polynomial degree. For binary generalized linear mixed models with logit or probit links, we determine how many observations are needed at each covariate value under restrictions on the intercept distribution, conditional slope means and residual distributions.
\end{abstract}
\begin{keywords}
Aggregate data; Clustered data; Cross-level interaction; Empirical Bayes; Generalized linear mixed model; Identification; Polynomial regression; Random coefficient model.
\end{keywords}
\section{Introduction}

A mixed model allows regression coefficients to vary across clusters. What explains this variation? In a Brazilian study of term births, mean birthweight was higher for caesarean than for vaginal deliveries \citep{murta}. We ask whether this difference varies with annual delivery volume among hospitals with the same underlying mean birthweight for vaginal deliveries. For a given month, each hospital is a cluster and mode of delivery is the individual covariate. The mean of the hospital's birthweight distribution for vaginal deliveries is the random intercept. The difference between the caesarean and vaginal means is the random slope. We regress this slope on the intercept and log hospital volume. More generally, we regress one random effect on other random effects and cluster characteristics.

When the question is specified in advance, investigators can fit the regression jointly with the model for individual responses by maximum likelihood. In a study of communication training, \citet{curtis} allowed for clustering by trainee and clinician evaluator. They regressed the trainee-specific change in ratings between study periods on training assignment. A cluster characteristic may, however, become available only after the original analysis. Consent agreements or confidentiality requirements may preclude pooling individual records, and large datasets can be costly to retain or transfer. If the records are no longer accessible, the summaries saved by each cluster may be insufficient to evaluate the joint likelihood.

Investigators may instead use predicted random effects, such as empirical Bayes estimates of posterior means, in a subsequent regression \citep{shang}. With few observations per cluster, treating predictions as observed variables can yield inconsistent coefficient estimates even as the number of clusters grows \citep[see, for example,][eq.~(14)]{sikorska}. Regressing a random slope on a random intercept requires the expectation of their product. Even under the true model, the posterior expectation of this product equals the product of the posterior means plus the posterior covariance. Multiplying the predictions alone omits the covariance, whose expectation need not vanish as more small clusters are sampled.

Previous work has examined random slopes as predictors \citep{humberg} and corrections for measurement error in empirical Bayes predictions \citep{lai}. A related problem arises when estimated factor scores enter a regression. For continuous indicators, \citet{hb} estimated the covariance matrix of the latent factors using model-based covariances within each measurement model and covariances of Bartlett factor scores across models.

In the birthweight example, suppose we use the two sample means to estimate the intercept and slope. For linear adjustment, where the vaginal mean enters to the first power, it suffices to remove the sampling error contributions to the variance of the vaginal sample mean and its covariance with the estimated difference. Quadratic adjustment also includes the square of the vaginal mean and requires moments of the random intercept up to order four. Which summaries should investigators retain? Can a single coefficient be identified from fewer moments than the full regression?

We develop a new estimation method that recovers the moments in the population normal equations directly from cluster summaries. Suppose that, given the cluster's covariates, random coefficients and response distributions, the responses are independent with means linear in the individual covariates. When two individuals have the same conditional mean, the product of their responses estimates its square without bias. We use products over distinct individuals to construct unbiased estimating equations, average the equations across clusters and solve them once. Under regularity conditions the estimators are consistent and asymptotically normal as the number of clusters grows, even when each cluster remains small.

Our target is a least-squares projection on polynomials in the other random effects and cluster characteristics. The joint distribution of the random effects may vary freely with those characteristics. We assume known sampling and reporting rules, which specify how observations are drawn and converted into summaries for any given cluster state (\S\,2.1). Under suitable support, rank and moment conditions, we show that identifying any fixed nonzero linear combination of coefficients requires exactly the same joint moments as identifying all the coefficients. These moments can identify the regression even when the distribution of the random effects is unidentified.

For the linear mean model above, we characterize the configurations of individual covariate values within a cluster, or covariate designs, that identify the required moments under otherwise unrestricted response distributions. With $p$ individual covariates, a design is in general position if any $p+1$ rows of the design matrix including the intercept are linearly independent. Consider regressing each random slope on cluster characteristics and a polynomial of degree $d$ in the random intercept, allowing the linear term to interact with the characteristics. When designs in general position may depend on the random coefficients, $p+2d$ individuals per cluster are necessary and sufficient to identify all $p$ regressions. For binary generalized linear mixed models with logit or probit links, we derive the numbers needed at each covariate value under restrictions on the intercept distribution, conditional slope means and residual distributions.

We illustrate the method with Brazilian birth records. Hospitals can compute summaries locally and link them to volume later. From totals across hospitals, an analyst can estimate how the fitted birthweight difference changes when volume doubles, holding the mean for vaginal deliveries fixed, and obtain a standard error. The analyst needs neither patient records nor hospital-specific tables.

\section{Regression involving random effects}
\subsection{The population regression}

Consider a cluster of $n$ individuals with cluster characteristics $Z$. For individual $i=1,\ldots,n$, let $Y_i$ be the response, $x_i\in\R^p$ the vector of individual covariates and $w_i^\tp=(1,x_i^\tp)$ the corresponding row of the design matrix $X$. Superscript $\tp$ denotes transposition. The cluster state $s$ comprises $X,Z$, the unobserved random coefficients $b=(A,B^\tp)^\tp$ and the conditional response distributions. The intercept $A$ and slopes $B$ are the cluster's coefficients, including any fixed effects. We use a common covariate origin so that $A$ refers to the same $x=0$ in every cluster. In the linear mean model the responses are independent given $s$, with
\[
 \E(Y_i\mid s)=w_i^\tp b=A+x_i^\tp B.
\]
Section 4.5 allows serial dependence. Cluster size and covariate composition may depend arbitrarily on $b,Z$. We weight clusters equally, since weighting by size or precision can change the population regression.

We regress one linear combination $V=h^\tp b$ of the random coefficients on other combinations $U=Cb$ and on $Z$. The rows of $C$ and $h^\tp$ are jointly linearly independent. Let $r=r(U,Z)$ be a column of linearly independent polynomials in $U,Z$ including the constant 1. Assume finite second moments of $r,V$ and write $\Gm=\E(rr^\tp)>0$, where $>0$ denotes positive definiteness. The population least-squares coefficient vector of $V$ on $r$ is $\theta=\Gm^{-1}\E(rV)$. Defining $\theta$ by projection allows $\E(V\mid U,Z)$ to be nonpolynomial.

For the regression of each slope $V=B_j$ on $U=A$ and $Z$, adjustment of degree $d\ge1$ includes powers of $A$ through degree $d$. We allow the coefficient of $A$ to vary linearly with $Z$ and use
\[
 r_d=(1,Z^\tp,A,AZ^\tp,A^2,\ldots,A^d)^\tp,\qquad
 \Theta_d=\Gm_d^{-1}\E(r_dB^\tp),\quad \Gm_d=\E(r_dr_d^\tp)>0.
\]
For linear adjustment, $r_1=(1,Z^\tp,A,AZ^\tp)^\tp$. Write $\theta_d$ for column $j$ of $\Theta_d$ and $\delta_{kj},\eta_{kj}$ for its coefficients of $Z_k,AZ_k$. At $A=a$, increasing $Z_k$ by one unit with the other characteristics fixed changes the fitted slope of $x_j$ by $\delta_{kj}+a\eta_{kj}$. We call this change the cross-level interaction at $a$ between $x_j$ and $Z_k$. It describes an association. In three family intervention trials, \citet{perrino} included an interaction between the latent initial symptom score and treatment assignment to examine whether the treatment difference in symptom slopes varied with the initial score.

A binary individual covariate defines two strata within a cluster. The reference stratum has $N\ge1$ individuals with $x=0$ and the comparison stratum has $M\ge1$ with $x=1$. Each cluster has its own pair $P=(P_0,P_1)$ of response distributions. Given $P,Z,N,M$, responses are independent with distribution $P_x$ in stratum $x$. Define
\begin{equation}\label{level}
 A=\int y\,\mathrm dP_0(y),\qquad H=\int y\,\mathrm dP_1(y),\qquad B=H-A .
\end{equation}
In the birthweight example, $A$ and $H$ are the underlying mean birthweights for vaginal and caesarean deliveries in a given hospital and month. For scalar $Z$ and quadratic adjustment we abbreviate the projection to
\begin{equation}\label{proj}
 r=(1,Z,A,ZA,A^2)^\tp,\quad
 \theta=(\alpha,\delta,\beta,\eta,\gamma)^\tp
   =\Gm^{-1}\E(rB),\qquad \Gm=\E(rr^\tp)>0 .
\end{equation}
The cross-level interaction at $A=a$ is $\delta+\eta a$. Subtracting $a$ from every response replaces $A$ by $A-a$ and leaves $B$ unchanged. In the regression using this centred intercept, the coefficient of $Z$ is therefore $\delta+\eta a$. If $\E(B\mid A,Z)=r^\tp\theta$, the interaction is also the coefficient of $xZ$ in $\E(A+Bx\mid A=a,Z)$. Its derivative with respect to $a$ is $\eta$. At a common $a$, the term $\gamma a^2$ cancels when we subtract the fitted slopes at two values of $Z$. Omitting $A^2$ can nevertheless change both $\delta$ and $\eta$. For binary $Z$, linear adjustment fits a separate line of $B$ on $A$ in each category. Since $H=B+A$, regressing $H$ in place of $B$ adds one to $\beta$ and leaves all other coefficients unchanged under either adjustment.

\subsection{Errors in sample means and sign reversal with posterior means}

Write $\bar Y_x$ for the sample mean in stratum $x$ and $\sigma_0^2$ for the variance under $P_0$. When $A$ is absent from the regressors, it suffices to regress $\bar Y_1-\bar Y_0$ on $Z$ with an intercept. The difference estimates $B$ without bias given $(P,Z,N,M)$. When we substitute $\bar Y_0$ for $A$ and $\bar Y_1-\bar Y_0$ for $B$, the reference sample mean enters the regressor and response with opposite signs. The errors $\bar Y_0-A$ and $\bar Y_1-\bar Y_0-B$ have conditional covariance $-\sigma_0^2/N$. Substitution therefore generally biases the regression.

For linear adjustment it suffices to correct this covariance and the sampling variance of $\bar Y_0$. For $N\ge2$, let $\hat v_0=s_0^2/N$, where $s_0^2$ is the unbiased sample variance in the reference stratum. In the normal equations replace $\bar Y_0^2$ by $\bar Y_0^2-\hat v_0$ and $\bar Y_0(\bar Y_1-\bar Y_0)$ by $\bar Y_0(\bar Y_1-\bar Y_0)+\hat v_0$, multiplying each corrected term by the same factors of $Z$ as the original term. For binary $Z$, the correction of \citet{deeb} with equal weights within each category gives the same slope of $B$ on $A$ in each category as this procedure whenever the equations are nonsingular (\S\,S6.2).

Quadratic adjustment also requires the third and fourth moments of $A$. For example, the normal equation for the regressor $A^2$ with response $H$ is
\[
 \E(A^2H)=\alpha\E(A^2)+\delta\E(ZA^2)+(1+\beta)\E(A^3)+\eta\E(ZA^3)+\gamma\E(A^4).
\]

With binary $Z$, quadratic adjustment fits one curve of $B$ against $A$ in each category. Substituting posterior means computed under the true model can reverse the sign of the difference between these curves. Take Bernoulli outcomes, $N=4$, $M=1$ and $\Pr(Z=1)=1/2$. Let $A$ be uniform on $(0,1)$ given $Z=0$ and beta with parameters $(3,3)$ given $Z=1$. Put $H=0.1+0.8A^2+0.005Z$. For the two samples and $Z$, denoted by $\mathcal O$, set $\hat A=\E(A\mid\mathcal O)$. Then
\[
 \E(H\mid\mathcal O)=0.1+0.8\hat A^2+0.005Z+0.8\V(A\mid\mathcal O).
\]
In the population regression of $\E(H\mid\mathcal O)-\hat A$ on $1,Z,\hat A,Z\hat A,\hat A^2$, the response contains $0.8\V(A\mid\mathcal O)$ but the regressors omit it. Projecting this term on the regressors adds nonzero contributions to the coefficients $0.005$ of $Z$ and $0$ of $Z\hat A$. At any common intercept value $a\in(0,1)$, the true difference in success probabilities between the comparison and reference strata is 0.5 percentage points greater in category 1 than in category 0. Evaluated at the same argument $a$, the two curves fitted to posterior means give a negative difference (category 1 minus category 0) throughout $(0,1)$, equal to $-0.003556$ at $a=1/2$ (\S\,S2.3). Section 3.4 recovers the true difference of $0.005$ from the same distribution of success counts and $Z$.

Now replace $H$ by $H+0.05\xi$, where $\xi$ is independent of $(A,Z)$ and takes the values $-1$ and $1$ with equal probability. The conditional variance of $B$ given $A,Z$ rises from zero to $0.0025$. With one comparison individual, the distribution of the success counts depends on $H$ only through $\E(H\mid A,Z)$, which is unchanged. The populations before and after the perturbation thus agree on all $2\times5\times2=20$ probabilities for $Z$ and the two success counts. The posterior mean of $H$ can nevertheless differ between populations. The joint law of the random coefficients is unidentified, yet these probabilities identify every coefficient in (\ref{proj}).

\subsection{What the group means retain}

For general outcomes we can recover higher moments by randomly dividing the reference stratum into groups and reporting their means. Take the stratum sizes $N,M>0$ to be common across clusters. A partition $m=(m_1,\ldots,m_R)$ lists the sizes of $R=R(m)$ nonempty reference groups in a prespecified order, with $\sum_{j=1}^R m_j=N$. We call a partition into two groups a split. From the set $\D$ of permitted partitions each cluster draws $m$ with known probability $\pi_m>0$, independently of $(P,Z)$ and the outcomes. It then allocates individuals uniformly at random to groups of these sizes. The report consists of $m$, the group means $L_1,\ldots,L_R$, $\bar Y_1$ and the stratum sizes, for later linkage to $Z$. For a split, suppose the saved predictions of the random effects and the fitted prediction rule yield both stratum sample means. Given $N,M$, the group sizes and $L_1-L_2$ then suffice to reconstruct the rest of the report (\S\,4.2).

A target is identified if it agrees for any two populations with the same joint law of the report and $Z$. For these grouping schemes the class of populations comprises all laws of $(P,Z)$ with outcomes in a common bounded interval of positive length. The moment identities used for estimation require only existence of the relevant moments.

The analyst can form means for different sample sizes by pooling whole reference groups within a cluster. For the partition $(30,15,15)$ the first two groups give the pooled mean $(30L_1+15L_2)/45$. The available sizes across partitions are
\[
 \mathcal L=\bigcup_{m\in\D}
 \left\{\sum_{j\in I}m_j:\ \emptyset\ne I\subseteq\{1,\ldots,R(m)\}\right\},
 \qquad q=|\mathcal L|.
\]
These include each group size and $N$. Here and in (\ref{inter}), $n$ denotes the number of individuals in a pooled set of reference groups. If $(30,15,15)$ is the only permitted partition, the available sizes are 15, 30, 45 and 60, so that $R=3$ but $q=4$. No single report need supply all sizes. For each partition $m$ and each available size $n$ under $m$, fix in advance one collection of groups totalling $n$ individuals and denote its mean by $\bar L(n)$.

Expand $\bar L(n)^4$ as a sum over ordered quadruples of individuals. Given $P,Z,m$, quadruples of four distinct individuals contribute $n(n-1)(n-2)(n-3)A^4/n^4$ to the conditional expectation. Repeated indices contribute only positive powers of $1/n$ up to degree three. Thus the conditional fourth moment is a polynomial of degree at most three in $1/n$, with constant term $A^4$. Its values at four distinct sizes determine the polynomial and hence its value at $1/n=0$. Section 3.2 shows how to estimate this constant without bias even when the sizes come from different partitions. By Theorem~\ref{sign}(iii), fewer than four sizes cannot guarantee identification of $\E(A^4)$ even from the full report distribution.

\section{Identification from cluster reports}
\subsection{One contrast and the full regression}

Consider the regression of $V$ on $r(U,Z)$ in \S\,2.1. We include the linked value of $Z$ in the cluster report. By known sampling and reporting rules we mean that the conditional law of the report given the state is known. We allow all state distributions with finite second moments of $r,V$ and $\Gm>0$, subject to the conditions below.

In the general reporting scheme the report components may be dependent given the state. The attainable values of $(U,Z,V)$ include an open box, a product of open intervals. For the sign result in Theorem~\ref{sign}(i) assume also that the interval for $V$ contains zero. Section S7.5 also treats discrete and mixed $Z$ for $r_d$ under a common reporting law.

In the two-stratum reporting scheme $Z$ is binary, $U=A$ and $r=r_d(A,Z)$. A reference state $u_0$ and a comparison state $u_1$ determine $A=A(u_0)$ and $H=H(u_1)$, with $V=H-A$. In \S\,2.3 these states are the two response distributions. All pairs $(u_0,u_1)$ are admissible, and $u_0$ and $u_1$ may be dependent. The ranges of $A,H$ each contain an interval of positive length, and $\E\{|A|^{2d}+(1+|A|^d)H^2\}<\infty$. Each cluster reports $Z$ and one summary per stratum. Given $u_0,u_1,Z$ the summaries are independent, with the reference law depending only on $u_0$ and the comparison law only on $u_1$. We assess identification from the reference summary alone over all laws of $u_0$ with finite $\E|A|^{2d}$, and from the comparison summary alone over all laws of $u_1$ with finite $\E H^2$.

\begin{theorem}\label{sign}
(i) Under the general or the two-stratum reporting scheme, for every fixed $c\ne0$, identification of $c^\tp\theta$ is equivalent to identification of the whole vector $\theta$, and also to identification of both $\Gm$ and $\E(rV)$. For $U=A$, $V=B_j$ and $r=r_d(A,Z)$, the same condition is necessary and sufficient even for the sign of any fixed nonzero linear combination of the coefficients of $Z$ and $AZ$ alone. If it fails, any finite list of such signs can reverse simultaneously between populations with identical report laws. In the two-stratum scheme the condition is precisely that the reference summary identify $\E(A^k)$ for $1\le k\le2d$ and the comparison summary identify $\E H$.

\noindent (ii) For the linear mean model with common covariate design $X$, assume the responses are independent given the state, with otherwise unrestricted laws. Products of responses from distinct individuals must be absolutely integrable. The individual records identify the regressions of all slopes on $r_d(A,Z)$ if and only if $X$ has full column rank and passes the following row deletion test. After removing any set of at most $2d-1$ rows, the remaining rows must span a space containing the intercept direction $(1,0,\ldots,0)$. The minimum cluster size is $p+2d$. It is attained, for example, by $p+2d$ rows in general position, meaning that every set of $p+1$ rows is linearly independent.

For the grouped reports of \S\,2.3 and $1\le k\le N$, allow populations with singular $\Gm$ as well. Then $\E(A^k)$ is identified if and only if for every $0\le j\le k$ there exists a homogeneous polynomial $U_j$ of degree $j$ in the reference group means such that $\E(U_j\mid P,Z)=A^j$ for every $P,Z$. Here $U_0=1$. The coefficients of $U_j$ may depend on the permitted partitions, their probabilities and the assigned partition. The expectation averages over responses and assignment, so unbiasedness need not hold for each partition separately.

\noindent (iii) For the grouped reports of \S\,2.3, $q\ge k$ suffices to identify $\E(A^k)$ and is also necessary if every permitted partition has at most two groups. For quadratic adjustment with $N\ge4,M\ge1$ and $\Gm>0$, each target in (i) for $V=H-A$ and $r=r_2(A,Z)$ is identified exactly when $\E(A^4)$ is identified. This is equivalent to $q\ge4$ regardless of the number of groups. For binary $Z$, $q<4$ and any fixed $a_*$, two populations with identical report laws can differ in $\E(A^4)$ and reverse both $\delta+\eta a_*$ and $\eta$ in sign. If $a_*$ is interior to the outcome interval, it can be both an atom and an interior support point of $A$ in each category of both populations.
\end{theorem}

Thus deciding in advance which coefficient to study cannot reduce the information required for identification. For nonzero combinations of the coefficients of $Z$ and $AZ$ alone, even determining the sign requires the same information. This need not hold for other coefficients. Section S7.5 proves (i) for general reports. In the two-stratum scheme, observing the summaries jointly within each cluster lets us apply the two conditions in (i) in succession. At each $Z$, the reference condition identifies moments of $A$ conditional on any event of positive probability defined by the comparison summary. The comparison condition applied to the resulting weighted report laws then identifies $\E(A^jH\mid Z)$ for $0\le j\le d$ (\S\,S7.1). Necessity follows by varying one stratum's law without changing its report law. For general reports, identification alone need not supply an unbiased statistic (\S\,S7.2).

When the covariate design can depend on the coefficients, check rank and row deletion conditional on the observed $X$ before averaging the equations across clusters (\S\,S7.5). With one covariate and $d=2$, five distinct values suffice, even if none is zero. The values $(0,0,0,0,1)$ also suffice. For $(0,0,0,1,1)$ we may delete the $2d-1=3$ rows $(1,0)$. The two remaining rows $(1,1)$ cannot span the intercept direction $(1,0)$. With a binary covariate the two conditions reduce to $N\ge2d$ and $M\ge1$. Even the complete individual records need not identify $\E(A^k)$ for $k>N$.

With a single partition, three reference groups suffice for quadratic adjustment if their sizes are not all equal, and four or more always suffice. In the last row of Table~\ref{tabparts} each cluster reports only two reference means. Neither of the two splits suffices alone, but randomizing between them supplies four distinct pooled sizes across clusters.

\begin{table}[ht]
\caption{Identification of (\ref{proj}) over the class of populations in \S\,2.3 with 60 reference observations per cluster. All partitions retain the comparison mean. In the last row each cluster is randomly assigned to just one of the two splits, each with known positive probability}
\label{tabparts}
\centering\small\setlength{\tabcolsep}{4pt}
\begin{tabular}{@{}lll@{}}
\toprule
Partition of 60 observations & Distinct pooled sizes & Identification guaranteed\\
\midrule
30, 30 & 30, 60 & No\\
20, 40 & 20, 40, 60 & No\\
20, 20, 20 & 20, 40, 60 & No\\
30, 15, 15 & 15, 30, 45, 60 & Yes\\
15, 15, 15, 15 & 15, 30, 45, 60 & Yes\\
Randomize $(15,45)$ or $(30,30)$ & 15, 30, 45, 60 & Yes\\
\bottomrule
\end{tabular}
\end{table}

The guarantee in Table~\ref{tabparts} ranges over all populations in \S\,2.3. For a particular report law, even equal thirds may suffice. If $L_1=L_2$ almost surely, $\E\{(L_1-L_2)^2\mid P,Z\}=6\sigma_0^2/N$ forces $L_1=A$ almost surely. Then $\E(A^4)=\E(L_1^4)$ is identified.

If the grouping rule and the law of $(P,Z)$ may vary freely with stratum sizes $(N,M)$, check identification separately for each pair of sizes with positive probability. A single split supplies at most three pooled sizes within a pair and cannot guarantee identification for quadratic adjustment. Average the recovered normal equations over the distribution of $(N,M)$ and solve the resulting system once.

\subsection{Testing moment identification for covariate designs and grouped reports}

Write $\ell_i(b)=w_i^\tp b$. A product of responses from distinct individuals indexed by $I$ has conditional mean $\prod_{i\in I}\ell_i(b)$ given the state. Include the empty product, which equals one. Under the linear mean assumptions of Theorem~\ref{sign}(ii), the moments in part (i) are identified exactly when, at each $Z=z$, the entries of $rr^\tp$ and $rV$ as polynomials in $b$ lie in the span of these products of linear forms. For necessity consider a submodel with two possible response values. The conditional probability of each response pattern lies in this span. If a required polynomial lies outside it, two laws of the random coefficients can agree on all pattern probabilities but differ in the expectation of that polynomial. A polynomial belongs to the span exactly when its degree along every line with direction $v_*$ is at most the number of rows with $w_i^\tp v_*\ne0$ \citep{ardila}. This gives the row deletion test of Theorem~\ref{sign}(ii). Section S7.5 gives the proof and the test for general $C,h$.

When dependence between $X$ and $b$ is unrestricted, check this span condition separately at each covariate design. Suppose instead that $X$ and $b$ are independent given $Z$ and the rows of $X$ are independent and identically distributed given $Z$. Let $\Omega_{w,z}=\E(w_iw_i^\tp\mid Z=z)>0$. Then $\E(\Omega_{w,z}^{-1}w_iY_i\mid b,Z=z)=b$. Products of components from distinct individuals therefore recover all required monomials of degree at most $2d$, provided the products are integrable. Since $A^{2d}$ is required, the minimum cluster size is $2d$ under these independence assumptions, compared with $p+2d$ in Theorem~\ref{sign}(ii) (\S\,S7.6).

For the grouped reports of \S\,2.3, let $Y_{0i}$ be reference response $i$ and $y_1^\star,\ldots,y_N^\star$ be indeterminates. The coefficient of $y_1^\star\cdots y_k^\star$ in $\E\{(\sum_i y_i^\star Y_{0i})^k\mid P,Z\}/k!$ is $A^k$. Set $y_i^\star=z_j^\star$ within group $j$. The coefficient of each monomial in the $z_j^\star$ is estimated without bias given $P,Z,m$ by the corresponding coefficient of $(\sum_j z_j^\star m_jL_j)^k/k!$. The moment $\E(A^k)$ is identified exactly when the span of the conditional coefficients across permitted partitions contains $A^k$ as a function of $P,Z$ (\S\S\,S1.1, S2.2, S7.6). Necessity in \S\,S1.1 uses signed mixtures of product laws, that is, linear combinations allowing negative weights. For background see \citet[\S\,7]{janson}.

For $1\le j\le q$ the argument of \S\,2.3 gives
\begin{equation}\label{inter}
 \E\{\bar L(n)^j\mid P,Z,m\}=A^j+\sum_{\ell=1}^{j-1}c_{j\ell}(P)n^{-\ell}.
\end{equation}
Use $j$ distinct sizes to interpolate at $1/n=0$ with the generalized jackknife weights of \citet[eq.~(17)]{jiao}. For each of the $j$ selected sizes $n$, prespecify a partition $m(n)$ and a collection of its groups totalling $n$. If $m(n)$ is assigned, multiply the interpolation weight for $n$ by $\bar L(n)^j/\pi_{m(n)}$. Otherwise set the contribution for $n$ to zero. Summing over the selected sizes gives $U_j$ (\S\,S1.2). For $q\ge4$, use $U_4$ for the entry $A^2\times A^2$ of $rr^\tp$, since $\E(U_2^2\mid P,Z)=A^4+\V(U_2\mid P,Z)$. Also, $\E(U_j\bar Y_1\mid P,Z)=A^jH$ by independence across strata.

To see why the signs in Theorem~\ref{sign}(iii) can reverse for $q<4$, start with a population in which $\E(H\mid A,Z)$ is the same quadratic function of $A$ in both categories, with coefficient $\gamma_0>0$ on $A^2$ (\S\,S1.3). Two perturbations of this population preserve the report law and $\E(rH)$, changing only $\E(A^4)$ in $\Gm$. Let $\ell_{2,z}(a)$ be the line projecting $A^2$ on $1,A$ within category $z$, evaluated at $a$. These lines depend only on the first three moments of $A$ within each category. Write $\sigma_{\rm res}^2>0$ for the initial variance of $A^2-\ell_{2,Z}(A)$ and $\Delta_4$ for the change in $\E(A^4)$. The normal equation for $A^2$ after projecting out $1,Z,A,ZA$ gives $(\sigma_{\rm res}^2+\Delta_4)\gamma=\sigma_{\rm res}^2\gamma_0$. The two changes have opposite signs, putting one value of $\gamma$ above $\gamma_0$ and the other below it. Projecting $H-\gamma A^2$ on $1,A$ in each category and subtracting the fitted line for category 0 from that for category 1 gives
\begin{equation}\label{flip}
 \delta+\eta a=(\gamma_0-\gamma)\{\ell_{2,1}(a)-\ell_{2,0}(a)\}.
\end{equation}
In this construction the two lines differ both at $a_*$ and in slope. Hence the signs of $\delta+\eta a_*$ and $\eta$ both reverse. The construction in \S\,S1.3 can use integer outcomes from 18 to 22 with positive mass at $A=a_*=20$ in both categories.

\subsection{An estimator based on three group means}

Suppose all clusters use one partition into three reference groups of sizes $m_1\ge m_3\ge m_2$ with $m_1>m_2$. We can estimate $A^3$ using the largest and smallest groups alone, reserving the third to estimate $A^4$. Take
\begin{align}
 U_1&=\sum_{j=1}^3 m_jL_j/N,\qquad
 U_2=\frac{\sum_{i<j}m_im_jL_iL_j}{\sum_{i<j}m_im_j},\nonumber\\
 U_3&=\frac{m_1 L_1^2 L_2-m_2 L_2^2 L_1}{m_1-m_2},\qquad U_4=U_3L_3 .\label{three}
\end{align}
The two terms in the numerator of $U_3$ have conditional means $m_1A^3+\sigma_0^2 A$ and $m_2A^3+\sigma_0^2 A$. Their difference has conditional mean $(m_1-m_2)A^3$. The statistic $U_3$ uses only groups 1 and 2 and is therefore independent of $L_3$ given $P,Z$. Hence $\E(U_3L_3\mid P,Z)=A^4$. Using $L_1L_2L_3$ for $U_3$ and multiplying by $L_3$ again would introduce bias $A^2\sigma_0^2/m_3$. With four groups, products of distinct means suffice.

\subsection{Outcomes with few possible values}

For binary responses, regression on the probability scale takes $A,H$ to be the success probabilities themselves. No partition of the reference sample is needed. The unrounded success rate and its denominator determine the success count $N\bar Y_0$, which is binomial with parameters $N,A$ given $(P,Z,N,M)$. Thus $U_j=(N\bar Y_0)_j/(N)_j$ is unbiased for $A^j$ up to order $N$, where $(x)_j=x(x-1)\cdots(x-j+1)$. With $Z,\bar Y_1$ these suffice for quadratic adjustment if $N\ge4$ and $\Gm>0$.

In the example of \S\,2.2, replace $A^j,A^jH$ by $U_j,U_j\bar Y_1$ in the normal equations for $H$ and weight each of the 20 combinations of $Z$ and the two success counts by its probability, the same in both populations. The equations give $\delta=0.005$ and $\eta=0$, recovering the true cross-level interaction of $0.005$ at $a=1/2$ in both populations. In the first population, the regression using exact posterior means gives $-0.003556$ at $a=1/2$ (\S\,S2.3). All coefficients are identified although $\V(B\mid A,Z)$ is zero in the first population and $0.0025$ in the second. Section S3.1 treats other finite supports.

\subsection{Why the link matters for binary outcomes}

We now consider regression on the link scale. Let $\varpi_x$ be the success probability in stratum $x$ and $g_{\rm link}$ a continuous strictly increasing link. On this scale the intercept is $A=g_{\rm link}(\varpi_0)$, the linear predictor for the comparison stratum is $H=g_{\rm link}(\varpi_1)$ and the slope is $B=H-A$, so $g_{\rm link}(\varpi_x)=A+Bx$ for $x=0,1$. Allow $(\varpi_0,\varpi_1)$ to vary freely over $I^2$ for a nondegenerate interval $I\subset(0,1)$. Given these probabilities and binary $Z$, the success counts are independent binomials with stratum sizes $N,M>0$ common to all clusters. For a single binomial mixture the count law determines the moments of the success probability up to the number of trials \citep{wood}. Applying the factorial moment identity of \S\,3.4 to both strata identifies $\E(\varpi_0^j\varpi_1^\ell\mid Z)$ for $0\le j\le N$, $0\le\ell\le M$ \citep[Lemma~1]{kline}. The probabilities of all count pairs are polynomials of degree at most $N$ in $\varpi_0$ and $M$ in $\varpi_1$. For any function outside their span, two mixing laws can agree on all count probabilities yet give different expectations (\S\,S7.3). Thus each target in Theorem~\ref{sign}(i) is identified exactly when
\[ g_{\rm link}|_I\ \text{is a polynomial of degree }d_{\rm link},\qquad N\ge 2d\,d_{\rm link},\qquad M\ge d_{\rm link} . \]
Indeed, the comparison success count must identify $\E\{g_{\rm link}(\varpi_1)\}$, forcing $g_{\rm link}$ to agree on $I$ with a polynomial of degree $d_{\rm link}\le M$. The reference success count must identify $\E\{g_{\rm link}(\varpi_0)^{2d}\}$, requiring $N\ge2d\,d_{\rm link}$. Conversely, these degree bounds put all required moments in the span of the count probabilities. Here $\E(|A|^{2d}+H^2)<\infty$ suffices in place of the mixed moment condition in \S\,3.1, since polynomial links are bounded on $I$ and the counterexamples have finite support.

Neither logit nor probit is polynomial on such an interval. Hence no finite stratum sizes guarantee identification of the regression from success counts alone when the joint law of the success probabilities is unrestricted. For both links, \S\S\,7.1--7.3 give conditions on the random coefficients under which the success counts identify enough moments of the success probabilities to determine the regression. Section 7.4 shows how randomly assigned measurement thresholds allow direct recovery of the regression equations. Section S7.4 treats finite latent supports and Poisson counts.

\section{Estimation from cluster summaries}
\subsection{Recovering the regression equations}

For the regression of $V$ on $r(U,Z)$, suppose we can construct a symmetric matrix $Q$ and a vector $t^*$ from each cluster's observations or report such that
\[
 \E(Q\mid s)=rr^\tp,\qquad \E(t^*\mid s)=rV,\qquad
 \E\{\psi(\theta)\mid s\}=r(V-r^\tp\theta),\quad \psi(\theta)=t^*-Q\theta .
\]
We call $\psi$ an equation recovery function (ERF). Its conditional expectation equals the contribution to the normal equations that we would obtain if we observed the random coefficients. Averaging over the distribution of clusters gives $\E\{\psi(\theta)\}=0$ at the population regression coefficient without estimating the joint law of the random coefficients. The estimating equation is unbiased, although its solution, the ERF estimator, need not be.

We use the corrected score principle of matching conditional expectations of estimating functions \citep{nakamura}. For related corrections in polynomial regression, see \citet{hausman} and \citet{cheng}. By using products from different individuals, we need not model the conditional variance or third central moment of the response. Both may vary with the random coefficients.

For a single covariate, select $k+1$ individuals with distinct values $x_1,\ldots,x_{k+1}$, where $k\ge1$. The following statistics are conditionally unbiased for $A^k$ and $A^{k-1}B$, respectively, with $0^0=1$.
\[
 \sum_{i=1}^{k+1}\frac{x_i^k\prod_{j\ne i}Y_j}{\prod_{j\ne i}(x_i-x_j)},\qquad
 -\sum_{i=1}^{k+1}\frac{x_i^{k-1}\prod_{j\ne i}Y_j}{\prod_{j\ne i}(x_i-x_j)} .
\]
The conditional expectation of $\prod_{j\ne i}Y_j$ is $\prod_{j\ne i}(A+x_j B)$. At $(A,B)=(x_i,-1)$ this product cancels the denominator in term $i$, while every other product vanishes. Each conditional expectation and its target are homogeneous polynomials of degree $k$ in $(A,B)$. They coincide at these $k+1$ points, so their restrictions to $B=-1$ agree by polynomial interpolation and hence they agree everywhere by homogeneity. Closely spaced covariate values can yield large weights.

For several covariates collect the degree-$k$ monomials in $m_k(b)$ and write $\prod_{i\in I}(w_i^\tp b)=c_I^\tp m_k(b)$ for each set $I$ of $k$ indices. Form
\[
 D_k=\sum_{|I|=k}c_Ic_I^\tp,\qquad u_k=\sum_{|I|=k}c_I\prod_{i\in I}Y_i.
\]
Since $\E(u_k\mid s)=D_km_k(b)$, a target $f^\tp m_k(b)$ has the conditionally unbiased estimator $f^\tp D_k^+u_k$ whenever $f$ belongs to the column space of $D_k$, with $+$ denoting the Moore--Penrose inverse. Check membership in this column space for each homogeneous part in $b$ of each entry of $rr^\tp,rV$ at fixed $Z$. The column space of $D_k$ is the span of the coefficient vectors $c_I$. Thus, at each observed covariate design, the test in \S\,3.2 also supplies the weights for estimating each required moment. For fixed $p,d$, the recursion in \S\,S2.4 computes $D_k,u_k$ in time linear in $n$ without enumerating the subsets.

For two strata with $U=A$, $V=H-A$ and $r=r_d(A,Z)$, let $t$ estimate $rH$ and set $t^*=t-Q\mathbf e_A$, where $\mathbf e_A$ is the coordinate vector with a one in the position of $A$, the third in (\ref{proj}). Write the $\ell$th entry of $r$ as $(r)_\ell=z_\ell A^{j_\ell}$, where $z_\ell$ is one or a component of $Z$. Let $U_j$ estimate $A^j$ without bias given $(P,Z,N,M)$ using only the reference report, as in \S\S\,3.2--3.4. Then use
\[
 Q_{\ell i}=z_\ell z_i U_{j_\ell+j_i},\qquad t_\ell=z_\ell U_{j_\ell}\bar Y_1 .
\]
In (\ref{proj}), $Q_{55}=U_4$. The last entry of $t$ for the regression of $H$ is $U_2\bar Y_1$, so the last entry of $t^*$ for the regression of $B=H-A$ is $U_2\bar Y_1-U_3$.

Quadratic adjustment is also possible with just two reference means per cluster if each cluster is randomly assigned to one of two prespecified splits. Given the stratum sizes, independently of the remaining state variables and the responses, choose split $J=j$ with probability $\pi_j>0$ for $j=1,2$. Allocate the reference sample uniformly to groups of sizes $Nf_j,N(1-f_j)$, where $0<f_1<f_2\le1/2$ and the sizes are integral. For these splits only, set $\Delta_L=L_1-L_2$, $w_j=f_j(1-f_j)$ and $\bar Y_0=f_J L_1+(1-f_J)L_2$. Define
\[
 C_2=w_J\Delta_L^2,\qquad C_3=\frac{1\{J=1\}w_1^2\Delta_L^3}{\pi_1(1-2f_1)},\qquad
 C_4=\frac{w_J^3\Delta_L^4}{\pi_J(w_J-w_{3-J})}.
\]
Given $(P,Z,N,M)$, $C_2,C_3,C_4$ have means $\sigma_0^2/N$, $\kappa_3/N^2$ and $3\sigma_0^4/N^2-3\kappa_4/N^3$, respectively, where $\kappa_3$ and $\kappa_4$ are the third central moment and fourth cumulant of $P_0$ (\S\,S2.1). These corrections give the two-mean estimates
\begin{align*}
 U_0&=1,\quad U_1=\bar Y_0,\quad U_2=\bar Y_0^2-C_2,\quad
 U_3=\bar Y_0^3-3\bar Y_0 C_2+2C_3,\\
 U_4&=\bar Y_0^4-6\bar Y_0^2 C_2+8\bar Y_0 C_3+C_4 .
\end{align*}
Averaging over assignment as well as sampling gives $\E(U_j\mid P,Z,N,M)=A^j$ for $0\le j\le4$. For $j=3,4$ this can fail conditional on $J$ (\S\,S2.1).

Average $Q_g$ and $t_g^*$ over the $G$ clusters, then solve the averaged equations once to obtain $\hat\theta=\bar Q^{-1}\bar t^*$. Use a prespecified value if $\bar Q$ is singular. Near singularity, $\hat\theta$ may have no finite mean (\S\,S4.2). Under the second moment conditions of Proposition~\ref{plim}(i), the regularized estimator in \S\,S1.4 has finite second moments for every $G$ and the same limiting distribution.

For parts (ii) and (iii) of Proposition~\ref{plim}, let $V_j$ be the average product of responses over sets of $j$ distinct reference individuals, as in (\ref{sym}). Pooling groups of one random partition in different ways gives candidate splits from a common finer partition (\S\,4.3). Write $\psi_j$ for the ERF using split $j$. Given the stratum sizes, draw $J$ independently of the responses and partition.

\begin{proposition}\label{plim}
(i) Let the cluster pairs $(Q,t^*)$ be independent and identically distributed with finite first moments, $\E Q=\Gm>0$ and $\E t^*=\E(rV)$. Then $\hat\theta$ is consistent. With finite second moments,
\[
 G^{1/2}(\hat\theta-\theta)\ \longrightarrow\
 N(0,\Gm^{-1}\Omega\Gm^{-1}),\qquad
 \Omega=\E\{\psi(\theta)\psi(\theta)^\tp\}
\]
in distribution. Replacing $\Gm$ by $\bar Q$ and $\Omega$ by the average of $\psi_g(\hat\theta)\psi_g(\hat\theta)^\tp$ consistently estimates the limiting covariance. For several slopes, stack the equations with one copy of $\Gm$ per slope on the block diagonal and include in $\Omega$ the covariances between equations for different slopes. Part (i) applies to any fixed finite basis satisfying these conditions for which the corresponding $Q,t^*$ are available.

\noindent (ii) For every fixed sample, averaging any $U_j$ in Theorem~\ref{sign}(ii) over the choice of partition and the allocation of individuals gives $V_j$. With finite second moments, averaging the estimating functions over $R_{\rm split}$ conditionally independent regroupings of the same records divides the variance component due to grouping by $R_{\rm split}$ and leaves the remaining component unchanged.

\noindent (iii) For splits formed from a common finer partition, let $\mathcal V_V,\mathcal V_C,\mathcal V_J$ be the limiting covariance matrices for estimators using the symmetric products $V_j$ in (\ref{sym}), averaging the equations over candidate splits with weights $\pi_j$, and using one randomly chosen split, respectively. Under the assumptions of (i), with finite second moments of the cluster contributions for all three estimators, $\mathcal V_V\preceq\mathcal V_C\preceq\mathcal V_J$ in positive semidefinite order. Section S1.4 gives the differences and conditions for strict improvement.
\end{proposition}

For any coefficient contrast, averaging equations over candidate splits removes variation due to the choice of split. Symmetric products also remove variation due to grouping. The cluster influence function is $\Gm^{-1}\psi_g(\theta)$. For the standard error of $c^\tp\hat\theta$, divide the sample standard deviation of $c^\tp\bar Q^{-1}\psi_g(\hat\theta)$ across clusters by $\sqrt G$. Section S4.1 also gives a test of a candidate coefficient vector that avoids inverting $\bar Q$.

\subsection{Recovering the means from predictions}

Suppose the original analysis saved predictions $S_g^{\rm pred}$ of the random effects in each cluster $g$. Let $W_g$ be the vector of stratum sample means or a known invertible linear transformation of them. In the same coordinates, suppose the fitted prediction rule is the affine map
\begin{equation}\label{calib}
 S_g^{\rm pred}=\mu_g+K_g(W_g-\mu_g).
\end{equation}
Each cluster saves the fitted centre $\mu_g$ and gain matrix $K_g$ with the predictions and stratum sizes. For nonsingular $K_g$ we recover $W_g=\mu_g+K_g^{-1}(S_g^{\rm pred}-\mu_g)$ exactly, even if the variance components used to compute $K_g$ were misspecified. If $K_g$ acts on stratum means, we first express the predicted intercept $\hat A$ and slope $\hat B$ as $(\hat A,\hat A+\hat B)$. Off-diagonal entries of $K_g$ can make both predictions necessary to recover a single mean.

Together with the recovered means, the additional summaries in Table~\ref{storetab} supply the products for adjustment. For the two-mean ERF the cluster recovers the reference group means from $\bar Y_0$, the signed difference $\Delta_L$ and the assigned sizes
\[
 L_1=\bar Y_0+(1-f_J)\Delta_L,\qquad L_2=\bar Y_0-f_J\Delta_L.
\]
Inverting the original fitted rule gives exactly the same $Q_g,t_g$ as using the sample means directly in every sample. Estimating the centre and gain therefore adds nothing to the asymptotic variance of $\hat\theta$. Rounding predictions or refitting the rule can break this equality.

To reuse predictions in the two-stratum setting, retain the predictions, the original fitted rule, a linkage key and the additional summaries required by Table~\ref{storetab}. A centre and gain fixed in advance or computed from the report add no identifying information to that report. Fitting them to additional data may do so.

\subsection{Power sums, signs of coefficient contrasts and precision}

Let $e_j(Y)$ sum the products of reference observations over all sets of $j$ distinct indices, with $e_0=1$. The symmetric-product ERF uses
\begin{equation}\label{sym}
 V_j=e_j(Y)/\binom Nj,\qquad j=0,\ldots,N .
\end{equation}
For quadratic adjustment with $N\ge4$, retain $V_1,\ldots,V_4$, both stratum sizes and $\bar Y_1$, together with a key for linkage to $Z$. For $j\ge1$, (\ref{sym}) equals equation (1) of \citet{glasser} since each unordered set occurs $j!$ times in the ordered sum. In particular $V_2=\bar Y_0^2-s_0^2/N$ for reference sample variance $s_0^2$ with divisor $N-1$. Newton's identities give $V_1,\ldots,V_4$ from the first four power sums $\sum_{i=1}^N Y_{0i}^k$ of the reference responses $Y_{0i}$, $k=1,\ldots,4$, so a cluster may save these sums instead.

Two populations can agree on the joint law of the first three reference power sums, both stratum sizes, $Z$ and even the full comparison sample, yet have opposite signs for both $\delta$ and $\eta$ (\S\,S3.2). For a particular report distribution, bounds on $\E(A^4)$ may still determine the sign of a specified contrast (\S\,S3.3).

A cluster can construct both splits in \S\,4.1 from three suitably chosen group means. Allocate reference individuals uniformly at random to groups of sizes $n_1,n_2-n_1,N-n_2$, where $n_j=Nf_j$. Split 1 takes the first group against the rest and split 2 takes the first two against the third. More generally, form candidate splits from a common finer partition by pooling its randomly allocated groups according to rules fixed given the stratum sizes. For each candidate split $j$, compute $\psi_j(\theta)=t^{*(j)}-Q^{(j)}\theta$ using the assignment probabilities $\pi_j$ for choosing a single split in \S\,4.1. Use the averaged-split ERF $\sum_j\pi_j\psi_j(\theta)$ as the cluster contribution and solve the pooled equations once. The three-mean ERF in (\ref{three}) can use the same group means but combines them differently and is not covered by the covariance ordering in Proposition~\ref{plim}(iii). Its asymptotic variance for $\delta$ can be larger or smaller than that of the averaged-split ERF as the error distribution varies (\S\,S1.5).

\subsection{Choosing what to retain}

For the regressions on $r_d$, each cluster can compute the statistics in the first row of Table~\ref{storetab} before linkage to $Z$. Multiplying them by functions of $Z$ then supplies the entries of $Q,t^*$. Suppose the analyst observes the distribution of $Z$ and only averages of a fixed vector of cluster summaries weighted by arbitrary bounded functions of $Z$. Under the conditions of \S\,S7.6, the minimum dimension of this vector before linkage is $2d+p(d+1)$, excluding the linkage key and information for variance estimation. For quadratic adjustment this gives ten for two slopes (\S\,5) and seven for one (\S\,6). If summaries can be multiplied within clusters after storage, fewer may suffice. In \S\,6.2 five saved entries replace seven. The sampling assumptions must hold conditional on a state that includes the linked $Z$. Conditioning on the sum of the same responses, for instance, can make them dependent.

\begin{table}[htbp]
\caption{Summaries to retain with a key for linkage to $Z$. For two strata, retain both stratum sizes and either the comparison mean or the information needed to recover it using (\ref{calib}). We require $M\ge1$ and $N\ge2$ for linear or $N\ge4$ for quadratic adjustment. For the two-mean equation recovery function (ERF), retain both candidate size pairs, their assignment probabilities and the identity of the assigned split. Only the assigned split requires observed group means. Here $\Delta_L=L_1-L_2$}
\label{storetab}
\centering\small\setlength{\tabcolsep}{3pt}
\begin{tabular*}{\linewidth}{@{\extracolsep{\fill}}lll@{}}
\toprule
Adjustment&Information to retain&Method\\
\midrule
\multicolumn{3}{l}{\emph{Covariate design satisfying Theorem~\ref{sign}(ii), $j=1,\ldots,p$}}\\
Degree $d$&Unbiased estimates of $A^k$ $(1\le k\le 2d)$&Products over distinct\\
&and $A^kB_j$ $(0\le k\le d)$&individuals (\S\,4.1)\\
\midrule
\multicolumn{3}{l}{\emph{Two strata, information for the reference stratum}}\\
None&Sample mean&Difference regressed on $Z$\\
Linear&Sample mean and variance&Correction using $V_2$\\
Quadratic&Sample mean, $\Delta_L$ and split assignment details&Two-mean ERF\\
&Three group means and their sizes, with at least&Three-mean ERF\\
&two different sizes&\\
&Group means, sizes, pooling rules and split probabilities&Averaged-split ERF\\
&Four power sums or $V_1,\ldots,V_4$&Symmetric-product ERF\\
&Success count for binary outcomes on the probability scale&Factorial moments (\S\,3.4)\\
\bottomrule
\end{tabular*}
\end{table}

If each cluster knows $Z_g$, the analyst can obtain estimates and standard errors without receiving individual records or cluster-specific summaries. This requires two rounds of communication. In the first, the analyst needs only the totals of $Q_g$ and $t_g^*$ across clusters. In the two-stratum case, if the totals instead use $t_g$ for the regression of $H$, the estimate for $B$ is $(\sum_g Q_g)^{-1}\sum_g t_g-\mathbf e_A$ when the matrix is nonsingular. In the second round, the analyst returns $\hat\theta$ to the clusters and needs only the sum of $\psi_g(\hat\theta)\psi_g(\hat\theta)^\tp$ for the sandwich standard errors.

With $N=60$, group sizes determine which estimators are available. Sizes $(10,20,30)$ permit the three-mean estimator (\ref{three}) but cannot yield the split $(15,45)$ by pooling. Sizes $(15,15,30)$ yield both $(15,45)$ and $(30,30)$. The two candidate proportions should be well separated because $C_4$ divides by $w_J-w_{3-J}$. With $(30,30)$ as the second split, replacing $(15,45)$ by $(29,31)$ multiplies the coefficient of $\Delta_L^4$ for the equal split by 225 at fixed assignment probabilities (\S\,S2.1).

If each group must contain at least $h_{\min}\ge1$ individuals, two distinct unordered splits exist exactly when $N\ge2h_{\min}+2$ for integer $h_{\min}$. Data holders should exclude splits violating this disclosure rule before assignment. Suppressing reports with small groups after assignment can change the assignment probabilities among reports received.

\subsection{Serially correlated measurements}\label{serialsec}

We now allow serial dependence within each cluster. Consider a person as a cluster and daily step counts $Y_\ell$ as observations. Across seven consecutive days the five weekdays form the reference stratum with mean $A$. The two weekend days form the comparison stratum with mean $H$, so $H-A$ is the mean change at weekends. With quadratic adjustment, even the full seven-day record need not identify the sign of $\delta+\eta a$, the fitted difference in weekend changes between two categories at the same weekday mean $a$, if we assume only that dependence is confined to adjacent days (\S\,S10.5).

For consecutive weekdays suppose the conditional mean of $Y_\ell-A$ given the cluster state and past counts is $\rho_Z(Y_{\ell-1}-A)$, with $\rho_Z\ne1$. The adjusted count $W_\ell=(Y_\ell-\rho_ZY_{\ell-1})/(1-\rho_Z)$ then has conditional mean $A$. Take the first recorded weekday count and one adjusted count for each weekday immediately preceded by another weekday. The five weekdays form one or two runs of consecutive days, giving four or three such adjustments in addition to the first count. By iterated conditioning, the product of any $j$ distinct entries has mean $A^j$ given the state, even when factors share a count. Thus four entries suffice to estimate $A^4$ without bias.

For a weekend day following a recorded Friday, suppose the conditional mean of its count given the state and the history through Friday is affine in Friday's count. We call the slopes in these equations and $\rho_Z$ the serial coefficients. At their true values Theorem~S1 also gives unbiased estimates of $A^jH$ for $0\le j\le2$ (\S\,S10.2). Thus seven days suffice for quadratic adjustment from any starting day if the serial coefficients are known or consistently estimable. Section S10.3 gives conditions for estimating them from eligible short records by category or as linear combinations of specified functions of continuous $Z$. Section S10.4 accounts for their estimation in the standard errors.

\section{Quadratic adjustment with continuous covariates}

In two simulation experiments we examined how estimation improves as the number of clusters increases with only six individuals per cluster. With two continuous individual covariates and quadratic adjustment, six is the minimum in general position under Theorem~\ref{sign}(ii). We also used two continuous cluster characteristics, $Z_1,Z_2$. The six covariate vectors formed a regular hexagon whose centre depended on the random intercept. For each slope we estimated its regression on $1,Z_1,Z_2,A,AZ_1,AZ_2,A^2$. In the simulated population, the coefficient of $Z_1$ for the first slope was $\delta_{11}=0.45$ and that of $Z_2$ for the second was $\delta_{22}=0.35$. These are the changes in the fitted slopes per unit of the respective characteristic at $A=0$.

For ERF estimation we computed the ten statistics in Table~\ref{storetab} before linking them to $Z$. For comparison, we substituted within-cluster ordinary least squares estimates of $A,B_1,B_2$ in both regressions (OLS in Table~\ref{simtab}). In the first experiment the response errors were uniform with variance varying across clusters. Although the within-cluster estimates were conditionally unbiased, the population regressions on the substituted values had coefficients 0.423 and 0.354 in place of 0.450 and 0.350, respectively (\S\,S5.1). As $G$ increased from 250 to 4000, the median absolute error for $\delta_{11}$ fell from 0.0370 to 0.0079 for ERF and from 0.0361 to 0.0276 for OLS (Table~\ref{simtab}). At $G=4000$, ERF reduced median absolute error relative to OLS by 71\% for $\delta_{11}$ and 6\% for $\delta_{22}$.

\begin{table}[tbp]
\caption{Estimation of $\delta_{11}$ and $\delta_{22}$ with six individuals per cluster. For each experiment and cluster count $G$, the methods use the same 2000 samples. Write $\varepsilon$ for the estimate minus the true coefficient. The columns give median signed and absolute errors and coverage (\%) of marginal 95\% Wald intervals for the latent regression coefficients. The oracle observes the random coefficients. OLS substitutes ordinary least squares estimates and EB substitutes empirical Bayes predictions. EB standard errors account for estimation of the prediction rule (\S\,S5.1). ML denotes joint maximum likelihood and ERF estimation uses equation recovery functions}
\label{simtab}
\centering\small\setlength{\tabcolsep}{2pt}
\begin{tabular*}{\linewidth}{@{\extracolsep{\fill}}lrrrrrrrrr@{}}
\toprule
&\multicolumn{3}{c}{$G=250$}&\multicolumn{3}{c}{$G=1000$}&\multicolumn{3}{c}{$G=4000$}\\
\cmidrule(lr){2-4}\cmidrule(lr){5-7}\cmidrule(lr){8-10}
Method& $\operatorname{med}(\varepsilon)$ & $\operatorname{med}(|\varepsilon|)$ & \% & $\operatorname{med}(\varepsilon)$ & $\operatorname{med}(|\varepsilon|)$ & \% & $\operatorname{med}(\varepsilon)$ & $\operatorname{med}(|\varepsilon|)$ & \%\\
\midrule
\multicolumn{10}{@{}l}{Uniform errors, $\delta_{11}=0.45$}\\
Oracle&$0.0002$&$0.0197$&$94.4$&$-0.0007$&$0.0090$&$94.6$&$0.0001$&$0.0045$&$94.8$\\
ERF&$0.0003$&$0.0370$&$96.9$&$0.0011$&$0.0171$&$96.1$&$-0.0002$&$0.0079$&$95.7$\\
OLS&$-0.0270$&$0.0361$&$90.7$&$-0.0272$&$0.0274$&$76.8$&$-0.0276$&$0.0276$&$28.4$\\
\midrule
\multicolumn{10}{@{}l}{Uniform errors, $\delta_{22}=0.35$}\\
Oracle&$-0.0010$&$0.0182$&$94.0$&$-0.0004$&$0.0091$&$94.7$&$0.0000$&$0.0043$&$95.4$\\
ERF&$0.0006$&$0.0305$&$96.0$&$0.0002$&$0.0145$&$95.2$&$-0.0001$&$0.0068$&$95.1$\\
OLS&$0.0063$&$0.0263$&$94.7$&$0.0047$&$0.0140$&$94.4$&$0.0043$&$0.0072$&$93.2$\\
\midrule
\multicolumn{10}{@{}l}{Conditional normal model, $\delta_{11}=0.45$}\\
ML&$0.0021$&$0.0307$&$95.8$&$0.0004$&$0.0152$&$95.6$&$-0.0007$&$0.0079$&$94.6$\\
ERF&$0.0052$&$0.0375$&$96.3$&$0.0006$&$0.0170$&$95.7$&$-0.0010$&$0.0085$&$94.7$\\
EB&$0.0120$&$0.0319$&$94.6$&$0.0106$&$0.0174$&$93.6$&$0.0096$&$0.0106$&$86.9$\\
OLS&$-0.0346$&$0.0403$&$87.9$&$-0.0356$&$0.0356$&$65.1$&$-0.0371$&$0.0371$&$11.2$\\
\midrule
\multicolumn{10}{@{}l}{Conditional normal model, $\delta_{22}=0.35$}\\
ML&$-0.0019$&$0.0269$&$96.0$&$-0.0005$&$0.0137$&$95.1$&$0.0001$&$0.0066$&$94.8$\\
ERF&$-0.0024$&$0.0306$&$95.5$&$-0.0007$&$0.0140$&$94.7$&$0.0001$&$0.0067$&$94.4$\\
EB&$-0.0036$&$0.0271$&$95.3$&$-0.0019$&$0.0137$&$94.9$&$-0.0014$&$0.0067$&$94.4$\\
OLS&$0.0040$&$0.0272$&$94.6$&$0.0059$&$0.0144$&$93.9$&$0.0066$&$0.0083$&$90.1$\\
\bottomrule
\end{tabular*}
\end{table}

In the second experiment we retained the hexagon and both slope regressions. We generated a normal intercept conditional on the covariate design and $Z$, normal slope innovations and independent normal response errors (\S\,S5.1). We fitted the correctly specified joint model by maximum likelihood (ML) and substituted empirical Bayes predictions from this fit in both regressions (EB). At $G=4000$ the mean estimates of $\delta_{11}$ by ML, ERF, EB and OLS were 0.4493, 0.4494, 0.4595 and 0.4133, with coverage of marginal 95\% Wald intervals of 94.6, 94.7, 86.9 and 11.2\%, respectively. The corresponding means for $\delta_{22}$ were 0.3501, 0.3501, 0.3487 and 0.3565. Table~\ref{simtab} reports median errors because a nearly singular estimated moment matrix can produce extreme estimates (\S\,S4.2). At $G=250$, ML had smaller median absolute errors than ERF for both coefficients. At $G=4000$, the median absolute errors for ERF and ML were 0.0085 and 0.0079 for $\delta_{11}$ and 0.0067 and 0.0066 for $\delta_{22}$, respectively.

\section{Applications to birthweight and child growth}
\subsection{Birthweight and hospital volume in Brazil}

We used Brazil's live birth registry, the Sistema de Informa\c{c}\~oes sobre Nascidos Vivos (SINASC) \citep{sinasc}, to estimate how the difference in mean birthweight between caesarean and vaginal deliveries varied with hospital volume. We measured volume by the number $N_{\rm prev}$ of singleton live births in 2017 and required $N_{\rm prev}>0$. For each month of 2018 we retained singleton live births weighing 500--6000\,g in hospitals with at least ten such births by each mode of delivery that month. We analysed each month separately, with eligible hospitals as clusters. The 1662 hospitals contributed 15\,888 hospital months and 2\,370\,726 births, with a median of 109 births per hospital month (quartiles 58 and 198).

We subtracted 3200\,g from each birthweight and divided by 200\,g. Let $A$ and $H$ denote the underlying means on this scale for vaginal and caesarean deliveries, respectively, in a given hospital and month. Each month we projected the gap $B=H-A$ on $r$ in (\ref{proj}) with $Z=\log_2(N_{\rm prev}/1000)$, weighting eligible hospitals equally. Doubling $N_{\rm prev}$ increases $Z$ by one. At a vaginal mean of 3200\,g ($A=0$), the coefficient $\delta_\ell$ of $Z$ in month $\ell$ is the fitted gap at volume $2N_{\rm prev}$ minus that at $N_{\rm prev}$. Averaging the twelve monthly coefficients with equal weights and multiplying by 200 to return to grams gives the annual contrast
\begin{equation}\label{birthcontrast}
 \Delta=\frac{200}{12}\sum_{\ell=1}^{12}\delta_\ell .
\end{equation}
This contrast describes an association across hospitals. Referral patterns and indications for caesarean delivery can differ even at a common vaginal mean.

\subsection{Two rounds of aggregation}

We used the public records to compute the totals that hospitals would send in two rounds of aggregation. To solve the ERF estimating equations, the analyst needs only these totals across hospitals, without individual records or hospital-specific tables. Pooling limits disclosure without guaranteeing confidentiality.

Before linking to volume, each hospital can prepare seven entries per month,
\[
 U_1,\quad U_2,\quad U_3,\quad U_4,\quad \bar Y_1,\quad U_1\bar Y_1,\quad U_2\bar Y_1 ,
\]
where $U_j=V_j$ in (\ref{sym}) averages products over $j$ distinct vaginal births and $\bar Y_1$ is the sample mean for caesarean deliveries. If the hospital can multiply summaries later, it need only save the first five entries. The differences $\bar Y_1-U_1$, $U_1\bar Y_1-U_2$ and $U_2\bar Y_1-U_3$ estimate $B,AB,A^2B$, respectively, as in \S\,4.4. Conditional on the underlying distributions, stratum sizes and $Z$, we assume independent births with a common birthweight distribution within each delivery mode. The stratum sizes may depend on the random coefficients.

In the first round after linkage, hospitals weight the seven entries and a constant by powers of $Z$. Each month the distinct products in $rr^\tp$ require 12 pooled totals and $rH$ requires five more (\S\,S6.1). As $r$ includes $A$, replacing $B=H-A$ by $H$ changes only the coefficient of $A$. The analyst thus solves the equations from 17 totals per month, or 204 over twelve months.

In the second round the analyst returns the derivatives of $\hat\Delta$ with respect to these totals. Each hospital multiplies its contributions by these derivatives, sums over entries and eligible months, then squares the sum. Summing the squares across independent hospitals estimates the variance while allowing dependence across months within each hospital. Thus the 204 totals and one sum of squares, 205 pooled numbers in all, suffice for $\hat\Delta$ and its standard error.

For comparison, we fitted monthly models by joint maximum likelihood (ML) using stratum sizes, sums and sums of squares by hospital and delivery mode, together with $Z$. We assumed that the random coefficients were independent of the stratum sizes given $Z$, with normal laws for $A$ given $Z$ and $H$ given $A,Z$. The conditional mean of $H$ was linear in $r$ and hence quadratic in $A$. We assumed normal errors within delivery modes. We also regressed the difference between empirical Bayes predictions of $H$ and $A$ from this fit on $r$ evaluated at the predicted intercept and observed $Z$ (EB, \S\,S6.2).

\subsection{Estimated difference per doubling of hospital volume}

At a vaginal mean of 3200\,g, the fitted difference in mean birthweight between caesarean and vaginal deliveries was 12.54\,g smaller in hospitals with twice the volume (ERF, Table~\ref{birthtab}). The corresponding reductions were 12.36\,g by ML and 9.67\,g by EB. The ML and ERF estimates differed by 0.18\,g. The EB estimate was 23\% smaller in magnitude than the ERF estimate. The 95\% interval for the difference between the ERF and EB estimates, based on within-hospital differences in their contributions (\S\S\,S4.1, S6.2), included zero.

\begin{table}[htbp]
\caption{Fitted birthweight gap at volume $2N_{\rm prev}$ minus that at $N_{\rm prev}$ (g), at a vaginal mean of 3200\,g. Pooled totals suffice for the ERF estimate and its standard error. Joint maximum likelihood (ML) and regression on empirical Bayes predictions (EB) also use hospital-specific summaries. Standard errors allow for dependence across months within hospitals and, for EB, estimation of the prediction rule. Paired differences use unrounded estimates. Intervals are unadjusted for exploration (\S\,S6.2)}
\label{birthtab}
\centering\small
\begin{tabular*}{.88\linewidth}{@{\extracolsep{\fill}}lrrr@{}}
\toprule
Method or difference&Estimate&Standard error&95\% interval\\
\midrule
ML&$-12.36$&1.99&$[-16.27,-8.45]$\\
ERF&$-12.54$&1.65&$[-15.78,-9.30]$\\
EB&$-9.67$&2.12&$[-13.84,-5.51]$\\
\midrule
ML $-$ ERF&$0.18$&1.45&$[-2.66,3.01]$\\
ERF $-$ EB&$-2.86$&1.57&$[-5.94,0.22]$\\
ML $-$ EB&$-2.69$&0.42&$[-3.52,-1.86]$\\
\bottomrule
\end{tabular*}
\end{table}

\subsection{Two measurements per child in Bangladesh}

In the Water, Sanitation and Hygiene (WASH) Benefits Bangladesh trial \citep{washdata}, we regressed the underlying cluster mean $H$ of the length or height score on the underlying cluster mean $A$ of the body mass index score. Each cluster contributed four to eight children, each with both age-standardized scores. We compared 175 clusters assigned to combined water, sanitation and handwashing interventions, with or without nutrition ($Z=1$), with 530 in the remaining arms ($Z=0$). With linear adjustment, the coefficient $\eta$ of $AZ$ is the difference in slopes of $H$ on $A$.

We multiplied one child's body mass index score by another child's length or height score. This product estimates $AH$ without bias under conditional independence across children with common conditional means, even if a child's two scores are dependent (Theorem~S1 with $d=1$, \S\S\,S6.3, S10.1).

The ERF estimates of the slopes were $-0.304$ for the combined interventions and $0.550$ for the remaining arms. Their difference was $-0.854$ (standard error $0.359$ based on 90 randomization blocks), compared with $-0.967$ by ML and $-1.208$ by EB (Table~S1). The 95\% interval for ERF minus EB, pairing contributions by randomization block, was $[0.060,0.649]$. Both scores use length or height measured after assignment. This exploratory comparison describes an association between cluster means.

\section{Regression on the link scale from binary responses}\label{structured}
\subsection{How many observations are needed at each covariate value?}

At specified covariate values, products of binary responses from distinct individuals in a cluster estimate moments of success probabilities without bias. For logit or probit these moments need not identify the regression of a random slope on the link scale, even when its conditional mean given the intercept and $Z$ is polynomial and its conditional variance is a known constant (\S\,S7.3). We show how restrictions on conditional means and the scale factors defined below allow these moments to identify all slope regressions using the same reference observations. With randomly assigned thresholds (\S\,7.4) we can recover the regression equations directly as in \S\,4.1.

In each cluster we observe $N_j$ individuals at each of $p+1$ specified values of the individual covariates. Call $x_0=0$ the reference point and $x_1,\ldots,x_p$ the comparison points. Binning continuous covariates need not suffice, since linear predictors can differ within a bin. Suppose the matrix $X_{\rm c}$ with rows $x_j^\tp$ for $j=1,\ldots,p$ is nonsingular. Let $H_j=A+x_j^\tp B$ and $\varpi_j=\Lambda(H_j)$, where $\Lambda=g_{\rm link}^{-1}$ is the strictly increasing inverse of the link $g_{\rm link}$ in \S\,3.5. Thus $H_0=A$ and $\varpi_j$ is the success probability at $x_j$. Given $A,B,Z$, the success counts $K_j$ are independent binomials with sizes $N_j$ and probabilities $\varpi_j$. We take the $N_j$ as given (\S\,S8.1).

Write $\E_z,\V_z$ for expectation and variance given $Z=z$. For almost every $z$, suppose the first $k_0$ conditional moments of $\varpi_0$ determine the conditional law $F_z$ of $A$ given $Z=z$ within a specified family. Take $k_0=0$ if $F_z$ is known. For each $j\ge1$ suppose
\[
 \E_z(H_j\mid A)=b_{jz}(A),\qquad
 \E_z(\varpi_j\mid A)=M_{jz}\{\widetilde b_{jz}(A)\},\qquad \widetilde b_{jz}=\kappa_{jz} b_{jz},
\]
where $b_{jz}$ is a polynomial of degree at most $d$, $M_{jz}$ is known and strictly increasing, and $\kappa_{jz}>0$. The scale factor $\kappa_{jz}$ accounts for averaging the inverse link over the residual $\epsilon_{jz}=H_j-b_{jz}(A)$. For probit with a normal residual independent of $A$ given $Z=z$, for instance, $\kappa_{jz}=(1+\V_z\epsilon_{jz})^{-1/2}$ and $M_{jz}=\Lambda$. If a scale factor is unknown, assume that for fixed $F_z,\widetilde b_{jz}$ the moment $\E_z(\varpi_j^2)$ is a known one-to-one function of $\kappa_{jz}$.

\begin{theorem}\label{recover}
Consider the projection $\Theta_d$ of \S\,2.1 on the link scale. Suppose $F_z$ has at least $d+1$ support points for almost every $z$, $\Gm_d>0$ and $\E(\|r_d\|^2+\|B\|^2)<\infty$.

\noindent (i) Under the preceding assumptions, $N_0\ge\max(k_0,d)$ and $N_j\ge1$ for $j\ge1$ suffice to identify $\Theta_d$ if all scale factors are known. For each unknown factor it suffices to add a second observation at one comparison point with that factor, even if several points share it. Besides the reference moments, we use $\E_z(\varpi_0^\ell\varpi_j)$ for $\ell=0,\ldots,d$ at each comparison point and $\E_z(\varpi_j^2)$ at one replicated point per unknown factor.

\noindent (ii) Given $Z=z$, let $A=\mu_z+\sigma_z W_A$ with $\sigma_z>0$ and $W_A$ of known law. Let each $\epsilon_{jz}$ be independent of $A$ with a centred normal distribution for probit or a bridge distribution for logit \citep{wanglouis}. Then $k_0=2$ suffices, with $M_{jz}=\Lambda$. Suppose $\mu_z,\sigma_z$ are unknown and each $N_j$ is positive and common across clusters. For quadratic adjustment with standard normal $W_A$, the minimum numbers of individuals per cluster for identifying $\Theta_2$ are $p+2$, $p+3$ and $2p+2$ for known scale factors, one common unknown factor and separately unknown factors, respectively. These minima hold even when the quadratic coefficients are common across $z$. For $d\ge2$, the minimum totals that guarantee identification of $\Theta_d$ for every admissible known standardized law of $W_A$ are $d+p$, $d+p+1$ and $d+2p$, respectively.
\end{theorem}

At each comparison point the cross-moments identify $\widetilde b_{jz}$. The difference of two candidate polynomials changes sign at most $d$ times. We can choose a polynomial in $\varpi_0$ of degree at most $d$ with the same sign as this difference wherever it is nonzero. Since $M_{jz}$ is strictly increasing and $F_z$ has at least $d+1$ support points, multiplying this polynomial by the difference in conditional success probabilities gives a positive expectation for distinct candidates. Equal cross-moments would make that expectation zero (\S\,S8.1). Once the scale factors are recovered, stack $\widetilde b_{jz}(A)/\kappa_{jz}$ in a column $b_*(A,z)$. Then
\[
 \E_z(B\mid A)=X_{\rm c}^{-1}\{b_*(A,z)-A\one_p\},
\]
where $\one_p$ is the vector of ones. Projecting this conditional mean on $r_d$ identifies $\Theta_d$. For $d\ge2$ the coefficients of $A^2,\ldots,A^d$ in $b_*$ may vary with $z$ even though the projection uses common coefficients for these powers. Dependence among the comparison residuals is allowed.

\subsection{Why a second response matters}

In Theorem~\ref{recover}(ii) the first two moments of $\varpi_0$ identify $\mu_z,\sigma_z$ even for discrete $W_A$. At a comparison point, a second response identifies the scale factor through the probability of two successes. At a given $j,z$, write $\widetilde b,\kappa,\epsilon$ for $\widetilde b_{jz},\kappa_{jz},\epsilon_{jz}$ and put $\bar\varpi=\Lambda\{\widetilde b(A)\}$. For probit the joint probability given $A,Z$ is the bivariate standard normal distribution function at $(\widetilde b(A),\widetilde b(A))$ with correlation $1-\kappa^2$. It decreases strictly with $\kappa$ at fixed $\widetilde b$. For logit, differentiating the bridge identity $\E_z\Lambda(t+\epsilon)=\Lambda(\kappa t)$ \citep{wanglouis,kenward} gives $\E_z(\varpi_j^2\mid A)=\bar\varpi-\kappa\bar\varpi(1-\bar\varpi)$, also strictly decreasing in $\kappa$.

To see why fewer observations than in Theorem~\ref{recover}(ii) can fail for quadratic adjustment, take mutually independent comparison residuals jointly independent of $A$ given $Z$. With one response at a point having its own unknown scale factor, multiplying $b_{jz}$ by $\rho_*>1$ and dividing $\kappa_{jz}$ by $\rho_*$ preserves the joint law of the success counts. For a shared factor apply this change at every comparison point if all have one response. With one reference response, take $A$ centred normal and $b_{jz}(a)=\alpha_j+\gamma_j a^2$. Replacing $A$ by $\rho_*A$ and $\gamma_j$ by $\gamma_j/\rho_*^2$ preserves every $H_j$ for $j\ge1$ and the reference success probability $1/2$ given $|A|,Z$. In each construction the count distribution is unchanged while a nonzero quadratic coefficient can change, so $\Theta_2$ is not identified (\S\,S8.2).

With one comparison point, \S\,S8.4 gives two further results within each category of $Z$. Under joint normality of $(A,H)$, five moments suffice for linear regression. For logit with the intercept model of Theorem~\ref{recover}(ii) and a normal residual of unknown variance, the six moments in \S\,S8.3 identify the regression locally when the conditional mean of $H$ given $A$ is near a constant.

To estimate $\varpi_j^\ell$ without bias we use the ratio of falling factorials $(K_j)_\ell/(N_j)_\ell$ for $0\le\ell\le N_j$. We multiply ratios from different points within a cluster to estimate products such as $\varpi_0^\ell\varpi_j$. With $q_\kappa$ unknown scale factors, counting each shared factor once, Theorem~\ref{recover}(i) uses $k_0+p(d+1)+q_\kappa$ conditional moments. For quadratic adjustment in part (ii) this gives $2+4p$ moments with separate unknown factors and $3+3p$ with a common unknown factor. For continuous $Z$ we fit a finite-dimensional model for these conditional moments by least squares. We use the fitted model to compute the normal equations at each observed value of $Z$, average them over these values and solve for $\Theta_d$. Section S8.3 gives conditions for consistency and asymptotic normality, a rank criterion and standard errors accounting for both the fit and averaging over $Z$.

\subsection{Estimating two slope regressions from five binary responses}\label{glmmstudy}

We simulated logit and probit mixed models to estimate how a continuous cluster characteristic $Z$ predicts two random slopes after quadratic adjustment for $A$. We drew $Z$ uniformly on $[-1,1]$ and $A\mid Z$ from a normal distribution with mean $0.6Z$ and variance one. We used independent bridge residuals for logit and independent normal residuals for probit. The two comparison points shared a scale factor $\kappa=0.75$, which we estimated. We observed two responses at $(0,0)$, two at $(1,0)$ and one at $(0,1)$. These five individuals per cluster attain the minimum for the model with a shared scale factor in Theorem~\ref{recover}(ii).

At each comparison point, three cross-moments identify a scaled quadratic in $A$ once the intercept distribution is known. Two reference moments identify this distribution. The probability of two successes at $(1,0)$ identifies the scale factor at both points. We fitted these nine conditional moments by least squares. In the fitted model, the intercept mean and the six coefficients of the two scaled quadratics are affine in $Z$. Variation in $Z$ identifies two coefficients for each of these seven functions. The constant intercept standard deviation and shared scale factor bring the total to 16 parameters (\S\,S5.2).

We compared the nine-moment estimator, joint maximum likelihood and regression on empirical Bayes predictions. All three used the same three success counts and $Z$ per cluster. The likelihood used all $3\times3\times2=18$ count patterns and assumed independent comparison residuals. The nine moments require only the marginal residual laws given $A,Z$. For the first two methods we projected the conditional mean slopes, whose curvature varied with $Z$, on $(1,Z,A,ZA,A^2)$. The targets $\delta_1=0.35$ and $\delta_2=-0.30$ are the changes per unit of $Z$ at $A=0$ in these population projections (\S\,S5.2). Each projection has a coefficient on $A^2$ that is constant across $Z$, so these changes can differ from those in the conditional means before projection. For the third method we substituted empirical Bayes predictions of $A,B_1,B_2$ from the likelihood fit in both regressions.

\begin{table}[htbp]
\caption{Coefficients of $Z$ in the two projected slope regressions with five binary responses per cluster. ML denotes joint maximum likelihood, Mom.\ the nine-moment estimator and EB regression on empirical Bayes predictions. Means, root mean squared errors (RMSEs) and coverage (\%) of marginal 95\% Wald intervals use all 500 samples for each link and cluster count $G$. Section S5.2 gives interval widths}
\label{glmmcomp}
\centering\small\setlength{\tabcolsep}{2.1pt}
\begin{tabular*}{\linewidth}{@{\extracolsep{\fill}}lrrrrrrrrrr@{}}
\toprule
&&\multicolumn{3}{c}{Mean estimate}&\multicolumn{3}{c}{RMSE}&\multicolumn{3}{c}{Coverage}\\
\cmidrule(lr){3-5}\cmidrule(lr){6-8}\cmidrule(lr){9-11}
Link&$G$&ML&Mom.&EB&ML&Mom.&EB&ML&Mom.&EB\\
\midrule
\multicolumn{11}{@{}l}{First slope, $\delta_1=0.35$}\\
Logit&30\,000&0.348&0.343&0.150&0.029&0.036&0.204&92.2&92.6&0.0\\
&300\,000&0.351&0.350&0.152&0.009&0.010&0.199&96.4&95.6&0.0\\
Probit&30\,000&0.350&0.347&0.277&0.018&0.028&0.075&94.8&92.0&2.8\\
&300\,000&0.350&0.350&0.277&0.005&0.007&0.074&95.4&93.8&0.0\\
\midrule
\multicolumn{11}{@{}l}{Second slope, $\delta_2=-0.30$}\\
Logit&30\,000&$-0.299$&$-0.304$&$-0.465$&0.035&0.046&0.171&96.2&95.4&2.6\\
&300\,000&$-0.299$&$-0.299$&$-0.466$&0.012&0.014&0.167&95.0&95.2&0.0\\
Probit&30\,000&$-0.300$&$-0.300$&$-0.366$&0.023&0.032&0.070&94.2&94.8&21.8\\
&300\,000&$-0.300$&$-0.300$&$-0.366$&0.007&0.009&0.067&96.8&96.0&0.0\\
\bottomrule
\end{tabular*}
\end{table}

Relative to EB regression, the nine-moment estimator reduced root mean squared error by 54--82\% at $G=30\,000$ and by 87--95\% at $G=300\,000$ across the two slopes and links (Table~\ref{glmmcomp}). At $G=300\,000$, both moment estimates were closer to their targets than the corresponding EB regression estimates in all 500 samples for each link. At this size the mean moment estimates were within 0.001 of both the true values and the corresponding likelihood means. The root mean squared errors of the nine-moment estimator were 1.114--1.345 times those of the maximum likelihood estimator under the correctly specified model.

\subsection{Choosing the threshold before measurement}\label{threshold}

Assigning a random threshold before each binary measurement and recording it alongside the response allows us to leave the joint law of the random coefficients unspecified. The response records whether a latent reading reaches the threshold. At $x=0,1$ let the location $\zeta$ of the reading be $A,H$, respectively, with $H=A+B$. We observe the assigned threshold $T$ and $Y=\one\{\lambda T\le\zeta+\varepsilon\}$, where the common threshold scale $\lambda>0$ converts $T$ to the units of the reading. Errors are independent standard logistic or standard normal with distribution function $\Lambda$. Thresholds are drawn independently across strata from a known density $f_T$ positive on $\R$. Errors, thresholds and $(A,H,Z)$ are mutually independent.

For known $\lambda$, one individual per stratum suffices to identify and consistently estimate the regression for any fixed degree $d$ under the moment and rank conditions of \S\,S9.1. We combine the threshold integral of \citet{lewbel} with Appell polynomials $\mathcal A_j$ satisfying $\mathcal A_0=1$ and $\E\{\mathcal A_j(\zeta+\varepsilon)\}=\zeta^j$ \citep{ta}. Put
\[
 \mathcal W_j=\mathcal A_j(0)+\frac{\lambda\mathcal A'_j(\lambda T)}{f_T(T)}\{Y-\one(T\le0)\}.
\]
Averaging over $T$ integrates the derivative from zero to the reading $\zeta+\varepsilon$, giving $\mathcal A_j(\zeta+\varepsilon)$. Thus $\E(\mathcal W_j\mid\zeta)=\zeta^j$. From the reference observation, $\mathcal W_j$ estimates $A^j$ for $0\le j\le2d$. For $j\le d$, multiplying it by $\mathcal W_1$ from the comparison observation estimates $A^jH$. We solve the normal equations for $H$ and subtract one from the coefficient of $A$ to obtain the regression of $B$ (\S\,S9.1).

For unknown $\lambda$, assign a shared threshold to two individuals in one stratum and an independent threshold to one in the other. The disagreement indicator of the pair divided by $2f_T(T)$ has conditional expectation $C_\Lambda/\lambda$ given $\zeta$, where $C_\Lambda=1$ for logit and $1/\sqrt\pi$ for probit. When the sample average of this statistic is positive, we estimate $\lambda$ by dividing $C_\Lambda$ by that average. Section S9 gives standard errors and adapts differencing \citep{arellano} to independent thresholds. With positive stratum sizes common across clusters and no external calibration, three individuals per cluster are necessary and sufficient to identify the full quadratic projection. With one individual per stratum and unknown $\lambda$, the same observable law can give coefficients of $Z$ equal to 1 or 2 and coefficients of $A$ equal to $0.20$ or $-0.25$, respectively (\S\,S9.3).

\section{Discussion}

The individual covariates and the degree of adjustment for the random intercept in the planned regression determine which summaries to keep. A prediction may determine the sample mean without supplying the correction needed to estimate the square of the underlying mean. For linear adjustment with two strata, the reference stratum size and sample variance supply this correction when both sample means can be recovered. For quadratic adjustment even the direction of the association can depend on the fourth moment of the random intercept.

In Brazil we can sum the entries of the estimating equations across hospitals before solving for the ERF estimate. We need neither a specified distribution for the random effects nor independence between these effects and the numbers of births. The Gaussian likelihood conditional on log volume, by contrast, uses hospital-specific numbers of births, sums and sums of squares by month and delivery mode (\S\,S6.2). Compared with the ERF estimates, EB regression gave a smaller absolute change in the birthweight gap per doubling of volume in Brazil and a larger absolute difference in slopes in Bangladesh. Neither population contrast is known, so these estimates alone cannot establish which method has less bias. The simulations in \S\S\,5 and~\ref{glmmstudy} compare the methods against known targets.

Before discarding records, investigators can specify the individual covariates and the highest degree of adjustment of interest. Provided the sampling assumptions hold after linkage, the same summaries can then serve several later choices of cluster characteristics. The summaries need not determine the joint distribution of the random effects. In \S\,2.2 the joint law of $Z$ and the two success counts identifies the regression but leaves the conditional variance of the slope given $A,Z$ undetermined. For binary responses, investigators should also decide whether the regression concerns probabilities or coefficients on the link scale. Estimation on the link scale can require a second observation at specific values of the individual covariates (\S\,7).

\section*{Statement on AI use}
During the preparation of this work the author used ChatGPT and Codex (OpenAI, GPT-6) in order to assist with drafting, derivations, literature searches and numerical programming and computation, and used comments from Claude (Anthropic, Fable 5.2) on structure and readability. The author takes full responsibility for the content of the publication.
\section*{Acknowledgement}
The author is also affiliated with the London School of Economics and Political Science and RIKEN. This work was supported by JSPS KAKENHI Grant Number 25K21651 and JST CREST Grant Number JPMJCR2665. The author has no conflicts of interest to declare.
\section*{Supplementary material}
The Supplementary Material includes proofs, moment bounds, reporting designs, methods for serial dependence, details of the simulations and applications, and a replication archive.
\section*{Data availability}
The replication archive contains code, aggregate summaries and checksums for the public SINASC and WASH Benefits files \citep{sinasc,washdata}. It contains no individual records. The pooled totals reproduce the ERF estimates and standard errors in Tables~\ref{birthtab} and S1. Additional aggregates in the archive reproduce the other estimates and paired comparisons in Table~S1. The public birth files allow reconstruction of all three fits and paired comparisons in Table~\ref{birthtab}.

\begingroup
\small
\pdfbookmark[1]{References}{paper.bib}

\endgroup

\clearpage
\setcounter{section}{0}
\setcounter{theorem}{0}
\setcounter{proposition}{0}
\setcounter{equation}{0}
\setcounter{table}{0}
\renewcommand{\thesection}{S\arabic{section}}
\renewcommand{\thetheorem}{S\arabic{theorem}}
\renewcommand{\theproposition}{S\arabic{proposition}}
\renewcommand{\theequation}{S\arabic{equation}}
\renewcommand{\thetable}{S\arabic{table}}
\renewcommand{\theHsection}{S\arabic{section}}
\renewcommand{\theHtheorem}{S\arabic{theorem}}
\renewcommand{\theHproposition}{S\arabic{proposition}}
\renewcommand{\theHequation}{S\arabic{equation}}
\renewcommand{\theHtable}{S\arabic{table}}
\fancyhead[L]{\small\itshape Supplementary material}
\thispagestyle{plain}
\pdfbookmark[1]{Supplementary material}{supp}
\begin{center}
{\large\bfseries\color{ink}Supplementary material\par}
\vspace{7pt}
{\fontsize{16}{19}\selectfont\bfseries\paperheading\par}
\vspace{6pt}
Takahiro Hoshino\par
\end{center}
\noindent
Sections S7.1 and S7.5 prove Theorem~1(i). Sections S7.5--S7.6 give the design criterion in part (ii), its extensions and the minimum dimension for weighted averages. Sections S1.1--S1.3 prove parts (ii) and (iii) for group means, and \S\,S1.4 proves Proposition~1. Sections S2--S6 give constructions, bounds, inference and numerical details. Sections S7--S10 cover count data, Theorem~2, assigned thresholds and serial dependence (Theorem~\ref{serialgeneral}).

\section{Identification from group means and estimation from summaries}
\subsection{Proof of Theorem 1(ii) for group means}

Fix $N,M$ and $1\le k\le N$. To identify $\E(A^k)$ we ask whether the coefficient of $y_1^\star\cdots y_k^\star$ remains recoverable when all variables in the same group are set equal. For reference observations $Y_{0i}$ and indeterminates $y^\star=(y_1^\star,\ldots,y_N^\star)$ define
\[
 F_P(y^\star)=\frac{1}{k!}\E\{(\textstyle\sum_i y_i^\star Y_{0i})^k\mid P,Z\}.
\]
This belongs to the space $\mathcal S_k$ of symmetric homogeneous polynomials of degree $k$ in $N$ variables. For $F\in\mathcal S_k$ let $\ell_k F$ denote the coefficient of $y_1^\star\cdots y_k^\star$. The $k!$ permutations of the first $k$ indices and conditional independence give $\ell_kF_P=A^k$.

A partition $m=(m_1,\ldots,m_R)$ forces the observations in each group to have a common argument $z_r^\star$ for group $r$. Write $z^\star=(z_1^\star,\ldots,z_R^\star)$. With $\D$ the set of permitted partitions, define
\[
 T_mF(z^\star)=F(\underbrace{z_1^\star,\ldots,z_1^\star}_{m_1},\ldots,\underbrace{z_R^\star,\ldots,z_R^\star}_{m_R}),
 \qquad T_\D F=(T_m F:m\in\D).
\]
Polynomials with the same restrictions differ by an element of $\ker T_\D$. Thus the restrictions determine $\ell_k F$ exactly under the \emph{kernel condition of order $k$},
\[
 \ker T_\D\subseteq\ker\ell_k\quad\text{on }\mathcal S_k.
\]
We show that this condition characterizes identification of $\E(A^k)$ (\S\,S2.2 gives a rank test).

\begin{proof}
\emph{Construction.} Given the assigned partition $m$, observe the polynomial
\[
 \mathcal C_m(z^\star)=\frac{1}{k!}\Big(\sum_{r=1}^{R}m_rz_r^\star L_r\Big)^k .
\]
Since the reference observations are identically distributed and independent given $P,Z$, their random allocation gives $\E\{\mathcal C_m(z^\star)\mid P,Z,m\}=T_mF_P$.

Under the kernel condition, $T_\D F\mapsto\ell_k F$ is a well-defined linear functional on the image of $T_\D$. Extend it to the direct sum of the polynomial spaces for the partitions. Its component functionals $\mathcal B_m$ then satisfy
\[
 \ell_kF=\sum_{m\in\D}\mathcal B_m(T_mF).
\]
We observe only the term for the assigned $m$, so we use $U_k=\mathcal B_m(\mathcal C_m)/\pi_m$. The coefficients of $\mathcal C_m$ are homogeneous polynomials of degree $k$ in the means. Averaging over sampling and assignment gives $\E(U_k\mid P,Z)=\sum_m \mathcal B_m(T_m F_P)=A^k$.

To obtain the lower orders, suppose that $F\in\mathcal S_j$ violates the condition at some $j<k$. Then $F(y^\star)(\sum_i y_i^\star)^{k-j}$ still vanishes after every grouping. Its coefficient of $y_1^\star\cdots y_k^\star$ is $\binom{k}{j}(k-j)!\,\ell_jF$, since any $j$ of the $k$ indices may come from $F$. This contradicts the condition at order $k$. Thus the estimators exist at all lower orders. Their expectations give the desired moments.

\emph{Two indistinguishable populations.} If the kernel condition fails, choose $F\in\mathcal S_k$ with $T_\D F=0$ and $\ell_kF\ne0$. Consider reference laws $\mathbf p=(p_0,\ldots,p_k)$ on $0,\ldots,k$. Write $G_{\mathbf p}(z)=\sum_{l=0}^k p_lz^l$ for the probability generating function of one observation and $A(\mathbf p)=G_{\mathbf p}'(1)$ for its mean. For $\one=(1,\ldots,1)\in\R^N$, there is a finitely supported signed measure $\nu$ on these probability vectors such that
\begin{equation}\label{polar}
 F(y^\star-\one)=\int\prod_{i=1}^N G_{\mathbf p}(y_i^\star)\,\mathrm d\nu(\mathbf p).
\end{equation}
Indeed, the left side has a symmetric coefficient array indexed by exponents $0,\ldots,k$ in each variable. On the right, the array of the product is $\mathbf p^{\otimes N}$. These arrays span the symmetric arrays. Otherwise a nonzero linear functional on the latter space would vanish on every $\mathbf p^{\otimes N}$. Applied to $\mathbf p^{\otimes N}$ it gives a homogeneous polynomial zero on the probability simplex, hence on the positive orthant by homogeneity. Since the polynomial is identically zero, all its coefficients vanish, contradicting the choice of the functional. Finite-dimensional linear algebra now gives (\ref{polar}).

Setting $y^\star=\one$ gives $\int\mathrm d\nu=0$. Equating the arguments within each group makes the left side of (\ref{polar}) zero. On the right, $G_{\mathbf p}(z_r^\star)^{m_r}$ is the generating function of the total in group $r$. Hence the joint generating functions of the group totals agree for the normalized positive and negative parts of $\nu$, for every permitted partition. Give both populations the same fixed $Z$ and the same comparison distribution, independent of the reference law. Then the complete reports have the same distribution.

Differentiating (\ref{polar}) at $\one$ in $j$ distinct coordinates gives
\begin{equation}\label{signed}
 \int A(\mathbf p)^j\,\mathrm d\nu(\mathbf p)=0\quad (j=0,\ldots,k-1),\qquad
 \int A(\mathbf p)^k\,\mathrm d\nu(\mathbf p)=\ell_kF\ne0 .
\end{equation}
The two mixing distributions thus disagree on $\E(A^k)$. An affine map $y\mapsto a+\tau y$, $\tau\ne0$, places the support points $0,\ldots,k$ in the interior of the prescribed outcome interval and scales the difference in $k$th moments by $\tau^k$ since all lower moments agree. This proves necessity.

\emph{Orders above the sample size.} For $k>N$, even the full sample of $N$ Bernoulli observations with random success probability $w$ has a distribution depending only on the first $N$ moments of $w$. Choose $k+1$ equally spaced points $w_i$ in $(0,1)$. The signed measure with mass $(-1)^{k-i}\binom{k}{i}$ at $w_i$, $i=0,\ldots,k$, integrates all powers below $k$ to zero and $w^k$ to $k!$ times the spacing raised to power $k$. Its normalized positive and negative parts give the desired counterexample.

Both constructions also permit outcome densities. After translating and rescaling into the interior of the interval, add independent copies of centred continuous noise with a density and sufficiently small bounded support to all outcomes. The conditional means are unchanged. Given the partition, convolution with the same noise law for the group totals and the comparison total preserves equality of the report laws.
\end{proof}

\subsection{Proof of Theorem 1(iii). Distinct sizes and the limit for two groups}

\begin{proof}
\emph{Interpolation.} Expand the $j$th power of a sum of $n$ independent reference observations, conditional on $P,Z,m$. Terms with $l$ distinct indices have multiplicities proportional to $(n)_l=n(n-1)\cdots(n-l+1)$, and their expectations depend only on the corresponding moments of $P_0$. After division by $n^j$ the result is a polynomial of degree at most $j-1$ in $1/n$. Only the terms with $l=j$ contribute to the constant coefficient, and their total contribution is $(n)_jA^j/n^j$. This proves (3) of the main paper.

For $j\le q$ choose $j$ sizes $\mathcal I_j\subseteq\mathcal L$. For each $n\in\mathcal I_j$, fix a partition $m(n)$ and one way of forming $\bar L(n)$ under it. Interpolation at $1/n=0$ gives the constant coefficient $A^j$. Substituting the observed powers for their expectations and accounting for the probability of each assignment gives
\[
 U_j=\sum_{n\in\mathcal I_j}\left\{\prod_{s\in\mathcal I_j\setminus\{n\}}\frac{n}{n-s}\right\}
 \frac{1\{m=m(n)\}}{\pi_{m(n)}}\bar L(n)^j .
\]
Only terms with $m(n)=m$ enter. The expectation over assignment cancels each inverse probability, so $\E(U_j\mid P,Z)=A^j$.

\emph{Necessity with at most two groups.} If $q=N$, nonidentification above order $N$ follows from \S\,S1.1. Otherwise set $k_q=q+1\le N$. It suffices to construct a symmetric homogeneous polynomial $F$ of degree $k_q$ that vanishes after every permitted grouping but has $\ell_{k_q} F\ne0$. Indeed, the kernel condition at any higher order up to $N$ implies the condition at $k_q$ by the first part of \S\,S1.1.

Write $1^a,0^{N-a}$ for $a$ ones followed by $N-a$ zeros. A translation-invariant $F$ satisfies $F(x^a,y^{N-a})=(x-y)^{k_q} F(1^a,0^{N-a})$ by homogeneity. To make it vanish for every split, we seek such an $F$ with
\[
 F(1^a,0^{N-a})=Q_*(a),\qquad
 Q_*(a)=\prod_{s\in\mathcal L\cup\{0\}}(a-s),\qquad a=0,\ldots,N.
\]
For the mean of the entire reference sample, $a=N$ and $Q_*(N)=0$ because $N\in\mathcal L$. Taking complements gives $Q_*(N-a)=(-1)^{k_q}Q_*(a)$.

Put $\bar y^\star=N^{-1}\sum_i y_i^\star$, $S_l=\sum_i(y_i^\star-\bar y^\star)^l$, $u=a(N-a)$ and $v=N-2a$. On the binary vector,
\[
 S_l=u\{(N-a)^{l-1}+(-1)^l a^{l-1}\}/N^l .
\]
For even $k_q$ use $Q_*$ and for odd $k_q$ use $Q_*/v$, dividing as polynomials before evaluation. In both cases symmetry about $N/2$ gives a polynomial in $u$ of degree $\lfloor k_q/2\rfloor$ with zero constant term. For $j=1,\ldots,\lfloor k_q/2\rfloor$, the products $S_2^{j-1}S_{k_q-2j+2}$ belong to $\mathcal S_{k_q}$ and are translation invariant. Since $S_2=u/N$, their restrictions, divided by $v$ when $k_q$ is odd, have lowest terms equal to nonzero multiples of $u^j$. They span the required space by triangularity. The same linear combination of the original products gives $F$.

To compute $\ell_{k_q} F$, group the monomials by the number $h$ of distinct variables in each. On the binary vector, symmetry makes their contribution a multiple of $\binom{a}{h}$. At $h=k_q$ it equals $\ell_{k_q} F\binom{a}{k_q}$. Thus $F(1^a,0^{N-a})$ is a polynomial in $a$ of degree at most $k_q$ with leading coefficient $\ell_{k_q}F/k_q!$. It agrees with the monic $Q_*$ at $N+1>k_q$ points, so $\ell_{k_q}F=k_q!$. This violates the kernel condition at $k_q$ and proves the converse.
\end{proof}

\subsection{Proof of Theorem 1(iii). The four-size criterion and sign reversals}

\begin{proof}
\emph{Sufficiency.} With four distinct sizes, \S\,S1.2 supplies $U_0,\ldots,U_4$. Thus $\E(A^4)$ is identified, and the kernel condition at order four holds by \S\,S1.1. In each entry of $rr^\tp$, substituting $U_j$ for $A^j$ gives a conditionally unbiased estimate of the entry. In $r\bar Y_1$, the same substitution gives conditional expectation $rH$ by independence across strata. We therefore recover $\Gm$ and $\E(rH)$. Subtracting one from the coefficient of $A$ in the projection of $H$ gives the projection of $B$. This determines every coefficient contrast and both signs in Theorem~1(i).

\emph{Why fewer than four sizes violate the kernel condition.} For grouping schemes with at most two groups per partition, \S\,S1.2 gives the conclusion. Otherwise, four or more groups give at least four distinct partial sums. Three groups with two unequal sizes $n_1,n_2$ give four distinct sizes $n_1,n_2,n_1+n_2,N$. Thus with fewer than four sizes the only remaining possibility is a partition into equal thirds of size $n_3=N/3$, possibly with coarsenings. Indeed, all available sizes must belong to $\{n_3,2n_3,3n_3\}$. With the centred sums $S_j$ of \S\,S1.2 take
\[
 F=S_4-\frac{1}{2n_3}S_2^2 .
\]
For three numbers summing to zero the sum of fourth powers is half the squared sum of squares. Hence $T_m F=0$ for equal thirds and all coarsenings. Expanding the centred sums gives $\ell_4 F=-72/N^3-24/(2n_3 N^2)\ne0$.

\emph{A pair of sign reversals.} Suppose the fourth-order kernel condition fails. The signed measure $\nu$ in (\ref{signed}) changes the fourth moment of $A$ without changing its first three moments or the reported reference means in distribution. To see how this affects the regression, start with a common quadratic conditional mean of $H$ in both categories. Choose the two distributions of $A$ so that the lines projecting $A^2$ on $1,A$ differ in both intercept and slope.

Let $\mathbf p$ be a reference law on $0,\ldots,4$ and $A=A(\mathbf p)$ its mean. Given $Z=0$, give each $\mathbf p$ in the support of $\nu$ positive mass and its reflection about 2 the same mass. Add degenerate laws at 0, 2 and 4, weighting 0 and 4 equally and 2 sufficiently heavily that $A$ has mean 2 and variance $0<v<1$. Given $Z=1$ weight the degenerate laws at 0, 2 and 3 equally. Take $\Pr(Z=1)=1/2$ and draw $H\in\{0,1\}$ with
\[
 \Pr(H=1\mid \mathbf p,Z)=1/4+A^2/32.
\]
All comparison outcomes equal $H$. Initially $\gamma_0=1/32$ and $\delta=\eta=0$. Three distinct values of $A$ in each category ensure $\Gm>0$.

Add $\pm\epsilon\nu$ to the joint masses of $(\mathbf p,Z,H)$ at $Z=H=0$. For small $\epsilon>0$ both laws retain positive masses on the original support. The signed mixture of generating functions of group totals vanishes under every permitted partition by (\ref{polar}). Thus the report distributions still agree jointly with $Z$. Since $H=0$ in this cell, $\E(rH)$ is unchanged. By (\ref{signed}) the sole change in $\Gm$ is to $\Gm_{55}$, by $\Delta_4=\pm\epsilon\int A^4\,\mathrm d\nu$. In particular, $\E(A^4)$ differs between the two laws even though $\Gm$ remains positive definite under both. Thus the fourth moment is unidentified even within the class with $\Gm>0$. Theorem~1(i) then implies nonidentification of every nonzero coefficient contrast. We exhibit both sign reversals for this particular pair.

Write $\ell_{2,z}(A)$ for the linear projection of $A^2$ on $1,A$ given $Z=z$. Symmetry gives $\ell_{2,0}(A)=v-4+4A$, and fitting at $0,2,3$ gives $\ell_{2,1}(A)=(-3+20A)/7$. The perturbation preserves these lines since they depend only on moments through order three. Let $\sigma_{\rm res}^2=\E[\{A^2-\ell_{2,Z}(A)\}^2]>0$ under the initial law. The perturbed normal equation for the residualized quadratic term is
\[
 (\sigma_{\rm res}^2+\Delta_4)\gamma=\E[\{A^2-\ell_{2,Z}(A)\}H]=\sigma_{\rm res}^2/32 .
\]
Within each category the fitted line for $H-\gamma A^2$ is $1/4+(\gamma_0-\gamma)\ell_{2,z}(A)$, since the linear projection of $H$ has not changed. Subtracting the lines gives (4) of the main paper, or
\[
 (\delta,\eta)=c(25/7-v,-8/7),\qquad
 c=\gamma_0-\gamma=\Delta_4/\{32(\sigma_{\rm res}^2+\Delta_4)\}.
\]
Since $v<1$ and $\sigma_{\rm res}^2+\Delta_4>0$ for small $\epsilon$, both signs reverse. This proves the equivalence in Theorem~1(iii) for quadratic adjustment. The contrast at $A=2$ is $c(9/7-v)$, which also changes sign.

\emph{Location of the contrast.} Adding 18 to all outcomes gives integer values from 18 to 22, with positive mass at a reference mean of 20 in both categories. More generally choose an interior point $a_0$ of the prescribed outcome interval. For sufficiently small $s>0$, the transformation $Y\mapsto a_0+s(Y-2)$ places all outcomes in the interval. At any fixed $a_*$ the transformed contrast is
\[
 c\{s(9/7-v)-8(a_*-a_0)/7\}.
\]
The factor multiplying $c$ is nonzero for all but at most one choice of $s$, and the transformed coefficient of the product of the intercept and $Z$ remains $-8c/7$. Hence both signs reverse. If $a_*$ is interior to the outcome interval, set $a_0=a_*$. The contrast there is $sc(9/7-v)$, and at $A=0$ on the transformed scale the interaction is $c\{s(9/7-v)+8a_*/7\}$.

To make $a_*$ interior to both supports as well as an atom, mix each perturbed law before transformation with the same small proportion of a third law. In each category of that law let $A$ be uniform on $[1,3]$, with reference outcomes 4 with probability $A/4$ and 0 otherwise, and $H=0$. The report laws still agree. After transformation both categories retain the atom at $a_*$ and have support containing $[a_*-s,a_*+s]$. Positive definiteness and the strict sign reversals for $\delta+\eta a_*$ and $\eta$ persist by continuity. Adding independent centred continuous noise of sufficiently small bounded support to each outcome preserves equality of report laws and the conditional means.
\end{proof}

\subsection{Estimation and covariance comparisons}

We use the equation recovery functions (ERFs) and notation of \S\,4 of the main paper.

\noindent\textit{Proposition 1(i).}
\begin{proof}
For $\Gm=\E(rr^\tp)$ the argument applies to every fixed finite basis satisfying the hypotheses. By the law of large numbers $\bar Q\to\Gm$ and $\bar t^*\to\E(rV)$ in probability. Continuity of inversion gives consistency. Now assume finite second moments. On nonsingular samples $\bar Q(\hat\theta-\theta)=\bar\psi(\theta)$. By the definition of the projection, $\E\psi(\theta)=0$, so $\sqrt G\bar\psi(\theta)=O_p(1)$. Hence
\[
 \sqrt G(\hat\theta-\theta)=G^{-1/2}\sum_{g=1}^G\Gm^{-1}\psi_g(\theta)+o_p(1).
\]
The central limit theorem gives the stated limit. Applying the law of large numbers to products of entries of $Q,t^*$ gives covariance consistency. Stacking the expansions by slope gives the joint result by the multivariate central limit theorem.
\end{proof}

\noindent\textit{Regularization and bias.}
A nearly singular $\bar Q$ can give an estimator with no finite mean (\S\,S4.2). For a fixed choice of basis and measurement units, replace each eigenvalue $\lambda^{Q}_i$ of the symmetric matrix $\bar Q$ by $\max(\lambda^{Q}_i,G^{-1/2})$, keeping its eigenvectors. Write $\bar Q_{\rm reg}$ for the resulting matrix. For any fixed vector $\zeta_{\rm reg}$ of the same dimension as $\theta$, put
\[
 \tilde\theta=\bar Q_{\rm reg}^{-1}(\bar t^*+\bar Q \zeta_{\rm reg})-\zeta_{\rm reg} .
\]
The choice $\zeta_{\rm reg}=0$ regularizes the equation for the slope directly. With two strata, let $\mathbf e_A$ select $A$ in $r_d$, at position $\dim(Z)+2$. Choosing $\zeta_{\rm reg}=\mathbf e_A$ regularizes the equation for $H$ since $t=t^*+Q\mathbf e_A$ estimates $r_dH$. This gives $\bar Q_{\rm reg}^{-1}\bar t-\mathbf e_3$ for scalar $Z$. These choices agree when the eigenvalue floor is inactive but can differ otherwise. Rescaling the variables can change which eigenvalues fall below the floor.

Under the second moment assumptions of Proposition~1(i), $\tilde\theta$ has finite second moments for every $G$ and $\Pr(\tilde\theta=\hat\theta)\to1$ as $G$ grows. Thus the asymptotic distribution and covariance estimator in part (i) apply also to $\tilde\theta$.
If, in addition, the entries of $Q,t^*$ have finite sixth moments, then for $u=\tilde\theta-\theta$,
\[
 \E u=-G^{-1}\Gm^{-1}\E\{(Q-\Gm)\Gm^{-1}\psi(\theta)\}
       +O(G^{-3/2}),\qquad
 G\E(uu^\tp)\longrightarrow\Gm^{-1}\Omega\Gm^{-1}.
\]

\begin{proof}
We have $\|\bar Q_{\rm reg}^{-1}\|\le\sqrt G$ and $\bar t^*+\bar Q \zeta_{\rm reg}$ has finite second moments. Hence so does $\tilde\theta$ at every $G$. Since $\Gm>0$, the floor is inactive with probability tending to one. The same asymptotic linear expansion and limiting distribution therefore hold for $\tilde\theta$.

For the expansion, use the operator norm for matrices and the Euclidean norm for vectors. Put $E_G=\bar Q-\Gm$, $v_G=\bar\psi(\theta)$, $a=\theta+\zeta_{\rm reg}$ and $\mathcal E_G=\|E_G\|+\|v_G\|$. The sixth moment assumption gives $\E \mathcal E_G^6=O(G^{-3})$ since every nonzero term in the expectation of a sixth power of a centred sum uses at most three distinct indices. Let $c$ be half the smallest eigenvalue of $\Gm$. For $\mathcal E_G<c$ and large $G$ the floor is inactive. Expanding the inverse twice gives
\[
 \tilde\theta-\theta=\Gm^{-1}v_G-\Gm^{-1}E_G\Gm^{-1}v_G+O(\mathcal E_G^3).
\]
For all samples and large $G$, $\|\bar Q_{\rm reg}-\bar Q\|\le\|E_G\|$ by the eigenvalue bound. Thus
\[
 \|\tilde\theta-\theta\|
 =\|\bar Q_{\rm reg}^{-1}\{v_G+(\bar Q-\bar Q_{\rm reg})a\}\|
 \le\sqrt G(1+\|a\|)\mathcal E_G .
\]
For $j=1,2$, $\E\{\mathcal E_G^j1(\mathcal E_G\ge c)\}\le c^{j-6}\E \mathcal E_G^6$. The contributions from $\mathcal E_G\ge c$ to the first absolute and second moments of the error are therefore $O(G^{-5/2})$ and $O(G^{-2})$, respectively. Since $\E v_G=0$ and independence gives
$\E(E_G\Gm^{-1}v_G)=\E\{(Q-\Gm)\Gm^{-1}\psi(\theta)\}/G$,
the expansion yields the stated bias. The squared remainder after the linear term has expectation $O(G^{-2})$, giving the second moment limit by Cauchy--Schwarz.
\end{proof}

\noindent\textit{Proposition 1(ii).}
Let $\mathcal F$ be generated by the individual records in both strata, the stratum sizes and $Z$. For fixed $\theta$, let $\psi^{(s)}$ denote the ERF for the $s$th of $R_{\rm split}$ independent repetitions of one grouping scheme on the same records given $\mathcal F$, and let $\psi_V$ use (7) of the main paper. With finite second moments,
\[
 \V\left(R_{\rm split}^{-1}\sum_{s=1}^{R_{\rm split}}\psi^{(s)}\right)
 =\V(\psi_V)+R_{\rm split}^{-1}\E\{\V(\psi^{(1)}\mid\mathcal F)\}.
\]

\begin{proof}
For any $U_j$ in Theorem~1(ii), the grouping average of $U_j$ and the statistic $V_j$ are symmetric in the sample. Both have expectation $A^j$ under every common law of independent reference observations. On a finite support containing the sample, the expected difference is a homogeneous polynomial in the probabilities. It vanishes on the simplex and hence identically by rescaling. Comparing coefficients gives equality for every sample. Conditional on $\mathcal F$, the repeated estimating functions are independent with mean $\psi_V$. The law of total covariance gives the decomposition.
\end{proof}

\noindent\textit{Proposition 1(iii).}
Given the stratum sizes, draw a uniform fine partition and use prespecified pooling rules to obtain the candidate splits of \S\,4.3. Let $\psi_j$ be the ERF from split $j$ with its original assignment probability $\pi_j$. Independently of the records and the fine partition given the stratum sizes, draw $J$ with those probabilities. We compare $\psi_J$ with $\psi_C=\sum_j\pi_j\psi_j$ and $\psi_V$.
Under the assumptions of Proposition~1(i) for each grouping scheme, let $\mathcal V_V,\mathcal V_C,\mathcal V_J$ denote the limiting covariances at rate $\sqrt G$ for symmetric products, averaged splits and the random split $J$, respectively. Then $\mathcal V_V\preceq\mathcal V_C\preceq\mathcal V_J$ in positive semidefinite order, with
\begin{align*}
 \mathcal V_C-\mathcal V_V
 &=\Gm^{-1}\E\{\V(\psi_C\mid\mathcal F)\}\Gm^{-1},\\
 \mathcal V_J-\mathcal V_C
 &=\Gm^{-1}\E\!\left\{\sum_{j<k}\pi_j\pi_k
  (\psi_j-\psi_k)(\psi_j-\psi_k)^\tp\right\}\Gm^{-1}.
\end{align*}
For the contrast $\mathbf d^\tp\theta$, the first inequality is strict exactly when $\V(\mathbf d^\tp\Gm^{-1}\psi_C\mid\mathcal F)>0$ with positive probability. The second is strict exactly when, for some $j<k$, both $\pi_j\pi_k>0$ and $\mathbf d^\tp\Gm^{-1}(\psi_j-\psi_k)\ne0$ hold with positive probability.

\begin{proof}
Pooling a uniform partition gives a uniform allocation to groups of the required sizes. Given the stratum sizes, $J$ is independent of the records and the finer partition. Conditional on the finer report and $Z$, the mean of $\psi_J$ is $\psi_C$ and the covariance is the pairwise sum above. Given the records, stratum sizes and $Z$, the mean of $\psi_C$ is $\psi_V$ by part (ii). Applying the law of total covariance at each step gives both differences after premultiplication and postmultiplication by $\Gm^{-1}$. The conditional variance and the weighted squares for the contrast are nonnegative, giving the two criteria for strict improvement.
\end{proof}

\subsection{Reversal of the variance ordering for group means}

Let $N=4,M=1$ and $\Pr(Z=1)=1/2$. Given $Z=0$, let $A$ take values $\pm1$ with equal probabilities. Given $Z=1$, let $A$ take values $-2,0,2$ with probabilities $1/4,1/2,1/4$. Independently, let $H$ take values $\pm1$ with equal probabilities. The comparison observation equals $H$. Reference observations are $A+\varepsilon_i$, with errors independent of one another and of $(A,H,Z)$. For $K\ge1$, each error takes values $-K,K$ with probability $1/(2K^2)$ each and zero otherwise. The error variance is one for every $K$.

Let $L_1,L_2,L_3$ be the means of random groups of sizes $(2,1,1)$ and put $\bar Y_0=(2L_1+L_2+L_3)/4$. For splits $(1,3)$ and $(2,2)$ use group 2 alone or pooled with group 3, respectively. By (5) and \S\,4.1 of the main paper, the three-mean estimator and the equally weighted average of the two estimating equations use, respectively,
\begin{align*}
 U_{2,T}&=(2L_1L_2+2L_1L_3+L_2L_3)/5,\\
 U_{2,C}&=\bar Y_0^2-\tfrac{3}{32}\{L_2-(2L_1+L_3)/3\}^2-\tfrac18\{(L_2+L_3)/2-L_1\}^2 .
\end{align*}
Since $\E(rH)=0$, $\theta=-\mathbf e_3$. The second row of $\Gm^{-1}$ is $(-3/2,9/2,0,0,-1/2)$, so the influence function for $\delta$ is $H(-3+9Z-U_2)/2$. The independent errors $L_j-A$ are symmetric with variances $1/2,1,1$ and fourth moments $(K^2+3)/8,K^2,K^2$. Expanding the square and taking expectations gives limiting variances $247/50$ for the three-mean estimator and $(3781+K^2)/768$ for the averaged-split estimator. The latter is smaller at $K=1$ and larger at $K=4$. The replication archive verifies both comparisons by exact enumeration.

\section{Estimating powers of the intercept}
\subsection{Derivation of the two-mean estimator}

Factor score regression \citep{wall} and moment corrections for measurement error \citep{thomas,meijer} motivate correcting the products that enter the regression equations. Our correction must estimate the contribution of sampling error from the group means themselves, since their conditional variances are unknown and may vary across clusters. We combine unbiased estimation of powers (Glasser, 1961), conditional replication \citep{goda} and extrapolation in reciprocal size \citep{miller}.

In the notation of \S\,4.1, one split suffices to estimate the sampling variance of $\bar Y_0$. A second split separates the contributions of the variance and fourth cumulant to the fourth moment of $\Delta_L=L_1-L_2$.

Condition throughout on $(P,Z,N,M)$. Let $\sigma_0^2$ denote the variance under $P_0$, $\kappa_3$ its third central moment and $\kappa_4$ its fourth cumulant. Given $J$, the weights of the observations in $\Delta_L$ sum to zero. Their second, third and fourth power sums are $1/(Nw_J)$, $(1-2f_J)/(N^2w_J^2)$ and $(1/w_J-3)/(N^3w_J^2)$, respectively. Each observation has weight $1/N$ in $\bar Y_0$, so $\bar Y_0$ and $\Delta_L$ are uncorrelated. Expanding products by equal indices, or using additivity of joint cumulants, gives
\begin{align*}
 \E C_2&=\sigma_0^2/N,\qquad \E(\bar Y_0 C_2)=A\sigma_0^2/N+\kappa_3/N^2,\\
 \E(\bar Y_0^2C_2)&=A^2\sigma_0^2/N+2A\kappa_3/N^2+\sigma_0^4/N^2+\kappa_4/N^3,\\
 \E C_3&=\kappa_3/N^2,\qquad \E(\bar Y_0 C_3)=A\kappa_3/N^2+\kappa_4/N^3,\\
 \E(w_J^2 \Delta_L^4\mid J)&=3\sigma_0^4/N^2+(1/w_J-3)\kappa_4/N^3 .
\end{align*}
Multiplying the last line by $w_J$ gives an affine function of $w_J$ with slope $3\sigma_0^4/N^2-3\kappa_4/N^3$. The inverse assignment probabilities in $C_4$ make its expectation equal to the difference quotient between $w_1$ and $w_2$, hence to this slope. Substitution in the formulas of \S\,4.1 gives $\E U_j=A^j$ for $j=0,\ldots,4$. This expectation averages over the random split. For $j=2$ we also have $U_2=L_1L_2+(2f_J-1)\bar Y_0\Delta_L$, where the second term has conditional mean zero for either split. For the higher powers, unbiasedness can fail conditional on the split.

At $N=60$, $f_2=1/2$, changing $f_1$ from $15/60$ to $29/60$ reduces $w_2-w_1$ from $1/16$ to $1/3600$. The resulting factor of 225 applies to the coefficient of $\Delta_L^4$ for $J=2$ at fixed assignment probabilities. The variance also depends on the law of $\Delta_L$. Compare the two-mean estimator with the interpolation estimator of \S\,S1.2. When all observations equal a constant, $\Delta_L=0$ and $U_4$ equals its fourth power under either split. For sizes $15,30,45,60$ the interpolation weights for the fourth moment from \S\,S1.2 are $-1/6,4,-27/2,32/3$ before division by assignment probabilities. Using sizes 15 and 45 from one split and 30 and 60 from the other gives sums of opposite signs, so interpolation introduces variation even for a nonzero constant.

\subsection{A constructive rank calculation}

The kernel condition in \S\,S1.1 asks whether the functional $\ell_j$ belongs to the row space of the matrix representing $T_\D$ at order $j$. We give the matrix explicitly. For $j=2d\le N$ the test determines identification of each target in Theorem~1(i) under the grouped reporting design. For $j=4$ it gives the four-size criterion in Theorem~1(iii).

For $j\le N$ index columns by integer partitions $\alpha=(\alpha_1,\ldots,\alpha_\ell)$ of $j$ with positive parts. At degree four there are five columns. Form the basis $p_\alpha(y^\star)=\prod_{l=1}^{\ell}\sum_i (y_i^\star)^{\alpha_l}$. For each group partition $m$ add rows indexed by vectors $u$ of nonnegative integers with $|u|=\sum_l u_l=j$. Write $\mathcal K_{(m,u),\alpha}$ for the coefficient of $(z^\star)^u=\prod_r(z_r^\star)^{u_r}$ in $\prod_{l=1}^{\ell}\sum_r m_r(z_r^\star)^{\alpha_l}$. In this basis the vector $w$ representing $\ell_j$ has just one nonzero entry, $w_{(1,\ldots,1)}=j!$. Identification holds if and only if appending $w^\tp$ to $\mathcal K$ leaves its rank unchanged. In this case solve $\mathcal K^\tp\omega=w$ and, on observing $m$, return
\[
 \sum_{|u|=j}\frac{\omega_{m,u}}{\pi_m}\prod_r
                  \frac{(m_r L_r)^{u_r}}{u_r!}.
\]
For $F_P$ in \S\,S1.1 with $k=j$, the coefficient of $(z^\star)^u$ in $T_m F_P$ is the conditional expectation of the product given $P,Z,m$. A null vector of $\mathcal K$ with nonzero inner product with $w$ gives the polynomial in the nonidentification proof. All rank calculations can use integer entries. At degree four, for the six rows of Table~1 in the main paper the ranks of $\mathcal K$ are $3,4,4,5,5,5$. Appending $w^\tp$ gives $4,5,5,5,5,5$.

\subsection{Sign reversal and recovery from the same success counts}

In the Bernoulli example of \S\,2.2 of the main paper, $N=4$, $M=1$ and $\Pr(Z=1)=1/2$. Given $Z=z$, $A$ has density $f_z$ on $(0,1)$, where $f_0(x)=1$ and $f_1(x)=30x^2(1-x)^2$. Set $H=\varpi_z(A)$ with $\varpi_z(x)=1/10+4x^2/5+z/200$. Let $K_0,K_1$ be the reference and comparison success counts, respectively. For each of the 20 cells $(z,k,\ell)$ and $j=0,1,2$, put
\[
 \rho^{\rm cell}_j=\tfrac12\binom4k\int_0^1 x^{k+j}(1-x)^{4-k}
       \varpi_z(x)^\ell\{1-\varpi_z(x)\}^{1-\ell}f_z(x)\,\mathrm dx .
\]
The cell has probability $\rho^{\rm cell}_0$. The posterior mean and variance of $A$ are $a=\rho^{\rm cell}_1/\rho^{\rm cell}_0$ and $v=\rho^{\rm cell}_2/\rho^{\rm cell}_0-a^2$. The posterior mean of the slope $B=H-A$, namely $\E(H\mid\mathcal O)-\hat A$ in \S\,2.2, is $1/10+4a^2/5+z/200-a+4v/5$. In the regression of $v$ on $(1,z,a,za,a^2)$ with weights $\rho^{\rm cell}_0$, let $\omega_Z,\omega_{ZA}$ denote the coefficients of $z,za$. They equal $-0.01148402,0.00157764$ to eight decimal places. Hence the difference between the two curves fitted to the predicted slope, evaluated at a common argument $a$ in category 1 and category 0, is
\[
 1/200+(4/5)(\omega_Z+\omega_{ZA}a).
\]
It ranges from $-0.00418722$ at zero to $-0.00292511$ at one, and is $-0.00355616$ at $1/2$. The sign reversal in \S\,2.2 concerns the difference between curves throughout $(0,1)$. The coefficient of $za$ changes from zero to $(4/5)\omega_{ZA}>0$.

Now use the same cells and probabilities to form $Q,t$ in \S\,4.1 with $U_0=1$, $U_j=(k)_j/(4)_j$ for $j=1,\ldots,4$ and $\bar Y_1=\ell$. Summing over the cells gives
\[
 \left(\sum_{z,k,\ell} \rho^{\rm cell}_0 Q\right)^{-1}\sum_{z,k,\ell} \rho^{\rm cell}_0 t-\mathbf e_3
 = (1/10,1/200,-1,0,4/5)^\tp .
\]
We used rational arithmetic for the integrals and regressions. Both moment matrices are positive definite. The second calculation recovers the true difference $1/200$ at every intercept because the factorial products estimate $A^j$ without conditional bias and $K_1$ is independent of $K_0$ given $A,Z$.

For the alternative $H=\varpi_z(A)+0.05\xi$ in \S\,2.2, the comparison response is still Bernoulli with success probability $\varpi_z(A)$ conditional on $A,Z$, by averaging over the independent fair sign $\xi$. The weights $\rho^{\rm cell}_j$ and the factorial-moment calculation are unchanged. The joint mixing law changes, as does the posterior mean of $H$ in general. The calculation of the contrast from posterior predictions above concerns the first law only.

\subsection{Calculating the statistics without enumerating subsets}

Let $x,y$ be formal vectors of length $p+1$ and $\tau$ a formal scalar. Form
\[
 \prod_{i=1}^n\{1+\tau (w_i^\tp x)(w_i^\tp y)\},\qquad
 \prod_{i=1}^n\{1+\tau Y_i(w_i^\tp x)\}.
\]
The coefficients of $\tau^k$ are $m_k(x)^\tp D_k m_k(y)$ and $m_k(x)^\tp u_k$ in \S\,4.1. Choosing $k$ nonconstant factors selects each set of $k$ distinct indices exactly once. Start with coefficient 1 at order zero and zeros at higher orders. For a new factor $1+\tau L$ replace coefficient $k$ by itself plus $L$ times coefficient $k-1$, in descending order from $\min(i,2d)$ to 1. There are $\binom{p+k}{k}$ monomials in $m_k$, so for fixed $p,d$ the memory requirement is bounded independently of $n$ and the update cost is linear in $n$.

The range of $D_k$ is the span of the $c_I$, since the null space of $D_k$ consists of vectors orthogonal to every $c_I$. For any $f$ in this range the conditional mean of $f^\tp D_k^+u_k$ is $f^\tp D_k^+D_km_k(b)=f^\tp m_k(b)$. This formula uses minimum Euclidean norm weights on the products. No variance optimality is implied. In the two-stratum coordinates $(A,H)$ each $c_I$ selects a monomial. The diagonal entries of $D_k$ count the subsets for each monomial. The recovered powers of $A$ are the symmetric products in (7), and $A^j H$ is recovered by multiplying the order-$j$ product by the comparison mean.

If every $p+1$ design rows are linearly independent, select $p+k$ rows. For each subset $I$ of size $k$ let $v_I$ be a nonzero vector annihilated by the other $p$ selected rows. Only product $I$ is nonzero at $v_I$. There are $\binom{p+k}{k}$ products, so they form a basis. Thus for any homogeneous polynomial $f$ of degree $k$ we can use
\[
 \sum_{|I|=k}\frac{f(v_I)}{\prod_{i\in I}(w_i^\tp v_I)}\prod_{i\in I}Y_i .
\]
For a single individual covariate, the formula in \S\,4.1 follows by taking $v_I=(x_j,-1)^\tp$ for the omitted index $j$. A rank test alone guarantees neither uniform stability nor finite unconditional second moments. For the matrix algorithm, bounded responses, covariate designs, cluster characteristics and sizes, with a uniform positive lower bound on the nonzero singular values of the matrices $D_k$, suffice for the moment conditions in Proposition 1(i).

\section{Finite reports and bounds from three power sums}
\subsection{A criterion for a general report}

In the two strata of \S\,2.1 of the main paper, allow all reference laws on a known finite set with at least two points. Fix $N\ge4,M\ge1$. Each unordered reference sample $y$ generates a finite report $u$ with known probabilities $(K_{\rm rep})_{yu}$, independently of other information given $y$. Retain the comparison mean and $Z$. Let $v_j$ list the values of the symmetric product $V_j(y)$ in (7) over the possible samples. The column space of $K_{\rm rep}$ consists of all vectors of conditional means of report statistics given $y$.

Finite-dimensional duality gives a linear representation for identified linear functionals on closed convex families of distributions on finite spaces \citep[\S\,4]{pw}. Here the unordered sample has a mixture of multinomial laws. We represent the point mass at each unordered sample as a signed mixture of multinomial laws (cf.\ Janson, 2021, \S\,7). From this representation we derive a criterion for identifying each intercept moment. Using Theorem~1(i), we extend the criterion to the signs of the cross-level interaction $\delta$ at zero and its derivative $\eta$, both nonlinear functionals of the population law.

\begin{proposition}\label{finite}
For $j=1,\ldots,N$, identification of $\E(A^j)$ over unrestricted mixtures of reference laws is equivalent to $v_j$ belonging to the column space of ${K_{\rm rep}}$. Over populations of clusters with positive definite $\Gm$, identification of the regression in (2), identification of the sign of $\delta$, and the four conditions $v_1,\ldots,v_4\in{\rm col}({K_{\rm rep}})$ are equivalent. If any of these four conditions fails, two populations with identical report distributions can have opposite signs for both $\delta$ and $\eta$.
\end{proposition}

\begin{proof}
If ${K_{\rm rep}} \beta^{\rm rep}_j=v_j$, the statistic $\beta^{\rm rep}_j(u)$ averages to $V_j(y)$ over the reporting rule and hence to $A^j$ over reference sampling. Given both stratum distributions and $Z$, the reference report and the comparison mean are independent. Hence multiplying $\beta^{\rm rep}_j(u)$ by $\bar Y_1$ gives an unbiased estimate of $A^jH$ conditionally on these quantities. The four solutions for $j=1,\ldots,4$ therefore identify the regression in (2) when $\Gm>0$.

For the converse, let $P_I$ give weight $1/|I|$ to each of the positions in a nonempty subset $I$ of a labelled sample $y$. Define
\[
 \nu_y=\frac1{N!}\sum_{\emptyset\ne I\subseteq\{1,\ldots,N\}}
 (-1)^{N-|I|}|I|^N\,\delta_{P_I}.
\]
For any function of an unordered sample, integrating its sampling expectation against $\nu_y$ returns its value at $y$. Inclusion and exclusion cancel every tuple omitting a position. Exactly $N!$ permutations remain. If $v_j\notin{\rm col}({K_{\rm rep}})$, choose $w$ with $w^\tp {K_{\rm rep}}=0$, $w^\tp v_j\ne0$. Then $\nu=\sum_y w_y\nu_y$ annihilates the entire report distribution, has total mass zero and satisfies $\int A^j\,\mathrm d\nu=w^\tp v_j$. Normalizing its positive and negative parts proves nonidentification of the moment.

We verify the assumptions for two-stratum reports in \S\,3.1. In each stratum, mixing two point masses lets the mean vary over an interval. Even with the full comparison sample reported, the reports are independent given both laws and $Z$, and the comparison mean identifies $\E H$. For necessity over unrestricted populations it suffices to use binary $Z$. Theorem~1(i), proved for this case in \S\,S7.1, thus applies with $d=2$ and $a_*=0$. If any reference condition fails, both $\delta$ and $\eta$ can reverse sign under the same joint report law.
\end{proof}

The binary example in \S\,3.4 of the main paper exploits the known support of the outcome. We now examine how the number and spacing of the possible values affect identification from equal groups.
Write $[u^j]$ for the coefficient of $u^j$ in a power series.

\begin{proposition}\label{equalalphabet}
Let $N=Rn$, $n\ge2$, and report the means of $R$ equal groups.
Allow every reference law on a known finite set $\mathcal Y$ and put $k_R=R+1$.
If $|\mathcal Y|\le k_R$, the means admit conditionally unbiased estimators
of $A^j$ for $1\le j\le k_R$. If $\mathcal Y$ contains $k_R+1$ equally spaced
points, $\E(A^{k_R})$ is not identified over unrestricted mixtures. For $R=3$ the condition
$|\mathcal Y|\le4$ identifies both $\delta$ and $\eta$ when $\Gm>0$, whereas
with five equally spaced points their signs can reverse together with no change in the
report distribution.
\end{proposition}

\begin{proof}
Write $\tau_j=\E(L_1^j\mid P,Z)$ and $\mu_j=\int y^j\,\mathrm dP_0(y)$.
The conditional moment generating function of $nL_1$ is the $n$th
power of that of a reference observation, so
\[
 \mu_j=j![u^j]\left\{1+\sum_{k=1}^j \tau_k(nu)^k/k!\right\}^{1/n}.
\]
Estimate a product of at most $R$ factors $\tau_k$ without bias by using
$L_r^k$ from a different group for each factor. This covers $A^j=\tau_1^j$
and $\mu_j$ for $j<k_R$. At $j=k_R$ the only term requiring more groups is
$k_R!\binom{1/n}{k_R}n^{k_R} A^{k_R}$, with nonzero coefficient. On at most $k_R$
known points, interpolation expresses $y^{k_R}$ as a polynomial of degree
less than $k_R$. Substitute the resulting linear combination of lower moments
for $\mu_{k_R}$ and solve for $A^{k_R}$.

Conversely, in the notation of \S\,S1.1 take
\[
 F(y^\star)=[u^{k_R}]\prod_{i=1}^N(1+uy_i^\star)^{1/n}.
\]
This symmetric homogeneous polynomial satisfies $\ell_{k_R}F=n^{-k_R}$, but
$T_mF=[u^{k_R}]\prod_{r=1}^R(1+uz_r^\star)=0$. The signed mixtures in \S\,S1.1 use only $0,\ldots,k_R$ and agree through moment $k_R-1$
of $A$. An affine change to the specified grid therefore preserves equality
of report laws and a nonzero difference at degree $k_R$. For $R=3$ apply
Proposition~\ref{finite}.
\end{proof}

For three equal groups, any four known values therefore suffice for quadratic adjustment. Five consecutive integers permit the two sign reversals. The spacing assumption in Proposition~\ref{equalalphabet} matters. If the possible nonzero values are successive powers of a sufficiently large base, the total alone identifies the number of observations at each value, even with equal groups. For $b_{\rm rad}=N+1$ and $\mathcal Y=\{0\}\cup\{b_{\rm rad}^i:0\le i<k_R\}$,
the digits of the reference total in base $b_{\rm rad}$ give the counts of all
nonzero values. Subtraction from $N$ gives the count of zeros, so the
means determine every $V_j$.
For example, with three groups the five values $\{0,1,b_{\rm rad},b_{\rm rad}^2,b_{\rm rad}^3\}$ suffice.

\subsection{A mean reported with its standard error}
Under deterministic reporting, identifying $\E(A^j)$ requires $V_j$ to be constant across all samples giving the same report, by Proposition~\ref{finite}. To see why a mean and its standard error need not determine $V_4$, take four deviations from 20 equal to $(0,0,-5,5)$ or $(-3,3,-4,4)$ and append $N-4$ copies of 20 to the outcomes. The sample mean and the usual standard error $s_0/\sqrt N$ agree. The first three power sums coincide, but the fourth sums of deviations are 1250 and 674. With $e_j=\binom Nj V_j$ and $e_0=1$, Newton's recurrence
\[
 je_j=\sum_{l=1}^j(-1)^{l-1}e_{j-l}\sum_iY_i^l
\]
gives values of $V_4$ differing by $144/\binom N4$, since the products of the four displayed outcomes after adding 20 are 150000 and 150144, respectively. Take the first three power sums as the reference report. Its value agrees for the two samples but $V_4$ differs, so the fourth column-space condition fails. Applying Theorem~1(i) as in \S\,S3.1 gives two populations with the same joint law of these sums, the stratum sizes, $Z$ and the full comparison sample, yet opposite signs for both $\delta$ and $\eta$. Thus stratum sizes, sums and sums of squares suffice for linear adjustment but need not identify the cross-level interaction under quadratic adjustment without distributional restrictions. Recording the first four power sums determines $V_1,\ldots,V_4$. For a specified finite outcome alphabet the criterion applies also to rounding or random coarsening, using its actual matrix ${K_{\rm rep}}$.

\subsection{Bounds when fourth-order information is missing}

Section S3.2 establishes that some report distributions permit opposite signs. For a particular distribution, the range of compatible fourth moments may be small enough to determine the sign. We first bound the missing fourth power sum within each cluster and then use the normal equations.
Suppose the first three reference power sums, stratum sizes, $Z$ and $\bar Y_1$
are available, with $N\ge4$ and reference outcomes in $[c_Y-h_Y,c_Y+h_Y]$.
Put $y_i^\circ=Y_i-c_Y$ and $a_j=N^{-1}\sum_i (y_i^\circ)^j$. Then, taking $0/0=0$,
\[
 a_2^2+\frac{(a_3-a_1a_2)^2}{a_2-a_1^2}
 \le a_4\le h_Y^2a_2-\frac{(h_Y^2a_1-a_3)^2}{h_Y^2-a_2}.
\]
Apply Cauchy--Schwarz to $y^\circ,(y^\circ)^2$ after empirical centring for the lower
bound, and to $1,y^\circ$ with weights $h_Y^2-(y^\circ)^2$ for the upper bound.
The width is at most $a_2(h_Y^2-a_2)\le h_Y^4/4$. This uniform bound is
attained when $4$ divides $N$. Equal numbers at $\pm h_Y/\sqrt2$ and
counts in the ratio $1:2:1$ at $-h_Y,0,h_Y$ have the same first three
empirical moments and fourth moments $h_Y^4/4$ and $h_Y^4/2$.
By Newton's recurrence the coefficient of $a_4$ in $V_4$ is
$-6/\{(N-1)(N-2)(N-3)\}$. Since this coefficient is negative, the upper bound on $a_4$ gives the lower bound on $V_4$ and conversely. This yields
observable bounds $V_4^-\le V_4\le V_4^+$ whose width is at most $3h_Y^4/\{2(N-1)(N-2)(N-3)\}$. Taking expectations bounds
$c=\E(A^4)$, the only missing entry of the normal equations.

At the population level, $c=\E V_4^+$ if and only if $P_0$ is almost
surely supported on at most two points. Likewise $c=\E V_4^-$ if and
only if $P_0$ almost surely has at most one support point in the open
interval, with arbitrary mass at the endpoints. Indeed equality requires,
respectively, that $(y^\circ)^2$ be affine in $y^\circ$ on the sample or that all
interior observations coincide. Any violation by the support has positive
probability of occurring in a conditionally independent sample. For a
given report law the bounds are outer bounds. Attainment requires a compatible
mixture satisfying the corresponding condition.

The sign calculation allows continuous and multivariate $Z$. Use the basis of \S\,2.1 of the main paper with $d=2$ and assume $\Gm_2>0$ and absolute integrability of the products used below. Write $r_1=(1,Z^\tp,A,AZ^\tp)^\tp$ and put
\[
 \Gm_1=\E(r_1r_1^\tp),\qquad
 \ell=\Gm_1^{-1}\E(r_1 A^2),\qquad \beta_{\rm lin}=\Gm_1^{-1}\E(r_1 B).
\]
Let $R_A=A^2-r_1^\tp\ell$, $c_0=\ell^\tp\Gm_1\ell$ and $u=\E(R_A B)=\E(R_A H)$, since $R_A$ is orthogonal to $A$. Write $\beta(c),\gamma$ for the coefficients on $r_1,A^2$ in the full projection of $B$. Its first block of equations gives $\beta(c)=\beta_{\rm lin}-\ell\gamma$. The equation for $R_A$ gives $u=\gamma\E(R_A^2)=\gamma(c-c_0)$, where $c>c_0$ by positive definiteness. Thus
\[
 \beta(c)=\beta_{\rm lin}-\ell\,u/(c-c_0).
\]
The first three reference power sums, stratum sizes, $Z$ and $\bar Y_1$ identify $\ell,\beta_{\rm lin},c_0,u$ by the symmetric products in \S\,4.3. In particular, $A^2B=A^2H-A^3$ needs no fourth moment.

For any fixed vector $v$ let $D_{\rm lin}=v^\tp \beta_{\rm lin}$ and $\rho=(v^\tp\ell)u$. Then $v^\tp \beta(c)$ has derivative $\rho/(c-c_0)^2$ with respect to $c$. The sign of $v^\tp \beta(c)$ is that of $-\rho$ if $D_{\rm lin}=0$, and otherwise that of $D_{\rm lin}(c-c_*)$ with $c_*=c_0+\rho/D_{\rm lin}$. It suffices to check the range $[\E V_4^-,\E V_4^+]\cap(c_0,\infty)$. Bounds strictly on one side of $c_*$ determine the sign. Straddling outer bounds alone do not imply that both signs are possible. Near $c_0$ even a narrow interval can give widely varying cross-level interactions.

For the cross-level interaction at $A=a$ choose $v$ to select the coefficient of a component of $Z$ plus $a$ times the coefficient of its product with $A$. For binary $Z$, $r_1^\tp\ell=\ell_{2,Z}(A)$, where $\ell_{2,z}$ projects $A^2$ on $1,A$ in category $z$. Denote the difference at $a$ between the lines from linear adjustment by $D_{\rm lin}(a)$. We obtain
\[
 \delta+\eta a=D_{\rm lin}(a)-\frac{\rho(a)}{c-c_0},\qquad
 \rho(a)=\{\ell_{2,1}(a)-\ell_{2,0}(a)\}\E(R_AH).
\]
Linear and quadratic adjustment therefore give the same cross-level interaction wherever the lines $\ell_{2,1}$ and $\ell_{2,0}$ meet.

\section{Inference with nearly singular estimating equations}
\subsection{Confidence sets and paired contrasts}

When $\bar Q$ is close to singular, a Wald interval can be sensitive to errors in the estimated inverse. Testing each candidate coefficient vector directly avoids this inversion.
For the estimating equation $\psi_g(\theta)$ of the main text, set
\[
 \hat\Omega(\theta)=G^{-1}\sum_g
 \{\psi_g(\theta)-\bar\psi(\theta)\}
 \{\psi_g(\theta)-\bar\psi(\theta)\}^\tp.
\]
Under the assumptions of Proposition~1(i) of the main paper and with nonsingular $\Omega$ at the true value, the set of points satisfying
\[
 G\bar\psi(\theta)^\tp\hat\Omega(\theta)^{-1}\bar\psi(\theta)
 \le \chi^2_{d_\psi,1-\alpha_{\rm test}}
\]
has limiting coverage $1-\alpha_{\rm test}$ for $0<\alpha_{\rm test}<1$ by the multivariate central limit theorem. Here $d_\psi$ is the dimension of the estimating equation, so $d_\psi=\dim(r_d)$ for one slope and $d_\psi=p\dim(r_d)$ for all $p$ slopes stacked. We use the $1-\alpha_{\rm test}$ quantile of the chi-squared distribution with $d_\psi$ degrees of freedom. The 95\% quantile is $11.0705$ for five coefficients. The set also includes every candidate $\theta$ for which $\hat\Omega(\theta)$ is singular. Projection onto a coordinate gives a conservative interval or set. The coverage assertion is pointwise. The marginal intervals for the ERF estimator of \S\,4.1 in Table~3 of the main paper are Wald intervals, with standard errors obtained from the sample standard deviation of $\bar Q^{-1}\psi_g(\hat\theta)$ divided by $\sqrt G$. For paired comparisons we take the difference of the two estimated influence vectors for each cluster before computing that standard deviation.

\subsection{A pole of the ordinary inverse}
Without the regularization of \S\,S1.4, the two-mean estimator of $\delta$ obtained by ordinary matrix inversion can lack a finite mean even when all reported variables have moments of every order. We exhibit a simple zero of the determinant where the numerator is nonzero and the reports have positive density. The pole persists with bounded outcomes.

\par\smallskip\noindent\emph{A Gaussian model.} Take independent clusters with $N=24,M=1$, equally likely categories, nonsingular bivariate normal means $(A,H)$ and independent normal errors of positive variance independent of the means. Choose splits $(6,18)$ and $(12,12)$ with equal probability.
We parameterize the regression for $H$ by two category-specific intercepts, two slopes and the common quadratic coefficient. The difference between the two intercepts still equals $\delta$. We construct a family of reports indexed by $w$ along which the determinant of the summed matrix passes through zero. With numbers of clusters per category $g_0\ge g_1\ge6$, set the reference sample mean $\bar Y_0$ in \S\,S2.1 to $1,-1$ at two clusters per category and to zero elsewhere. Set every $\Delta_L$ to zero except at one cluster with $Z=0,\bar Y_0=0,N=24$ and split $(6,18)$. There take $\Delta_L>0$, $w=3\Delta_L^2/16$. Then $(C_2,C_3,C_4)=(w,\sqrt3\,w^{3/2},-6w^2)$. In the summed matrix the first block is $\operatorname{diag}(g_0,g_1,2-w,2)$, the last column above its diagonal is $(2-w,2,2\sqrt3\,w^{3/2},0)^\tp$ and the Schur complement is
\[
 S(w)=4-6w^2-(2-w)^2/g_0-4/g_1-12w^3/(2-w).
\]
It decreases from a positive to a negative value between $0.5$ and $0.6$ with strictly negative derivative. Set the comparison sample mean $\bar Y_1$ to one at a single cluster with $Z=1,\bar Y_0=0$ and to zero elsewhere. Then
\[
 \hat\gamma=-2/\{g_1 S(w)\},\quad
 \hat\delta=g_1^{-1}-\{2/g_1-(2-w)/g_0\}\hat\gamma .
\]
The multiplier of $\hat\gamma$ stays away from zero. Conditional on these assignments, the observations $(\bar Y_0,\Delta_L,\bar Y_1)$ have continuous positive joint density near this point. The implicit function theorem gives a local coordinate $S$ for nearby configurations too. Integrals of $1/|S|$ on both sides and of $1/S^2$ diverge. The ordinary contrast therefore has infinite second moment, and its positive and negative parts both have infinite expectation.

\par\smallskip\noindent\emph{Bounded outcomes.} The same singularity arises under the bounded assumptions of Theorem~1. Let $N=4,M=1$, with splits $(1,3)$ and $(2,2)$ equally likely. Let $A$ be uniform on $[-1/6,1/6]$ and $Z$ be an independent fair coin. Reference outcomes have density $(1+3Ax)/2$ on $[-1,1]$ and comparison outcomes are uniform there. Both densities are bounded away from zero, the reference mean is $A$ and $\Gm>0$.

For $G\ge6$ condition on $g_1=3,g_0=G-3$ and split $(1,3)$ in the designated cluster. The same configuration gives the displayed $S(w)$, with $S(0)>0$, $S''(w)<0$ on $(0,2)$ and $S(w)\to-\infty$ as $w\uparrow2$. Hence there is a simple zero with $2/3-(2-w)/g_0>0$. Multiplying all reported means by a sufficiently small $h>0$ moves the configuration into the interior of the support. With $D_h={\rm diag}(1,1,h,h,h^2)$, the matrix and vector become $D_h\bar QD_h$ and $hD_h\bar t$. The contrast becomes $h\hat\delta$. The same local integration applies. Even restricting to the positive definite side $S>0$ leaves a divergent first absolute moment.

\par\smallskip\noindent\emph{Other estimators.} The same bounded model gives a pole even for the symmetric products in (7). Set all reference observations in each of the other clusters equal to the mean specified above. In the designated cluster let $x>0$. The following choices give recovered powers of orders one to four equal to $(0,-w,k w^{3/2},-\ell w^2)$.
\[
\begin{array}{lcccc}
 \text{Rule}&\text{Reference values}& w&k&\ell\\
 \text{Three-mean ERF (5)}&(x/2,-x,0)& x^2/5&-5\sqrt5&0\\
 \text{Symmetric-product ERF (7)}&(x,x,-2x,0)&x^2/2&-\sqrt2&0\\
 \text{Averaged-split ERF}&(0,x,-x)&x^2/6&2\sqrt6&12
 \end{array}
\]
Triples are group means for sizes $(2,1,1)$. The quadruple lists individual observations. The averaged-split ERF gives equal weight to the equations for the two splits in \S\,S2.1, for which $(\bar Y_0,\Delta_L)=(0,4x/3)$ and $(0,0)$, respectively. Thus
\[
 S(w)=4-\ell w^2-(2-w)^2/g_0-4/g_1-k^2w^3/(2-w).
\]
In each case $S$ is strictly concave on $(0,2)$, positive at zero and negative near two. Its unique zero there is simple, and the displayed formulas for $\hat\gamma,\hat\delta$ still hold. After scaling into the interior, the nonzero derivative along the path in $x$ gives a nonzero gradient in the individual observations. By the preceding integration, the positive and negative parts of $\hat\delta$ both have infinite expectation for each rule, including the two-mean ERF above.

\section{Numerical experiments}
\subsection{Two continuous covariates at each level}

Let $Z_1,Z_2,W,R_1,R_2,J^{\rm hex}_1,J^{\rm hex}_2$ be independent uniform variables on $[-1,1]$, drawn independently across clusters. For $A=W+0.45 Z_1+0.20 Z_2$, set
\begin{align*}
 B_1&=0.1+0.45 Z_1-0.20 Z_2-0.50 A+0.30 AZ_1+0.10 AZ_2+0.40 A^2+0.4R_1,\\
 B_2&=-0.1-0.20 Z_1+0.35 Z_2+0.20 A-0.10 AZ_1+0.30 AZ_2-0.25 A^2+0.4R_2.
\end{align*}
The two slopes have conditional means in the span of $1,Z_1,Z_2,A,AZ_1,AZ_2,A^2$. Let $\chi=0.20(A+J^{\rm hex}_1,Z_2+J^{\rm hex}_2)^\tp$. For $i=0,\ldots,5$ the covariate vectors and responses are
\[
 v_i=\sqrt 2\{\cos(i\pi/3),\sin(i\pi/3)\}^\tp,\qquad
 x_i=\chi+v_i,\qquad Y_i=A+x_i^\tp B+\sigma E_i ,
\]
where $\sigma=0.6(1+0.2A+0.15Z_1)$ and the $E_i$ are independent uniform variables on $[-\sqrt3,\sqrt3]$, independent of the cluster variables. The covariate design depends on the random intercept through its centre $\chi$, observed as the mean of the six $x_i$. No three vertices are collinear. The covariate design is in general position at the minimum size $p+2d=6$ for $p=d=2$.

For $A_{\rm ctr}=A+\chi^\tp B$ the centred covariate design with rows $(1,v_i^\tp)$ is common to all clusters. We computed the weights on products of distinct responses once for all monomials in $(A_{\rm ctr},B_1,B_2)$ through degree four. At order four the matrix expressing the conditional means of the 15 products in the 15 monomials is nonsingular. Expanding $(A_{\rm ctr}-\chi^\tp B)^k$ and $(A_{\rm ctr}-\chi^\tp B)^k B_j$ gives the corresponding weights for the four powers of $A$ and six products with the slopes, including both slopes themselves. These ten statistics can be computed from the observations before linkage to $Z$ (Table~2). The within-cluster least squares estimates alone do not determine them. The replication archive verifies agreement with calculations using the original $x_i$.

The ordinary least squares estimates used as substitutes in Table~3 (OLS) are $\hat B=B+\sigma\sum_i v_i E_i/6$ and $\hat A=A+\sum_i h_i E_i$, with $h_i=\sigma(1-\chi^\tp v_i)/6$. Both estimates are conditionally unbiased. Given the covariate design and cluster variables, the intercept error has variance $s_A^2=\sum_i h_i^2$, fourth moment $3s_A^4-(6/5)\sum_i h_i^4$, and covariance $-\sigma^2\chi/6$ with the slope errors. The third moments vanish by symmetry. Substituting these moments in the population equations and integrating over $Z_1,Z_2,W,J^{\rm hex}_1,J^{\rm hex}_2$ gives a coefficient of $0.422591$ for $Z_1$ in the regression of $\hat B_1$. The corresponding population coefficient of $Z_2$ in the regression of $\hat B_2$ is $0.354388$. The slope innovations have mean zero. Five-point Gauss--Legendre quadrature in each variable integrates the remaining polynomials of degree at most eight in each variable.

In the uniform-error experiment the oracle used the true random coefficients. For each $G$ the three procedures used the same 2000 samples and the marginal intervals of \S\,S4.1. At $G=4000$, the numbers of intervals covering $\delta_{11}=0.45$ were 1895 for the oracle, 567 for OLS and 1913 for the ERF. For the coefficient $\delta_{22}=0.35$ of $Z_2$ in the second slope regression the corresponding counts were 1907, 1863 and 1902, giving coverage of 95.4\%, 93.2\% and 95.1\%, respectively. The replication archive gives results for both coefficients at all three sample sizes.

\par\smallskip\noindent\emph{Joint likelihood under conditional normality.}
We kept the covariate construction, both slope equations and all coefficients in the preceding experiment. We replaced $W,J^{\rm hex}_1,R_1,R_2$ by independent centred normal variables of variance $1/3$ and the six response errors $\sigma E_i$ by independent $N(0,0.6^2)$ errors. All other draws retained their laws. Put $a_Z=0.45 Z_1+0.20 Z_2$. Since $5\chi_1-a_Z=W+J^{\rm hex}_1$,
\[
 A\mid Z,\chi\sim N\{(a_Z+5\chi_1)/2,1/6\}.
\]
The conditional mean of the slopes given $A,Z,\chi$ remains $f(A,Z)=\Theta^\tp r_2(A,Z)$, where $\Theta$ contains the two columns of regression coefficients and $r_2$ is ordered as above. Thus both experiments have the same targets, although their conditional response laws differ.

We fitted this model by joint maximum likelihood (ML), using the distribution of the six responses conditional on $Z,\chi$. We estimated the mean of $A$ on $1,Z_1,Z_2,\chi_1$ with four free coefficients, both seven-component slope regressions, and the variances $u,w,\sigma_Y^2$ of the intercept about its conditional mean, each slope about its conditional mean and each individual response about its mean given the coefficients. All 21 parameters were unknown. With $X_{\rm ind}$ the six-by-two matrix with rows $x_i^\tp$, integration over $B$ gives
\[
 Y\mid A,Z,\chi\sim N\{A\one_6+X_{\rm ind}f(A,Z),\ \sigma_Y^2 I_6+wX_{\rm ind}X_{\rm ind}^\tp\}.
\]
For each trial value of the parameters, we integrated this density against the conditional normal density of $A$. Equivalently the three orthogonal coordinates $\bar Y,\sum_i v_iY_i/6$ have independent errors of variance $\sigma_Y^2/6$ given the random coefficients, and the three residual degrees of freedom supply the residual sum of squares. The likelihood therefore requires these four statistics and the covariate design and cluster characteristics. The ERF estimator uses the ten statistics above and $Z$, without a distributional model for $A,B$.

For numerical integration we standardized $A$ using its fitted conditional normal law given $\hat A=\bar Y-\chi^\tp\sum_i v_iY_i/6$, $Z,\chi$. For fitted mean $\mu$ of $A$ given $Z,\chi$ and $t_{\rm obs}=\sigma_Y^2(1+\|\chi\|^2)/6$, the centring and squared scale are $\mu+u(\hat A-\mu)/(u+t_{\rm obs})$ and $ut_{\rm obs}/(u+t_{\rm obs})$. We integrated the full likelihood on an equally spaced grid from $-10.5$ to $10.5$ in this standardized variable, retaining the original density and the Jacobian of the transformation. The score is the conditional expectation of the complete-data score. We initialized the optimization with within-cluster least squares and regressions of these estimates. We used the limited-memory Broyden--Fletcher--Goldfarb--Shanno algorithm for bound-constrained optimization (\texttt{L-BFGS-B}), with log variances in $[-8,4]$. All solutions were interior. Across all fits the largest absolute component of the mean score in the scaled optimization coordinates was below $4\times10^{-7}$. The file \texttt{Multi/paired.py} gives the scaling and stopping rules.

Let $\xi_{\rm sim}$ denote the 21 parameters, $s_g$ the cluster score and $\hat I$ the average of $s_gs_g^\tp$ at the fit. The estimated likelihood influence is $\hat I^{-1}s_g$. For regression on empirical Bayes predictions (EB), let $a_g^{\rm EB},b_g^{\rm EB}$ denote the posterior means of $A,B$, respectively, $r_g=r_2(a_g^{\rm EB},Z_g)$ and $\hat T(\xi_{\rm sim})$ the matrix of least-squares coefficients for $b_g^{\rm EB}$ on $r_g$ at a given parameter. Its influence estimate is
\[
 \left(G^{-1}\sum_h r_hr_h^\tp\right)^{-1}
 r_g(b_g^{\rm EB}-\hat T^\tp r_g)^\tp+
 \dot{\hat T}(\hat\xi_{\rm sim})[\hat I^{-1}s_g].
\]
Here the dot is the directional derivative with the sample held fixed. We differentiate each posterior mean by taking its posterior covariance with the complete-data score. This standard error concerns the EB regression. Coverage in Table~3 is evaluated against the latent regression. For OLS only the first term is needed, with the within-cluster estimates substituted. We divided the sample standard deviations of the cluster contributions by $\sqrt G$.

We used 2000 independent samples at each size in each experiment. The column \texttt{mean} in \texttt{Multi/paired.csv} gives the arithmetic means of the estimates quoted in \S\,5. Table~3 summarizes signed and absolute errors by their medians. Median interval widths for each method, coefficient and cluster count are reported in the \texttt{median\_width} column of \texttt{Multi/summary.csv} and \texttt{Multi/paired.csv}. At 95\% coverage the Monte Carlo standard error is 0.49 percentage points. No sample was discarded. Doubling the quadrature density for samples 1, 1000 and 2000 at each size changed no estimate or standard error by as much as $3\times10^{-9}$.

\subsection{Two slopes with a shared scale factor and a continuous cluster characteristic}\label{fivecomparison}

For each link and number of clusters, we used the same clusters to estimate both slopes in Table~5. We drew $Z$ uniformly on $[-1,1]$ and set $A=0.6Z+W_A$, with $W_A$ standard normal and independent of $Z$. Write $r=(1,Z,A,ZA,A^2)^\tp$ and $R_{\rm quad}=ZA^2-0.976Z-0.4A$. We generated
\[
\begin{split}
 B_1&=-0.30+0.35Z-0.55A+0.30ZA+0.22A^2+0.10R_{\rm quad}+\epsilon_1,\\
 B_2&=\phantom{-}0.15-0.30Z-0.45A-0.20ZA-0.20A^2-0.10R_{\rm quad}+\epsilon_2 .
\end{split}
\]
We drew $\epsilon_1,\epsilon_2$ independently of each other and of $(A,Z)$, with common scale factor $\kappa=0.75$. For logit we generated each bridge residual as
$\kappa^{-1}\log[\sin(\pi\kappa W_{\rm br})/\sin\{\pi\kappa(1-W_{\rm br})\}]$ for an independent uniform $W_{\rm br}$ on $(0,1)$. For probit we used a centred normal with variance $\kappa^{-2}-1$. Given $A,B,Z$, we drew independent binomial success counts of sizes $(2,2,1)$ at linear predictors $A,A+B_1,A+B_2$.

The coefficients of $Z$ in the two conditional means at $A=0$ are $0.2524$ and $-0.2024$. Projecting on $r$ removes the terms in $R_{\rm quad}$ because $\E(rR_{\rm quad})=0$. In $\E(rR_{\rm quad})$ the entries for $1,ZA,A^2$ vanish by symmetry under $(Z,A)\mapsto(-Z,-A)$. The identities $\E(Z^2A^2)=1/3+0.36/5$ and $\E(ZA^3)=0.6+0.216/5$ make the entries for $Z,A$ zero as well. Thus the changes per unit of $Z$ at $A=0$ in the projected regressions are $\delta_1=0.35$ and $\delta_2=-0.30$.

We fitted an affine mean in $Z$ and a constant standard deviation for $A\mid Z$, a common unknown scale factor and separate coefficients on $(1,Z,A,ZA,A^2,ZA^2)$ for each scaled quadratic $\widetilde b_{jZ}(A)=\kappa\E(A+B_j\mid A,Z)$, giving 16 parameters. No fit used the coefficients defining $R_{\rm quad}$. Joint maximum likelihood used the conditional probabilities of the 18 count patterns. For the success count $K_j$ in $N_j$ responses at point $j$, write $F^{\rm fac}_{j\ell}=(K_j)_\ell/(N_j)_\ell$ for the ratio of falling factorials. For the moment fit we minimized the criterion of \S\,S8.3 with
\[
 S=(F^{\rm fac}_{01},F^{\rm fac}_{02},F^{\rm fac}_{11},F^{\rm fac}_{01}F^{\rm fac}_{11},F^{\rm fac}_{02}F^{\rm fac}_{11},
                 F^{\rm fac}_{21},F^{\rm fac}_{01}F^{\rm fac}_{21},F^{\rm fac}_{02}F^{\rm fac}_{21},F^{\rm fac}_{12})^\tp .
\]
The last entry indicates two successes at the first comparison point. Its expectation, together with the first eight moments, identifies the scale factor for both comparisons. The joint likelihood and its posterior predictions use independence between the comparison residuals. The nine moments require only the marginal residual laws given $A,Z$.

At fixed $z$, Theorem~2 identifies nine quantities from the nine moments. These are the intercept location and standard deviation, the three coefficients of each scaled quadratic and the common scale factor. The location and the six polynomial coefficients are affine in $z$. Since $Z$ is nondegenerate, equality of any two such affine functions almost surely implies equality of their intercepts and slopes. The standard deviation and scale factor are constant. Thus the nine conditional moment functions identify the $7\times2+2=16$ parameters.

For inference, the Jacobian with respect to the nine quantities at fixed $z$ is nonsingular by \S\,S8.3. Let $\mu_S$ denote the conditional mean of $S$ given $Z$ and $J_{\rm mom}$ its Jacobian with respect to the 16 parameters. The map from the parameters to the nine coordinates is linear at each $z$. The same argument applied to a parameter perturbation therefore gives $\E(J_{\rm mom}^\tp J_{\rm mom})>0$ by \S\,S8.3. A null direction of the likelihood information would annihilate the derivatives of all 18 positive pattern probabilities almost surely, hence also those of the nine moments. This proves positive definiteness for likelihood as well.

Both fits reconstruct the mean slopes as $\widetilde b_{jZ}(A)/\kappa-A$ and average the conditional second moments $Q$ of $r$ and cross-moments $T_B$ of $r$ with the slopes over the sample values of $Z$. We solved $\bar Q\widehat\Theta=\bar T_B$ as in \S\,S8.3. The empirical Bayes regression substitutes posterior means from the likelihood fit for $A,B_1,B_2$. Integrating these predictions over the count patterns and $Z$ at the true parameters gives population coefficients $(0.1509,-0.4674)$ for logit and $(0.2770,-0.3664)$ for probit.

For each estimator we differentiated the final regression with respect to the fitted parameters. We multiplied this derivative by the influence function for the first fit and added the result to the direct contribution of each cluster to the final regression. For likelihood and EB regression the influence function for the first fit is the inverse average conditional information times the conditional score. For moments it is $(\overline{J_{\rm mom}^\tp J_{\rm mom}})^{-1}J_{\rm mom}^\tp(S-\mu_S)$. We divided the sample standard deviation of each resulting contribution by $\sqrt G$.

We generated 500 independent samples for each link and cluster count. Seed 2026122737 gave separate random streams by link, cluster count and replication. All methods produced both intervals in every sample. Across slopes and links the average widths of the marginal 95\% Wald intervals at $G=30\,000$ ranged from 0.068 to 0.143 for likelihood, 0.094 to 0.180 for moments and 0.074 to 0.175 for regression on empirical Bayes predictions. At $G=300\,000$ the corresponding ranges were 0.021--0.045, 0.029--0.053 and 0.023--0.055. Monte Carlo standard errors were at most 0.0021 for the nine-moment means and approximately 0.97 percentage points for coverage near 95\%. The reductions in root mean squared error reported in \S\,7.3 equal one minus the ratio of the unrounded errors for moments and regression on empirical Bayes predictions.

We used Fisher scoring for likelihood and Gauss--Newton steps for moments, with a line search and a bounded quasi-Newton solver if needed. The replication archive gives the starting point and bounds. All fits were interior. For the average estimating function $\bar u_{\rm fit}$ over clusters, $\{\bar u_{\rm fit}^\tp I^{-1}\bar u_{\rm fit}\}^{1/2}$ was below $1.4\times10^{-6}$ at every fit, with $I$ the average conditional information or $\overline{J_{\rm mom}^\tp J_{\rm mom}}$, respectively. We integrated over the normal intercept by 96-point Gauss--Hermite quadrature and evaluated the polynomial projection integrals exactly by three-point quadrature. We interpolated smooth functions of $Z$ at 24 Chebyshev nodes, retaining the observed values of $Z$ through sums of basis functions by count pattern. No grouping of $Z$ was required. Doubling the integration and interpolation orders in replications 1, 250 and 500 of each setting changed no estimate or standard error by as much as $5\times10^{-9}$.

\section{Regression from aggregate reports}\label{appdetails}
\subsection{Birthweight and hospital volume in Brazil}

We used the 2017 and 2018 public live birth files from the Sistema de Informa\c{c}\~oes sobre Nascidos Vivos (SINASC), the registry linked to mortality records by \citet{paixao} in a study of congenital Zika syndrome. We counted singleton live births in hospitals (\texttt{GRAVIDEZ} and \texttt{LOCNASC} both 1) by seven-digit facility code (\texttt{CODESTAB}, excluding all zeros or all nines). We defined volume $N_{\rm prev}$ as the preceding year's count before exclusions by mode of delivery or weight and required $N_{\rm prev}>0$. We used $Z=\log_2(N_{\rm prev}/1000)$. For each birth month (\texttt{DTNASC}) in 2018 we retained vaginal and caesarean deliveries (\texttt{PARTO} 1 and 2) with weights of 500--6000\,g (\texttt{PESO}). A hospital qualified in that month if it had at least ten births of each type. In 2018 the 15\,888 qualifying hospital months included 1\,123\,478 vaginal and 1\,247\,248 caesarean births. The quartiles of the combined counts were 58, 109 and 198.

Set $Y=(\text{weight in grams}-3200)/200$. Each month we weighted eligible hospitals equally and projected $B=H-A$ on $r$ in (2). A unit increase in $Z$ compares volumes $2N_{\rm prev}$ and $N_{\rm prev}$, so the coefficient $\delta_\ell$ of $Z$ in month $\ell$ compares the fitted gaps at $A=0$. Equation (8) averages these coefficients over the twelve months and converts to grams. Given the cluster state, including both stratum sizes and $Z$, we assume independence across births and a common birthweight distribution within each delivery mode. The distributions may vary with the stratum sizes.

\par\smallskip\noindent\emph{First round.}
Given the number $N$ of vaginal births and the first four power sums for vaginal births, calculate $U_k=V_k$ in (7) through order four with $U_0=1$, and let $\bar Y_1$ be the sample mean over $M$ caesarean births. For $0\le j\le2$, the statistic $U_j\bar Y_1-U_{j+1}$ has conditional mean $A^jB$. Thus the seven numbers in \S\,6.2 suffice to compute all seven statistics of \S\,4.4 for $p=1$, $d=2$ before linkage to $Z$. When multiplication within hospitals is possible after linkage, $U_1\bar Y_1$ and $U_2\bar Y_1$ can be formed then. Suppress the month index. For
\[
 \mathcal I=\{(0,0),(1,0),(0,1),(1,1),(0,2)\},
\]
the entries of $r$ have exponents $(i,j)\in\mathcal I$ in $Z,A$, respectively. After linkage each hospital contributes 17 entries
\[
 (Z^iU_j:0\le i\le 2,\;0\le j\le4-i),\qquad
 (Z^iU_j \bar Y_1:(i,j)\in\mathcal I).
\]
There are 12 distinct exponent pairs after adding any two pairs in $\mathcal I$. For hospital $g$ form $Q_g$ from $rr^\tp$ by replacing $A^j$ by $U_j$ and $t_g$ from $rH$ by replacing $A^jH$ by $U_j\bar Y_1$. The first 12 sums therefore supply $Q_{\rm tot}=\sum_g Q_g$. The remaining five supply $t_{\rm tot}=\sum_g t_g$. Solving gives $\hat\theta_H=Q_{\rm tot}^{-1}t_{\rm tot}$ and $\hat\delta=\mathbf e_2^\tp\hat\theta_H$, where $\mathbf e_2$ selects the second entry. Subtracting $A$ from $H$ leaves this coefficient unchanged. The twelve monthly matrices $Q_{\rm tot}$ were all positive definite.

\par\smallskip\noindent\emph{Second round.}
Send the monthly fitted coefficients and $\mathbf e_2^\tp Q_{\rm tot}^{-1}$ back to the hospitals. These determine the derivatives of $\hat\Delta$ with respect to the first-round totals in \S\,6.2. Differentiating $Q_{\rm tot}\hat\theta_H=t_{\rm tot}$ gives the following contribution from hospital $g$ to the annual estimate
\[
 d_{g\ell}=(200/12)\,\mathbf e_2^\tp Q_{\rm tot}^{-1}(t_g-Q_g\hat\theta_H)
\]
for each eligible month $\ell$, using that month's fit throughout. Take $d_{g\ell}=0$ otherwise. The contributions sum to zero across hospitals by the fitted equations. Each hospital sums its contributions across months before squaring, retaining the cross-products between months. One further total $\sum_g(\sum_\ell d_{g\ell})^2$ estimates the variance of $\hat\Delta$ under independence across hospitals. The 204 first-round totals and this one variance total are in the archive. The result was checked independently by reading the individual records a second time, recursively accumulating elementary symmetric functions in integer grams centred at 3200, and calculating the equations directly for $B$. The maximum discrepancy in monthly estimates, the annual estimate and its standard error was below $10^{-9}$\,g.

For the asymptotic justification, stack the twelve monthly vectors of 17 contributions per hospital, inserting zeros for ineligible months. With independent identically distributed hospitals, finite second moments of these vectors and nonsingular limiting monthly moment matrices, consistency and asymptotic normality follow from the law of large numbers and the delta method. Dependence across months within a hospital is unrestricted. The final sum of squares is specific to this contrast.

\subsection{Joint likelihood and regression on empirical Bayes predictions}

Aggregate reporting has been used in hospital comparisons \citep{echo}, and Gaussian models can preserve likelihood information in grouped summaries \citep{luo,papa}. In this analysis the two comparison methods use hospital-specific summaries beyond the 205 pooled numbers.

Within each month the working model conditional on $Z$ assumes
\[
 A\sim N(\mu_0+\mu_1 Z,\tau),\qquad
 H\mid A,Z\sim N(\alpha+\delta Z+(1+\beta+\eta Z)A+\gamma A^2,\omega),
\]
where $\tau,\omega$ denote variances. It assumes independence of the random coefficients from the stratum sizes given $Z$ and independent Gaussian errors with variances $\sigma_0^2$ for vaginal and $\sigma_1^2$ for caesarean deliveries. It therefore specifies the same conditional mean basis as (2). Given $A,Z,N,M$, the two sample means have independent normal laws with means $A$ and the displayed conditional mean for $H$, and variances $\sigma_0^2/N$ and $\omega+\sigma_1^2/M$, respectively. We integrated over $A$ and included the within-stratum residual sums of squares in the likelihood. Thus stratum sizes, sums and sums of squares by hospital and delivery mode suffice given $Z$. We used two starting points and adaptive Gaussian quadrature centred using a local linearization of the quadratic conditional mean. Doubling the quadrature order from 24 to 48 changed every hospital-month log likelihood and score component at the solution by less than $10^{-8}$. All fitted variances were interior. The largest absolute component of the mean score was below $3\times10^{-6}$.

We used the posterior means of $A,H$ given the stratum sizes, sample means and $Z$ from this same fit, regressing their difference on $r$ evaluated at the predicted intercept. Let $\xi_{\rm Br}$ collect the model parameters. For the likelihood score $s_g(\xi_{\rm Br})$ at the fitted parameter $\hat\xi_{\rm Br}$ the monthly contributions to the parameter estimates are $-(\sum_g\partial s_g/\partial\xi_{\rm Br}^\tp)^{-1}s_g$. For the EB regression we added the derivative of the fitted regression with respect to $\xi_{\rm Br}$ times these contributions to the ordinary regression contributions at fixed $\xi_{\rm Br}$. We summed contributions within hospitals across months, taking paired differences before squaring. We used normal quantiles for pointwise intervals. The last three rows of Table~4 therefore use hospital contributions from both methods in each comparison. The paired intervals quantify differences between estimators. They cannot establish which estimate is closer to $\Delta$.

We explored outcomes, hospital characteristics, time windows and eligibility rules. The intervals omit adjustment for this exploration. Referral patterns and clinical indications may affect the associations.

To see why the EB regression can differ from the population regression even under a correct model, consider the normal equations for $H$. Given any report $\mathcal O$ including the covariates, the model-based calculation uses $\E(rr^\tp\mid\mathcal O)$ and $\E(rH\mid\mathcal O)$. Even with the first matrix known, replacing the latter vector by $\E(r\mid\mathcal O)\E(H\mid\mathcal O)$ changes the population coefficient by $-\Gm^{-1}\E\{\mathrm{cov}(r,H\mid\mathcal O)\}$ under a correct model. Substituting predicted regressors also changes the first matrix. Powers of posterior means can differ from posterior moments.

\par\smallskip\noindent\emph{Relation to linear correction.}
For linear adjustment with a binary cluster characteristic, the equations separate by category. Put $\bar B_{\rm obs}=\bar Y_1-\bar Y_0$ and $\hat v_0=s_0^2/N$, where $s_0^2$ is the reference sample variance with divisor $N-1$. Under the independence assumptions of \S\,2.1 the ERF estimates of $A^2$ and $AB$ are $\bar Y_0^2-\hat v_0$ and $\bar Y_0\bar B_{\rm obs}+\hat v_0$. Eliminating the intercept within either category gives the fitted slope of $B$ on $A$ as
\[
 \frac{\operatorname{cov}(\bar Y_0,\bar B_{\rm obs})+\bar v_0}{\V(\bar Y_0)-\bar v_0},
\]
where $\bar v_0$ is the category average of $\hat v_0$ and the empirical covariance and variance use the category size as divisor. This equals the linear correction of de Chaisemartin \& Deeb (2026, equations (6)--(8), \S\,3.2) applied with equal weights whenever the equations are nonsingular.

\subsection{Two measurements per child in Bangladesh}

We used the public anthropometry file from the Water, Sanitation and Hygiene (WASH) Benefits Bangladesh trial \citep{luby}. We asked whether the regression of mean length or height for age on mean body mass index for age differed between clusters assigned to combined water, sanitation and handwashing interventions and other clusters. Both variables are age-standardized scores. Both scores use length or height measured after assignment. Our estimand describes an association between cluster means.

At the second survey we retained one index child per compound (\texttt{childid} equal to \texttt{T1}). Of 4605 such children, 4554 had both scores (\texttt{bmiz}, \texttt{laz}). Requiring at least four children with both measurements left 4510 children in 705 geographical clusters, with four to eight children each (median six). Each cell defined by category and cluster size then contained at least six clusters. The two arms combining water, sanitation and handwashing, with or without nutrition, contributed 175 clusters ($Z=1$). The control and four single-intervention arms contributed 530 ($Z=0$). The two categories included 1145 and 3365 children, respectively.

Let $X_{{\rm bmi},i}$ be the body mass index score and $X_{{\rm len},i}$ the length or height score for child $i$. These scores have underlying cluster means $A,H$, respectively. For a cluster of $n$ children use the vector
\[
 a_{\rm cl}=\left(1,\bar X_{\rm bmi},\bar X_{\rm len},
 \frac{\sum_{i\ne j}X_{{\rm bmi},i} X_{{\rm bmi},j}}{n(n-1)},
 \frac{\sum_{i\ne j}X_{{\rm bmi},i} X_{{\rm len},j}}{n(n-1)}\right)^\tp .
\]
The fourth entry equals $\bar X_{\rm bmi}^2-s_{\rm bmi}^2/n$, where $s_{\rm bmi}^2$ is the sample variance. The last entry equals $\bar X_{\rm bmi}\bar X_{\rm len}-s_{\rm bmi,len}/n$, where $s_{\rm bmi,len}$ is the sample covariance with divisor $n-1$. Subtracting this term removes the contribution from pairs of measurements on the same child. Within-child dependence is unrestricted. Under conditional independence across children with common conditional means, Theorem~\ref{serialgeneral} in \S\,S10.1 gives these moment identities for $d=1$. Take $W=(X_{{\rm bmi},i})_{i=1}^n$, $C_j^{\rm cmp}=X_{{\rm len},j}$, $\zeta_j=0$, $H_j=H$ and take $R_j=(X_{{\rm bmi},i}:i\ne j)$. Given the common conditional means, the identities also follow directly if the relevant cross-child conditional covariances vanish. Residual dependence across children can bias the products. Subtracting $A$ from $H$ reduces both slopes by one. Hence the difference $\eta$ in slopes for $H$ on $A$ is the coefficient of $AZ$ in the regression of $H-A$ on $A$ and $Z$ with their product.

For category $z$ let $a_{\rm sum}=(a_1,\ldots,a_5)^\tp$ be the sum of the vectors $a_{\rm cl}$ over clusters with $Z=z$. The fitted intercept and slope for $H$ on $A$ solve
\[
 \begin{pmatrix}a_1&a_2\\a_2&a_4\end{pmatrix}
 \begin{pmatrix}\hat\alpha_z\\\hat\beta_{Hz}\end{pmatrix}
 =\begin{pmatrix}a_3\\a_5\end{pmatrix}.
\]
The slope contrast is $\hat\beta_{H1}-\hat\beta_{H0}$.

\subsection{Computation and inference by randomization block}

Within each category the Gaussian model assigns $(A,H)^\tp$ mean $\mu$ and covariance $\Sigma_{\rm c}$ independently of cluster size. The paired Gaussian errors for a child have covariance $F$ and are independent across children and independent of cluster means. As in \S\,4.2, put $W_g=(\bar X_{\rm bmi},\bar X_{\rm len})^\tp$ for cluster $g$. Put $\Sigma_{\rm e}=F/n$, $\Sigma=\Sigma_{\rm c}+\Sigma_{\rm e}$ and let $\mathcal W_{\rm within}$ be the within-cluster sum of centred outer products of the two child scores. Twice the negative log likelihood per cluster, up to constants, is
\[
 \log|\Sigma|+(W_g-\mu)^\tp\Sigma^{-1}(W_g-\mu)
       +(n-1)\log|F|+\operatorname{tr}(F^{-1}\mathcal W_{\rm within}).
\]
The fitted line for $H$ on $A$ has slope $(\Sigma_{\rm c})_{12}/(\Sigma_{\rm c})_{11}$ and passes through $\mu$ at the fitted parameters. For the EB regression we obtained $S_g^{\rm pred}=\mu+\Sigma_{\rm c}\Sigma^{-1}(W_g-\mu)$ from this fit and regressed $S_{g2}$ on $S_{g1}$ within each category. For nonsingular $\Sigma_{\rm c}$ the fitted rule recovers $W_g=S_g^{\rm pred}+\Sigma_{\rm e}\Sigma_{\rm c}^{-1}(S_g^{\rm pred}-\mu)$. We recovered both means from the fitted predictors to within $10^{-10}$ in all 705 clusters. At fixed $n,Z$, the likelihood and the moments of predictions require only the count of clusters and the sums of $W_g,W_g W_g^\tp,\mathcal W_{\rm within}$, since predictions are affine in $W_g$.

For each of the $K=90$ randomization blocks, stack the two category sums of $a_{\rm cl}$ to form $T^{\rm blk}_k$. Put $T^{\rm blk}=\sum_k T^{\rm blk}_k$, $P_{\rm blk}=\sum_k T^{\rm blk}_k(T^{\rm blk}_k)^\tp$. The difference in the two fitted slopes is a function $f(T^{\rm blk})$ given by the equations in \S\,S6.3. Treating blocks as independent allows dependence among clusters in a block. With finite second moments, nonsingular limiting equations and independent identically distributed blocks, consistency and the normal limit follow by applying the law of large numbers and the delta method to the block totals. The variance estimate is
\[
 \frac{K}{K-1} f'(T^{\rm blk})\{P_{\rm blk}-T^{\rm blk}(T^{\rm blk})^\tp/K\}f'(T^{\rm blk})^\tp .
\]
Thus the ten entries of $T^{\rm blk}$ and the 55 distinct entries of the symmetric $10\times10$ matrix $P_{\rm blk}$ suffice for the ERF estimate and its standard error given $K$. For paired comparisons we also used cross-products of the block contributions from different methods. We calculated the variance of their differences with the same finite-sample factor, accounting for estimation of the prediction rule. We formed intervals with $t_{89}$ quantiles.

The ERF estimate of the slope for $H$ on $A$ was $-0.304$ with combined interventions and $0.550$ in the other arms. The EB regression gave a larger absolute slope difference than the ERF estimator (Table~\ref{tab:wash}). This direction of change is the reverse of that in the analysis of Brazilian birthweight. The contrast in slopes is distinct from the contrast at a fixed value of $A$. For example, at $A=-0.5$ the ERF estimate of the difference in fitted means was $-0.014$ (standard error $0.050$).

\begin{table}[htbp]
\caption{WASH Benefits Bangladesh. Difference in slopes of mean length or height score on mean body mass index score between clusters with combined interventions and the remaining clusters. ML denotes joint maximum likelihood, ERF the estimator based on equation recovery functions and EB regression on empirical Bayes predictions. Intervals use 90 randomization blocks and are unadjusted for exploratory selection}
\label{tab:wash}
\centering\small
\begin{tabular*}{.88\linewidth}{@{\extracolsep{\fill}}lrrr@{}}
\toprule
Method or difference&Estimate&Standard error&95\% interval\\
\midrule
ML&$-0.967$&0.355&$[-1.673,-0.261]$\\
ERF&$-0.854$&0.359&$[-1.568,-0.140]$\\
EB&$-1.208$&0.380&$[-1.964,-0.453]$\\
\midrule
ML $-$ ERF&$-0.113$&0.102&$[-0.315,0.090]$\\
ERF $-$ EB&$0.354$&0.148&$[0.060,0.649]$\\
ML $-$ EB&$0.241$&0.114&$[0.015,0.468]$\\
\bottomrule
\end{tabular*}
\end{table}

We explored survey rounds, measurement pairs, intervention groupings and cluster sizes. The rounds share many children.

\section{Identification with unrestricted mixing distributions}
\subsection{Why any one contrast requires all the stated moments}

We prove Theorem~1(i) for the two-stratum scheme with binary $Z$. Write $r=r_d(A,Z)$, where $A=A(u_0)$ and $H=H(u_1)$. Let $\mathbf e_A$ select $A$, the third entry of $r$. Since $H=B+A$, the coefficient vector $\theta_d^H$ for the regression of $H$ on $r$ satisfies
\[
 \Gamma_d=\E(rr^\tp),\qquad \theta_d^H=\Gamma_d^{-1}\E(rH)=\theta_d+\mathbf e_A .
\]
The two conditional reporting laws are the same in both categories. The states in the two strata can be combined arbitrarily. Conditional independence of the summaries thus allows arbitrary dependence between the two states.

\par\smallskip\noindent\emph{Identification from each stratum separately.}
For $i=0,1$, let $\mathcal T_i$ map a finite signed measure on the corresponding state space to the mixture of the conditional report laws with those signed weights. Write the conditional laws as $\mathcal K_0(\cdot\mid u_0),\mathcal K_1(\cdot\mid u_1)$. A marginal moment is identified over all admissible mixing laws precisely when its integrand integrates to zero against every signed measure in the kernel of $\mathcal T_i$ satisfying the same absolute moment conditions. Indeed, a difference of observationally equivalent laws belongs to this kernel. Conversely, a nonzero element of the kernel has mass zero, so its positive and negative parts can be normalized by the same constant to give such a pair of laws. The two conditions are therefore
\begin{align*}
 \mathcal T_0\nu=0&\ \Longrightarrow\ \int A^j\,\mathrm d\nu=0 \quad (1\le j\le 2d),\\
 \mathcal T_1\rho=0&\ \Longrightarrow\ \int H\,\mathrm d\rho=0 ,
\end{align*}
where $\int |A|^{2d}\,\mathrm d|\nu|$ and $\int H^2\,\mathrm d|\rho|$ are finite.

Within a category let $\nu_{\rm joint}$ be the difference of two laws of $(u_0,u_1)$ giving the same joint report law. For any event $\mathcal E$ defined by the comparison summary, the $u_0$ marginal of $\mathcal K_1(\mathcal E\mid u_1)\,\mathrm d\nu_{\rm joint}(u_0,u_1)$ is in the first kernel. Hence $\int A^j \mathcal K_1(\mathcal E\mid u_1)\,\mathrm d\nu_{\rm joint}=0$ for $0\le j\le 2d$. Taking the whole space for $\mathcal E$ identifies $\Gamma_d$ after averaging over categories. For $0\le j\le d$, the $u_1$ marginal of $A^j\,\mathrm d\nu_{\rm joint}$ belongs to the second kernel and has a finite absolute second moment in $H$ by the mixed moment assumption. Thus $\int A^j H\,\mathrm d\nu_{\rm joint}=0$. After averaging over categories, these equalities identify $\theta_d^H$ and hence $\theta_d$.

\par\smallskip\noindent\emph{Choosing a distribution of $(A,Z)$ under which the contrast changes.}
Let $A$ range over a nondegenerate interval of attainable values and $Z$ over both categories. Consider finitely supported laws of $(A,Z)$ with $\Gamma_d>0$. Write $S_z$ for the span of $r_d(a,z)$ over this interval. It contains $r_d(a,z)$ for every real $a$ by polynomial interpolation. Fix $c\ne0$. In at least one category the polynomial
\[
 \phi_{c,z}(a)=c^\tp\Gamma_d^{-1}r_d(a,z)
\]
is nonzero, since $c=\E\{r_d(A,Z)\phi_{c,Z}(A)\}$. For a nonzero linear combination of $\delta$ and $\eta$ it is nonzero in both categories. To see this, use the equivalent basis consisting of a separate intercept and slope for each category followed by the common powers. In this basis each contrast has a nonzero coordinate specific to each category.

Suppose $\phi_{c,z}$ is nonzero for some such distribution. For every fixed $0\ne w_*\in S_z$ we can choose a finite distribution with $c^\tp\Gamma_d^{-1}w_*\ne0$. Suppose to the contrary that this inner product vanishes for every such distribution. It then vanishes if we mix the original distribution with a point mass at $(a,z)$. Differentiating with respect to the mixing weight at zero gives
\[
 \phi_{c,z}(a)\,r_d(a,z)^\tp\Gamma_d^{-1}w_*=0
\]
throughout the interval. The second polynomial must vanish identically since the first does not. This contradicts $w_*^\tp\Gamma_d^{-1}w_*>0$. For any finite list of nonzero contrasts of $\delta,\eta$ we can make all inner products nonzero at once. Mix the distributions chosen separately for the contrasts. After multiplication by the determinant, each inner product is a nonzero polynomial in the mixing weights, so one can avoid the union of the zero sets.

\par\smallskip\noindent\emph{Failure in the reference stratum.}
Take $\nu$ witnessing failure of the first condition and set $a_{\nu,j}=\int A^j\,\mathrm d\nu$. In particular $a_{\nu,0}=0$. Choose attainable comparison values $H^{(0)}<H^{(2)}$ and an interior value $H^{(1)}$. Fix a state $u_1^*$ with $H(u_1^*)=H^{(0)}$. We seek a common polynomial $P_*(a)$ in both categories so that $r^\tp \theta_d^H=P_*(A)$ initially and
\[
 w_*=\int r_d(A,z)\{H^{(0)}-P_*(A)\}\,\mathrm d\nu\ne0 .
\]
If any of $a_{\nu,1},\ldots,a_{\nu,d}$ is nonzero take $P_*=H^{(1)}$. Otherwise take $P_*(a)=H^{(1)}+t_* a^d$ with $t_*\ne0$, since at least one of $a_{\nu,d+1},\ldots,a_{\nu,2d}$ is then nonzero. In the latter case the direction of $w_*$ is independent of $|t_*|$.

Choose the finite distribution above for this $w_*$. On its finite support choose $|t_*|$ small enough if necessary, and mix the two comparison values to realize the conditional means $P_*(a)$ strictly between them. Each support point for $A$ is represented by an attainable reference state. Mix this law with a small positive mass on $|\nu|/\|\nu\|_{\rm TV}$ in category $z$ at $u_1^*$, where $\|\nu\|_{\rm TV}$ is the total variation norm, the mass of $|\nu|$. This changes the equations $\E\{r(H-r^\tp \theta_d^H)\}=0$ by a vector of order equal to that mass. Restore the equations exactly by modifying the comparison means at a set of original support points whose rows form an invertible square matrix. The modifications tend to zero with the added mass, so they are feasible. This step also handles unbounded support of $\nu$. Positive definiteness and the nonzero inner products persist by continuity.

Finally add $\tau\nu$ in category $z$ at $u_1^*$ for small $\tau$ of either sign. These are probability laws with identical reports, since the perturbation is dominated by the added mass and $\mathcal T_0\nu=0$. Writing $\Gamma_{d,\tau}$ for the new matrix and subtracting the normal equations gives exactly
\[
 c^\tp(\theta_{d,\tau}-\theta_{d,0})=\tau c^\tp\Gamma_{d,\tau}^{-1}w_* .
\]
This changes the selected contrast. All the listed contrasts start at zero since $P_*$ is common. The same pair of laws gives strict reversals for all of them when the inner products are chosen jointly.

\par\smallskip\noindent\emph{Failure in the comparison stratum.}
Take $\rho$ with $\mathcal T_1\rho=0$ and $\int H\,\mathrm d\rho\ne0$. Choose a finitely supported distribution of $(A,Z)$ with $\Gamma_d>0$ and a point $(a,z)$ with $\phi_{c,z}(a)\ne0$. For simultaneous sign reversals avoid the roots of all the listed polynomials. Give this point a sufficiently small positive mass if it was absent, so the inner products remain nonzero. Start with a common interior comparison mean at every support point. At the selected point mix in a small amount of $|\rho|/\|\rho\|_{\rm TV}$ and adjust the original two comparison weights to preserve the mean. Add $\tau\rho$ to this conditional law for either sign of small $\tau$. Reports and $\Gamma_d$ are unchanged. The right side of the normal equations changes by $\tau r_d(a,z)\int H\,\mathrm d\rho$ times the mass of that point. This proves the claim.

\subsection{What survives for a joint reporting rule}

For a known joint reporting law that need not factor, let $\mathcal T$ map the law of the entire state, including the observed category, to the law of its report. Extend this map linearly to finite signed measures. Allow arbitrary mixing subject to the required absolute moments, and assume $\theta_d^H$ ranges over a set with nonempty interior. Then the full coefficient vector is identified over all admissible laws with $\Gamma_d>0$ exactly when
\[
 \mathcal T\nu_{\rm joint}=0\ \Longrightarrow\
  \int rr^\tp\,\mathrm d\nu_{\rm joint}=0,\qquad \int rH\,\mathrm d\nu_{\rm joint}=0
\]
for every finite signed measure with the same absolute moment conditions. Sufficiency follows from the normal equations. For necessity, take an admissible law $F$ with $\Gamma_d(F)>0$ and a nonzero $\nu_{\rm joint}$ in the kernel. Put $F_\epsilon=(1-\epsilon)F+\epsilon|\nu_{\rm joint}|/\|\nu_{\rm joint}\|_{\rm TV}$ for $0<\epsilon<1$. Adding $\tau\nu_{\rm joint}$ for small $\tau$ preserves the report law. If $\theta_d^H$ is identified, it is the same under $F_\epsilon$ and $F_\epsilon+\tau\nu_{\rm joint}$. Subtracting the normal equations under these two laws and dividing by $\tau\ne0$ gives
\[
 \int rH\,\mathrm d\nu_{\rm joint}=\left(\int rr^\tp\,\mathrm d\nu_{\rm joint}\right)\theta_d^H(F_\epsilon).
\]
Let $\epsilon$ decrease to zero and vary $\theta_d^H(F)$ over an open set. The two integrals must vanish separately. For finitely many possible reports each moment functional then factors through the finite-dimensional image of $\mathcal T$. Extending the functional linearly gives a report statistic with the specified conditional expectation, by evaluation at point masses. Section S7.5 gives the additional argument for single contrasts.

For a continuous report, identification need not give an integrable unbiased statistic. Let $A\in[-1,1]$ and report $Y_*=A^3+\epsilon_*$ with independent standard normal error $\epsilon_*$. Division by the characteristic function of $\epsilon_*$ identifies the law of $A^3$, hence that of $A$. An unbiased statistic for $A$ would have expectation $\sqrt[3]{\mu_*}$ under $N(\mu_*,1)$ for $|\mu_*|\le1$. Integrability under $N(\pm1,1)$ permits differentiation at zero, a contradiction. Indeed, for $|\mu_*|\le1/2$ the absolute derivative of the density is bounded by a constant times the sum of the two endpoint densities.

\subsection{Binomial reports and what a known variance leaves unidentified}

As in \S\,3.5, write $A=g_{\rm link}(\varpi_0)$ and $H=g_{\rm link}(\varpi_1)$. In a stratum with success probability $\varpi$ and $n$ observations the probabilities $\binom nk\varpi^k(1-\varpi)^{n-k}$ span the polynomials of degree at most $n$ since factorial moments recover the monomials. On any nondegenerate interval, interpolate a function outside this span at $n+1$ distinct points and choose one more where it differs. The difference between the function and its interpolant at that point is an integral of the function against a finite signed measure annihilating all count probabilities. Such measures show that the comparison condition in Theorem~1(i) requires $g_{\rm link}$ to agree on the interval with a polynomial of degree $d_{\rm link}\le M$. Applying the reference condition to $g_{\rm link}^{2d}$ then gives $N\ge2d\,d_{\rm link}$. These requirements suffice by direct substitution. All counterexamples to identification needed here have finite support. Thus $\E(|A|^{2d}+H^2)<\infty$ suffices, since any polynomial link is bounded on the probability interval.

To illustrate nonidentification with a logit link take $N$ arbitrary, $M=2$, $A$ uniform on $[-0.2,0.2]$ and $Z$ independent with equal category probabilities. Conditional on $A=a,Z=z$, give $\varpi_1$ the four values $(0.1,0.3,0.7,0.9)$ with weights
\[
 (1/4-\tau_a,1/4,1/4,1/4+\tau_a)\ \pm\ 0.1z(1+a)(-1,2,-2,1),\qquad \tau_a=\frac{a+a^2/2}{2\log 9}.
\]
All weights are positive. The perturbation preserves the first two conditional moments of $\varpi_1$ and therefore the conditional law of the two success counts. Yet
\[
 \E_\pm(B\mid a,z)=a^2/2\ \pm\ 0.1\{2\log 9-4\log(7/3)\}z(1+a).
\]
Both $\delta$ and $\eta$ reverse sign, each with magnitude about $0.101$.

Even a polynomial conditional mean of $B$ and a known constant conditional variance together do not restore identification with logit or probit links. Fix finite $M$ and choose a law of bounded $(A,Z)$ with $\Gamma_d>0$. Let $f_0(\varpi\mid a)$ be the conditional density of $\varpi=\varpi_1$ when $H=a+\epsilon_1^*$ for an independent centred normal error $\epsilon_1^*$ of variance $\sigma^2>0$. On a nondegenerate closed interval strictly inside $(0,1)$ the functions $1,\varpi,\ldots,\varpi^M,g_{\rm link}(\varpi),g_{\rm link}(\varpi)^2$ are linearly independent. A linear relation would extend by analyticity to $(0,1)$, where divergence at an endpoint forces the coefficients of $g_{\rm link}^2$ and $g_{\rm link}$, in turn, to vanish. Inverting their Gram matrix for Lebesgue measure on the interval gives bounded dual functions $w_1^*,w_2^*$ supported there that annihilate the monomials and satisfy $\int g_{\rm link}^k w_j^*=\one(k=j)$ for $k,j=1,2$. For any fixed vector $v_0^*$ put $\Delta_\epsilon=\epsilon r_d^\tp v_0^*$ and set
\[
 f_\pm=f_0\pm\Delta_\epsilon w_1^*+(\pm 2a\Delta_\epsilon+\Delta_\epsilon^2)w_2^* .
\]
For sufficiently small $\epsilon>0$ these are densities since $f_0$ is uniformly positive on the interval. All probabilities of the success counts agree, but $\E_\pm(B\mid a,z)=\pm\Delta_\epsilon$ and $\V_\pm(B\mid a,z)=\sigma^2$. The conditional distribution of the centred residual is allowed to vary with $a,z$.

\subsection{Two ways in which the polynomial obstruction disappears}

\emph{Finite support.} Suppose that, in each category, $\varpi_0,\varpi_1$ have at most $J_0,J_1$ distinct possible values respectively, with arbitrary dependence. The joint law is identified for $N\ge 2J_0-1$ and $M\ge 2J_1-1$. Two candidate marginal laws differ on at most $2J_x$ points. Their difference integrates every monomial through degree $2J_x-1$ to zero, so the Vandermonde matrix gives equality. Products of Lagrange polynomials that select one point in each support then give the joint masses from the mixed factorial moments. For known supports $N\ge J_0-1$ and $M\ge J_1-1$ suffice. On a fixed compact probability interval inside $(0,1)$, minimizing distance to the empirical probabilities of the success counts over these mixing laws gives a consistent projection for any continuous link and nonsingular population matrix. The class is compact and the probability map continuous and injective. The result concerns the mixing law, irrespective of any labelling of points. Too few distinct reference values can make the projection singular.

\par\smallskip\noindent\emph{Poisson counts.} For positive rates $\omega_0,\omega_1$ set $A=\log\omega_0$, $H=\log\omega_1$. Let $K_0^{\rm P},K_1^{\rm P}$ be conditionally independent Poisson counts with means $N\omega_0,M\omega_1$ given the rates and $Z$. For any $N,M\ge1$ the joint probability generating function in each category gives
\[
 \E(\zeta_0^{K_0^{\rm P}}\zeta_1^{K_1^{\rm P}}\mid Z)=
 \E[\exp\{-N(1-\zeta_0)\omega_0-M(1-\zeta_1)\omega_1\}\mid Z]\qquad (0<\zeta_0,\zeta_1<1).
\]
This is the joint Laplace transform on an open rectangle. Analytic continuation in each argument gives the transform throughout the positive quadrant and continuity gives the axes. At nonnegative integer arguments these values give all mixed moments of $(e^{-\omega_0},e^{-\omega_1})$. Polynomial approximation on the unit square identifies its law and hence that of the rates.

To construct a consistent estimator of the regression from these count probabilities, bound $\E(|A|^{2d+\epsilon_0}+|H|^{2d+\epsilon_0}\mid Z)$ by a known constant for some fixed $\epsilon_0>0$. The resulting class of log-rate laws is weakly compact by tightness and lower semicontinuity. Enumerate the count cells and minimize the sum of the absolute discrepancies between empirical and fitted probabilities weighted by $2^{-j}$ for cell $j\ge1$. Each probability is continuous under weak convergence, and the criterion converges uniformly by the law of large numbers on finite sets and the geometric tail bound. Identification implies weak consistency of the fitted laws. Uniform integrability gives convergence of the required moments and hence consistency of the estimated regression coefficients when $\Gamma_d>0$. This argument does not establish a root-$G$ rate for $G$ clusters. Recording only whether an event occurred loses the full count transform.

\subsection{Proof of Theorem 1 for joint reports and general covariate designs}

\emph{Values of contrasts.}
Allow a column $r=r(U,Z)$ of linearly independent polynomials including the constant, where $U$ is a vector of latent regressors. Write $\Gm=\E(rr^\tp)>0$, $\theta=\Gm^{-1}\E(rV)$. Suppose that $(U,Z,V)$ can take every value in an open box. Allow every distribution of the state with finite second moments of $r,V$ and nonsingular $\Gm$. For a finite signed measure $\nu$ on states with these absolute moments define
\[
 M_\nu=\int rr^\tp\,\mathrm d\nu,\qquad a_\nu=\int rV\,\mathrm d\nu .
\]
As in \S\,S7.2, $\mathcal T$ maps signed measures on states to signed measures on reports. We call $\nu$ a null measure for the reporting rule if $\mathcal T\nu=0$. If $M_\nu=a_\nu=0$ whenever $\mathcal T\nu=0$, the entire regression is identified. We show that identifying the value of a single contrast $c^\tp\theta$, $c\ne0$, requires both equalities.

Use any finitely supported law of $(U,Z)$ in the box with nonsingular $\Gm$. The attainable $\theta$ contain an open set, since conditional means of $V$ at support points whose regressor rows form a basis can be varied independently. For $\mathcal T\nu=0$, $\nu\ne0$, mix the population with mass $\epsilon$ on $|\nu|/\|\nu\|_{\rm TV}$ and then add $\tau\nu$ for small $\tau$ of either sign. The added signed measure has mass zero. With subscript $\epsilon$ denoting the mixture before adding $\tau\nu$, the exact change in the contrast is
\[
 \tau\,c^\tp(\Gm_\epsilon+\tau M_\nu)^{-1}(a_\nu-M_\nu\theta_\epsilon).
\]
If the contrast is identified, the change vanishes. To see what this implies, divide by $\tau$ and let $\tau$, then $\epsilon$, tend to zero. Varying $\theta$ on the open set shows that $c^\tp\Gm^{-1}w_*=0$ for $w_*=a_\nu$ and every column $w_*$ of $M_\nu$. This holds for every such $\Gm$. Mixing this law of $(U,Z)$ with a point mass whose regressor is $r$ and differentiating at zero mixing weight gives
\[
 (c^\tp\Gm^{-1}r)(r^\tp\Gm^{-1}w_*)=0
\]
throughout the box. The first polynomial is nonzero by independence of the basis. The second must vanish identically, so $w_*=0$. This proves necessity. This argument for the value of a contrast does not require the interval for $V$ to contain zero.

\par\smallskip\noindent\emph{Signs.}
Now let the interval for $V$ contain zero. For any fixed $c\ne0$ the exact condition for identification of the sign, including zero, is
\[
 \mathcal T\nu=0\ \Longrightarrow\ a_\nu=0,\qquad M_\nu\in{\rm span}\{cc^\tp\}.
\]
Indeed, to test necessity take $\theta$ near zero in $c^\perp$. After the $\epsilon$ mixture, restore $\theta_\epsilon=\theta$ by adjusting the conditional means of $V$ at the original basis points. The required changes are $O(\epsilon)$ since the equations in these means have an invertible coefficient matrix at $\epsilon=0$. The mass dominating $\nu$ is left intact. If $c^\tp\Gm^{-1}(a_\nu-M_\nu\theta)\ne0$, the two signs of $\tau$ give strictly opposite signs. Hence identification forces this expression to vanish for every such $\Gm,\theta$. First set $\theta=0$, then vary it along each direction in $c^\perp$. The polynomial argument above gives $a_\nu=0$ and $M_\nu c^\perp=0$. Symmetry yields the stated condition. Conversely, adding $\Delta_* cc^\tp$ to the moment matrix at fixed right-hand side divides $c^\tp\theta$ by $1+\Delta_* c^\tp\Gm^{-1}c$, positive since both matrices are positive definite. For instance, with a single highest power $A^d$ for $d\ge2$, omitting just $\E(A^{2d})$ leaves the sign of its coefficient identified if the remaining entries are known.

Suppose $Z$ is observed and $r$ includes the pure monomial $U^\alpha$ for every term $U^\alpha Z^\beta$ present. Let $J$ be the span of a finite list of nonzero contrasts involving only terms with $\beta\ne0$. If for every null measure $\nu$ we had $a_\nu=0$ and $M_\nu J^\perp=0$, then every product of two pure monomials in the basis would integrate to zero. Multiplication of $\nu$ by a bounded function of $Z$ preserves $\mathcal T\nu=0$. Truncating powers of $Z$ and using absolute integrability gives $M_\nu=0$ for all $\nu$. Thus if full identification fails there exist a null measure $\nu$ and arbitrarily small $\theta\in J^\perp$ with $w_*=a_\nu-M_\nu\theta\ne0$. For each listed $c$ choose a finitely supported law of $(U,Z)$ with $c^\tp\Gm^{-1}w_*\ne0$ using the polynomial argument. In a mixture of these laws, the product of the numerators of these inner products is a nonzero polynomial in the mixing weights. Positive weights can therefore make all the inner products nonzero. Realize a common small $\theta$ by choosing the mean $r^\tp\theta$ on this finite support, reducing the magnitude of $\theta$ if needed while retaining the inequalities by continuity or rescaling $w_*$ when $a_\nu=0$. The preceding perturbation gives simultaneous reversals. For $U=A$ and $r=r_d(A,Z)$ the affected terms are precisely $Z,AZ$, proving the sign assertion of part (i) for general reports. No particular pattern of signs is prescribed.

The open box specifies attainable states. If the class requires a density for the continuous coordinates of $Z$, restrict the null measures to those for which the corresponding marginal of $|\nu|$ has a density. Assuming measurable choices of states in the box, replace the support points by uniform distributions on sufficiently small disjoint neighbourhoods in those coordinates. Their mean rows still span, their moment matrices converge to those of the discrete laws, and conditional means can be adjusted on the neighbourhoods. The same argument follows by continuity. These perturbations need not be available with an externally fixed marginal law.

\par\smallskip\noindent\emph{Discrete and mixed cluster characteristics.}
For $r_d(A,Z)$ the same contrast and sign results extend to arbitrary supports of $Z$ if the state space apart from $Z$ and the conditional reporting law apart from the recorded $Z$ are common across $z$. Assume the possible $(A,V)$ contain a common open box with zero in the interior of the interval for $V$, and that the rows span as $A,z$ vary. For one slope, the exact requirement is identification by the common report of
\[
 \E(A^k)\quad(1\le k\le 2d),\qquad
 \E(A^kV)\quad(0\le k\le d).
\]
These conditions suffice by conditioning on $Z$. If one fails, use a null measure $\nu$ for the common report changing that moment. Choose a polynomial $P$ of degree at most $d$ such that $w_z=\int r_d(A,z)\{V-P(A)\}\,\mathrm d\nu$ has a nonzero coordinate on $1,A,\ldots,A^d$ for every $z$. Take $P=0$ if a mixed moment changes. Otherwise use a small nonzero multiple of a monomial, since each $A^k$ through order $2d$ is the product of two basis powers. Restrict the support points for $A$ to a bounded subinterval in the box so the prescribed means $P(A)$ are interior.

For each listed $c$, choose $z_c$ with $c^\tp\Gm^{-1}r_d(a,z_c)$ a nonzero polynomial in $a$ for some law of $(A,Z)$ with $\Gm>0$. Such a value exists by the spanning assumption. Since $w_{z_c}$ lies in the span of those rows at $z_c$, the differentiation argument in \S\,S7.1 and mixing give a single law with $c^\tp\Gm^{-1}w_{z_c}\ne0$ for all listed $c$. Take a linear combination of copies of $\nu$ placed at the $z_c$, avoiding the finitely many hyperplanes on which any resulting inner product vanishes. The perturbation above about the regression $P(A)$ changes each contrast value, and reverses all the signs confined to the $Z,AZ$ coefficients. For a mixture of categorical and continuous coordinates with a density within categories, one may replace the points in open parts of each category by small neighbourhoods there as above, provided these parts already span. Thus the covariate design criterion below also applies to a common linear measurement model with such cluster characteristics.

\par\smallskip\noindent\emph{Which products can be recovered.}
Let $U=Cb$, $V=h^\tp b$ with the rows of $C$ and $h^\tp$ jointly linearly independent. For a common $X$ with $n$ rows let
\[
 \mathcal V_X={\rm span}\left\{\prod_{i\in I}(w_i^\tp b):I\subseteq\{1,\ldots,n\}\right\}.
\]
The empty product is one. At each $z$, the full regression requires all entries of $rr^\tp,rV$, viewed as polynomials in $b$, to belong to $\mathcal V_X$. Sufficiency follows by replacing each product by the product of the corresponding $Y_i$ and conditioning on the latent state. For necessity take a bounded open set of coefficients and conditionally independent responses $\pm y_{\max}$ with positive-response probabilities $(1+w_i^\tp b/y_{\max})/2$, where $y_{\max}$ exceeds all absolute means there. Every response pattern probability belongs to $\mathcal V_X$. For any missing polynomial, evaluate a basis augmented by this polynomial at as many points of the open set as there are functions, choosing the points successively to obtain an invertible matrix. Such choices exist since no nonzero polynomial vanishes on the open set. The row of the inverse extracting the added coordinate gives signed masses that annihilate all response probabilities but change the required moment. Section S7.2 applied to $V$ now proves failure of full identification. For this step it suffices to have a law with $\Gm>0$ and an open set of attainable regression coefficients. These hold also with discrete or mixed $Z$ whenever the basis spans over the allowed states and $V$ can vary about zero at these states. Testing all $z$ concerns unrestricted mixing over admissible states. For a continuous $Z$ with a density, a failure persisting on a neighbourhood is tested by averaging the perturbation there.

To characterize $\mathcal V_X$, write $\deg_{v_*} f$ for the degree in $t$ of $f(b+tv_*)$ with $b$ left indeterminate, and $m_X(v_*)=\#\{i:w_i^\tp v_*\ne0\}$. A polynomial belongs to $\mathcal V_X$ exactly when $\deg_{v_*} f\le m_X(v_*)$ in every direction. This is the case $k=0$ of \citet[Proposition~4.5(1)]{ardilaS}. A direct argument also covers repeated rows. Each product satisfies the bound. For the converse use induction on the number of nonzero forms, starting with constants. Restrict to the kernel of the last nonzero form $\ell$. In directions within this hyperplane the bound is unchanged on removing $\ell$. By induction the restriction can be represented by products of the other restricted forms. Lift this combination to a polynomial $f_1$ in the other forms. Write $f-f_1=\ell f_2$. Since directional degrees add under multiplication of nonzero polynomials, $\deg_{v_*} f_2\le m_X(v_*)-\one\{\ell(v_*)\ne0\}$ if $f_2\ne0$. Induction represents $f_2$ by the other forms, completing the proof.

With a constant in $r$, the exact test for the entries of both arrays is
\[
 h^\tp\in{\rm row}(X),\qquad
 m_X(v_*)\ge 2\max_j \deg_{v_*} r_j(Cb,z)\quad\text{for every }v_*,
\]
where degrees are taken in $b$. The linear polynomial $V$ and the squares $r_j^2$ give necessity. In any direction with maximal regressor degree $k\ge1$ the products $r_jV$ have degree at most $k+1\le2k$. At degree zero the row condition suffices. If $r$ has total degree at most $d$ in $U$ and includes the $d$th power of every coordinate of $U$, this is precisely $m_X(v_*)\ge2d$ whenever $Cv_*\ne0$, together with the row condition. The inequality fails exactly when at most $2d-1$ deletions leave only rows orthogonal to some such $v_*$. Equivalently, every such deletion must leave the row space containing the rows of $C$.

For $U=A$ and all slopes, the response directions together with the intercept direction span $\R^{p+1}$, so the rows before deletion must span all $p+1$ directions. Express the intercept direction in a basis of $p+1$ rows and remove from this basis a row with nonzero coefficient. Some $v_*$ orthogonal to the remaining $p$ basis rows then has nonzero intercept component. Thus $2d\le m_X(v_*)\le n-p$. Conversely if $n\ge p+2d$ and every set of $p+1$ rows is linearly independent, the row deletion test holds. For scalar $x$, a direction with nonzero intercept component can annihilate rows only at one nonzero covariate value. The test therefore reduces to full rank and $n-\max_{t\ne0}\#\{i:x_i=t\}\ge2d$.

When $X$ is observed and its dependence on $b$ is unrestricted, check the span condition at almost every covariate design for sufficiency. We require conditional absolute integrability of the distinct products. Measurable coefficients can be obtained by solving the finite linear systems using a generalized inverse. Integrate the recovered conditional moments before solving the population equations. If a covariate design failing the condition can have positive mass, the counterexample for fixed $X$ proves necessity over the unrestricted class. The lower bound also holds if the covariate design is required to have a density. For $p+1\le n<p+2d$, take a bounded open set of full-rank covariate designs where the above choice of a basis and omitted row is fixed. There $v_*=v_*(X)$ can be chosen continuously with first component one, bounded after shrinking the set. On $b=b_0+tv_*(X)$, every pattern probability for the two-point responses has degree at most $n-p$ in $t$. A signed $2d$th finite difference on a short interval of $t$ annihilates them but changes $A^{2d}$ by a fixed nonzero amount. Integrate over a density on the set of covariate designs and mix as in \S\,S7.2. If $n<p+1$, a generic covariate design has a null direction with nonzero intercept component and the same construction applies.

\subsection{Pooling covariate designs and retaining summaries for subsequent regressions}

\emph{Covariate designs independent of the random coefficients given $Z$.}
Suppose $X$ and $b$ are independent given $Z$. For a fixed $z$, let $\mathcal X_z$ be the support of the conditional law of $X$. The available polynomial space becomes
\[
 {\rm span}\bigcup_{X\in\mathcal X_z}\mathcal V_X .
\]
Indeed, the conditional expectations of distinct products given $X,Z=z$ are polynomials in the entries of $X$, by independence and the conditional means. Thus their values on the support follow from their almost everywhere values. We assume here that all coefficient moments used in these products are finite. Conversely, if a required polynomial lies outside that span, the finite evaluation argument in \S\,S7.5 annihilates the pattern probabilities for all supported $X$ at once. In the two-point submodel each bound $y_{\max,i}$ can depend on $w_i$, for example $y_{\max,i}=b_{\max}\|w_i\|$ for a bounded set of coefficients with norms less than $b_{\max}$. This leaves the mixing distribution of $b$ independent of $X$ given $z$.

For rows independent and identically distributed given $Z$ with $\Omega_{w,z}=\E(w_iw_i^\tp\mid Z=z)$ finite and positive definite, put $T_i^X=\Omega_{w,z}^{-1}w_iY_i$. Conditional on the state, a product of entries from distinct $T_i^X$ has mean equal to the corresponding product of entries of $\Omega_{w,z}^{-1}w_iw_i^\tp b$. Averaging the rows given $b,Z=z$ gives the corresponding monomial in $b$. This uses absolute integrability of the products, or the same calculation with a bounded truncation of $w_i$ in the instrument and the corresponding truncated $\Omega_{w,z}$. Consequently $n=2d$ suffices for all slopes with the basis in the paper. Every polynomial in the displayed space has degree at most $n$, so $n<2d$ fails for $A^{2d}$. The lower bound uses the same two-point submodel for all $z$ with a common signed difference on the intercept coordinate. The averaging identity concerns identification. If $\Omega_{w,z}$ is estimated, inference must account for that step.

\par\smallskip\noindent\emph{From records to group totals.}
For fixed $X$ draw a partition $\mathcal P$ of the rows into labelled groups from a finite list with positive probabilities, independently of states and responses. Observe $\mathcal P$ and the group sums or, equivalently, the group means and sizes. Write $\mathcal P(i)$ for the label of row $i$. Assume that higher conditional moments are unrestricted, except for specified sets of rows with identical conditional laws and hence identical forms $\ell_i(b)$. For a homogeneous polynomial $f(b)$ of degree $k\ge1$, introduce indeterminates $z_j^\star$ for the groups and $u^*_{ij}$ for the higher moments and define
\[
 P_{\mathcal P}(z^\star)=\prod_{i=1}^n\left\{1+\ell_i(b)z^\star_{\mathcal P(i)}+
                    \sum_{j=2}^k u^*_{ij}(z^\star_{\mathcal P(i)})^j\right\}.
\]
Use the same $u^*_{ij}$ for rows required to have the same law. With moments through order $k$ absolutely integrable, $\E f(b)$ is identified exactly when $f$ is a linear combination of the coefficients of total degree $k$ in $z^\star$ over the allowed partitions, as a formal identity in $b,u^*$. The class must contain the finite-support submodel used below.

For sufficiency, substitute the $j$th conditional raw moment divided by $j!$ for $u^*_{ij}$. Each coefficient is then the conditional expectation of a product of powers of the reported sums divided by the corresponding factorials. Weight the terms by inverse partition probabilities. For necessity use responses in $\{0,\ldots,k\}$ with positive probabilities. Set $u^*_{ij}$ equal to the conditional expectation of $\binom{Y_i}{j}$. The polynomial is now the conditional probability generating function of the sums evaluated at $1+z^\star$ componentwise, so its coefficients of all degrees and the probabilities of all patterns of group sums determine each other linearly. Inverting the triangular factorial-moment transformation shows that the free higher moments vary on an open set jointly with $b$ near a constant interior mean and zero slopes. Each coefficient of total degree $l$ in $z^\star$ is homogeneous of weight $l$ when $b$ has weight one and $u^*_{ij}$ has weight $j$. If the degree $k$ representation fails, no linear combination of any coefficients represents $f$, by taking the component of weight $k$. The finite evaluation argument again produces two laws with identical reports. The same witness works for any common bounded interval of positive length by rescaling the observations and shifting the intercept. The leading homogeneous term of the transformed $f$ is a nonzero multiple of $f$, so lower powers introduced by shifting cannot restore a representation. Sections S1.1--S1.3 specialize the test to the reference groups and give the order and sign conclusions in Theorem~1.

\par\smallskip\noindent\emph{How many averages must be retained?}
Take $r=r_d(A,Z)$ and target all slopes. Suppose the analyst knows the law of $Z$ and, for a fixed vector $T$ of dimension $d_T$, only the means of $T$ weighted by arbitrary bounded functions of $Z$. The latter information is equivalent to knowing $\E(T\mid Z)$. This experiment permits arbitrary subsequent weighting but no further transformation of the individual cluster reports. Let the mixing law be unrestricted and the possible coefficients $b$ contain an open box at a set of $z$ values with the rows $r_d(A,z)^\tp$ spanning the regression space as $A,z$ vary. The smallest dimension in this experiment, whenever the required integrable unbiased statistics exist, is
\[
 d_T=2d+p(d+1).
\]
Indeed take one statistic each for $A^k$ ($1\le k\le2d$) and $A^kB_j$ ($0\le k\le d$, $1\le j\le p$), and use their conditional means and the law of $Z$ to form the equations. For necessity fix one such $z$ and let $s$ index states there. Any finitely supported signed measure at that $z$ annihilating $1,\E(T\mid s)$ preserves the observed weighted means and the law of $Z$. By the full-vector perturbation argument in \S\,S7.2 applied to each slope, it must annihilate every entry of the normal equations, since the attainable coefficient vectors have interior. These entries include all the displayed monomials. The finite evaluation argument thus places them in the span of $1,\E(T\mid s)$. They are linearly independent together with the constant on the box, which proves the lower bound. For continuous $Z$ restricted to have a density this argument applies on a common box with measurable choices of states by testing conditional row spaces on sets of positive probability. In detail, choose finitely many coefficient points where evaluation of the constant and the displayed monomials gives an invertible square matrix. At each $z$ project these evaluation columns onto the orthogonal complement of the columns of $1,\E(T\mid s)$ at those states. If $d_T$ is too small at least one projected column is nonzero on a set of positive measure. Its entries give measurable signed weights annihilating the latter columns and changing the chosen moment by the squared norm of the projection. Restrict to a bounded set of positive measure on which the absolute moments of $T$ at those states are bounded and integrate using a density there. This gives the same contradiction. This bound counts neither the statistics for variance estimation nor linkage information. In particular it puts no lower bound of seven on the number of raw group means in a quadratic regression with one slope, since the analyst can take powers of those means before averaging.

\section{Identification and estimation under restrictions on the conditional means}
\subsection{Proof of Theorem 2. Recovery at each comparison point}

\begin{proof}
Work conditionally on $Z=z$ for almost every $z$. We treat $N_0,\ldots,N_p$ as fixed. For sufficiency we can also condition on the sizes when the assumptions hold given these sizes, integrating the resulting moment matrices and right-hand sides over sizes before solving. Given $A,B,Z$, independence across points and the binomial factorial moments give, for $j\ge1$,
\[
 \E\left\{\frac{(K_0)_\ell(K_j)_t}{(N_0)_\ell(N_j)_t}\,\middle|\, A,B,Z\right\}
 =\varpi_0^\ell \varpi_j^t,\qquad 0\le \ell\le N_0,\quad 0\le t\le N_j .
\]
Here $(x)_0=1$ and $(x)_t=x(x-1)\cdots(x-t+1)$ for positive integers $t$. The first $k_0$ moments of $\varpi_0$ given $Z=z$ determine $F_z$. For each $j\ge1$ the remaining cross-moments satisfy
\[
 \E_z(\varpi_0^\ell \varpi_j)=\int \Lambda(a)^\ell M_{jz}\{\widetilde b_{jz}(a)\}\,\mathrm dF_z(a),
 \qquad \ell=0,\ldots,d .
\]
Suppose two distinct polynomials $\widetilde b_z^{(1)},\widetilde b_z^{(2)}$ yield the same integrals. Let $a_i$ be the distinct roots of $\widetilde b_z^{(1)}-\widetilde b_z^{(2)}$ at which the polynomial changes sign in the interior of the interval spanned by the support of $F_z$. Choose the sign of
\[
 \mathcal R(v)=\pm\prod_i\{v-\Lambda(a_i)\}
\]
to match the sign of $\mathcal R\{\Lambda(a)\}$ to that of $\widetilde b_z^{(1)}(a)-\widetilde b_z^{(2)}(a)$ whenever the difference is nonzero on this interval. An empty product is one. By strict monotonicity,
\[
 \mathcal R\{\Lambda(a)\}\,[M_{jz}\{\widetilde b_z^{(1)}(a)\}-M_{jz}\{\widetilde b_z^{(2)}(a)\}]\ge0 .
\]
The integrand is strictly positive with positive probability because $\widetilde b_z^{(1)}-\widetilde b_z^{(2)}$ has at most $d$ roots. Yet its integral vanishes by equality of the cross-moments since $\mathcal R$ has degree at most $d$. Thus $\widetilde b_{jz}$ is identified. For each unknown scale factor $\kappa_{jz}$, the moment $\E_z(\varpi_j^2)$ at any comparison point sharing that factor identifies it by the one-to-one assumption. Dividing $\widetilde b_{jz}$ by $\kappa_{jz}$ gives $b_{jz}$.

Since $X_{\rm c}B$ has entries $H_j-A$, the vector $v(a,z)=X_{\rm c}^{-1}\{b_*(a,z)-a\one_p\}$ is the conditional mean of $B$ given $A=a,Z=z$. Thus
\[
 \Theta=\Theta_d=\Gm_d^{-1}\E\{r_d v(A,Z)^\tp\}.
\]
Both expectations are identified by integrating first over $F_z$, then over the observed law of $Z$. The moment assumptions ensure integrability by Cauchy--Schwarz. For binary $Z$ and $r_d=(1,Z,A,ZA,A^2,\ldots,A^d)^\tp$ (ending at $ZA$ if $d=1$), positive probabilities for both categories and the support condition on $F_z$ imply $\Gm_d>0$. Indeed a linear combination vanishing almost surely must vanish identically as a polynomial in $A$ for $Z=0$ and for $Z=1$. The same reasoning works when $(1,Z^\tp)^\tp$ has nonsingular second moment and the basis consists of the corresponding main effects and products with $A$ and the common higher powers.

For example, if $H_j=b_{jz}(A)+\epsilon_{jz}$ with $\epsilon_{jz}$ independent of $A$ given $Z=z$ and of known centred law, take $\kappa_{jz}=1$ and $M_{jz}(t)=\E_z \Lambda(t+\epsilon_{jz})$. This includes logit with a normal residual of known variance. The argument needs no joint residual law at the comparison points.
\end{proof}

\subsection{Proof of Theorem 2 continued. Replication and sharp bounds}

\begin{proof}
First suppose $A=\mu+\sigma W_A$, suppressing $z$, where the law of $W_A$ is known and nondegenerate. At fixed $\sigma$ the first moment of $\Lambda(A)$ is strictly increasing in $\mu$. For two parameter pairs giving the same first moment with $\sigma_2>\sigma_1$, set $f_i(u)=\Lambda(\mu_i+\sigma_i u)$. The two linear predictors inside $\Lambda$ intersect once, at $u_*$ say. Put $c=f_1(u_*)=f_2(u_*)$. In both models $\Lambda$ is defined on $\R$. Since $f_2-f_1$ and $f_2+f_1-2c$ have the sign of $u-u_*$ away from the intersection,
\[
 \E_z\{f_2(W_A)^2-f_1(W_A)^2\}
 =\E_z[\{f_2(W_A)-f_1(W_A)\}\{f_2(W_A)+f_1(W_A)-2c\}]>0 .
\]
This establishes $k_0=2$ without assuming a density for $W_A$.

For one comparison point, say $j=1$, write $\varpi_1,\widetilde b_z,b_z,\epsilon_z,\kappa_z$ for the corresponding quantities. For probit let $\epsilon_z$ be normal with mean zero and variance $\tau_z^2$. Introduce independent standard normal variables $e_1,e_2$, independent of $(A,\epsilon_z)$, and represent a success for individual $i$ by $e_i-\epsilon_z\le b_z(A)$. Each difference has variance $1+\tau_z^2$ and their correlation is $1-\kappa_z^2$ with $\kappa_z=(1+\tau_z^2)^{-1/2}$. Let $\Phi$ and $\Phi_2(\cdot,\cdot;\rho)$ denote the univariate and bivariate standard normal distribution functions, the latter with correlation $\rho$. Hence $\E_z(\varpi_1\mid A)=\Phi\{\widetilde b_z(A)\}$ and
\[
 \E_z(\varpi_1^2)=\E_z[\Phi_2\{\widetilde b_z(A),\widetilde b_z(A);1-\kappa_z^2\}].
\]
For the standard bivariate normal density $\phi_2(x,y;\rho)$, direct differentiation gives $\partial_\rho\phi_2=\partial_x\partial_y\phi_2$. Integrating over the lower rectangle gives $\partial_\rho\Phi_2(x,y;\rho)=\phi_2(x,y;\rho)>0$ for $|\rho|<1$. The joint probability therefore decreases strictly in $\kappa_z$ at fixed $\widetilde b_z,F_z$.

For logit let $\Lambda(t)=1/(1+\exp(-t))$. The bridge density with scale factor $\kappa$ is
\[
 f_\kappa(v)=\frac{\sin(\pi\kappa)}{2\pi\{\cosh(\kappa v)+\cos(\pi\kappa)\}},
 \qquad 0<\kappa<1 .
\]
Use the identity $\int \Lambda(t+v) f_\kappa(v)\,\mathrm dv=\Lambda(\kappa t)$ of Wang \& Louis cited in \S\,7 of the main paper. Since $\Lambda'=\Lambda(1-\Lambda)$ is bounded, differentiation under the integral at $t=b_z(A)$ gives
\[
 \E_z\{\varpi_1(1-\varpi_1)\mid A\}=\kappa_z \bar\varpi_z(1-\bar\varpi_z),\qquad
 \bar\varpi_z=\Lambda\{\widetilde b_z(A)\}.
\]
The positive factor $\E_z\{\bar\varpi_z(1-\bar\varpi_z)\}$ is determined by $\widetilde b_z,F_z$. Thus
\[
 \kappa_z=\frac{\E_z(\varpi_1)-\E_z(\varpi_1^2)}{\E_z\{\bar\varpi_z(1-\bar\varpi_z)\}} .
\] The limiting case $\kappa_z=1$ corresponds to $\epsilon_z=0$. In either model part (i) applies. Only the two conditional means and the corresponding marginal second-moment identity are needed for this sufficiency argument.

\emph{Necessity for a normal intercept.} Fix a design with the same positive numbers of observations at the specified points in every cluster. Use the submodel with comparison residuals independent given $Z$ and jointly independent of $A$ given $Z$. Choose $Z$ bounded with positive definite second moment of $(1,Z^\tp)^\tp$ and take the conditional intercept law constant in $z$. In the constructions below, the conditional slope means are in the span of the regressors and their quadratic coefficients do not depend on $z$.

First suppose a comparison point $j$ has its own unknown scale factor and $N_j=1$. Replace $b_{jz}$ by $\rho_* b_{jz}$ and $\kappa_{jz}$ by $\kappa_{jz}/\rho_*$ for some $\rho_*>1$, taking the corresponding residual distribution. Conditional on $A,Z$, the single response has the same Bernoulli law since the product $\kappa_{jz}b_{jz}$ is unchanged. Its conditional independence from the other counts in this submodel implies equality of the full count laws. Taking $b_{jz}(a)=\alpha_j+\gamma_j a^2$ with $\gamma_j\ne0$ and all other conditional means constant changes the vector of quadratic coefficients by $(\rho_*-1)\gamma_j X_{\rm c}^{-1}\mathbf e_j\ne0$, with $\mathbf e_j$ the $j$th coordinate vector. If the scale factor is shared and all $N_j=1$ for $j\ge1$, apply the transformation at every comparison point. Any nonzero vector of quadratic coefficients then changes.

Next take $N_0=1$, $A$ conditionally centred normal with positive variance, and $b_{jz}(a)=\alpha_j+\gamma_j a^2$ with $\gamma=(\gamma_1,\ldots,\gamma_p)^\tp\ne0$. Given $|A|,Z$ and all comparison residuals, the sign of $A$ is symmetric. Since $\Lambda(a)+\Lambda(-a)=1$, the reference response is a fair Bernoulli variable independent of the comparison counts given $Z$. Replacing $A$ by $\rho_*A$ and $\gamma$ by $\gamma/\rho_*^2$ preserves all the $H_j$ for $j\ge1$ and the full distribution of success counts for any comparison stratum sizes, even if the comparison scale factors are known. The vector of quadratic coefficients changes from $X_{\rm c}^{-1}\gamma$ to $X_{\rm c}^{-1}\gamma/\rho_*^2$. These constructions and part (i) prove the three stated quadratic minima.

For binary $Z$ and $x_0=0,x_1=1$, suppose that both the standard deviation of the normal intercept and the comparison scale factor are unknown within each category. With stratum sizes common to both categories, $N_0,N_1\ge2$ are necessary and sufficient for the full quadratic regression, even if the coefficient of $A^2$ is common to both categories. These lower bounds concern stratum sizes. We do not claim that the six moments in \S\,S8.3 are the smallest possible set. When stratum sizes differ by category, one category can supply information missing in the other. For example, if a common $\gamma\ne0$ is identified in one category and the other has $N_0\ge2,N_1=1$, dividing the quadratic coefficient $\kappa_z\gamma$ of $\widetilde b_z$ by $\gamma$ gives the scale factor in the latter category.

\par\smallskip\noindent\emph{Higher degrees.}
For $d\ge2$, guaranteeing identification for every admissible known standardized law of the intercept requires $N_0\ge d$ in part (ii), even with arbitrarily many observations at the comparison points. Each shape is given to the analyst. To see the lower bound, take $a_0<\cdots<a_d$, let $u_i=\Lambda(a_i)$, and set
\[
 \omega_i=\left\{\prod_{l\ne i}(u_i-u_l)\right\}^{-1},\qquad
 \Pr(A=a_i\mid Z)=|\omega_i|/\sum_l|\omega_l|.
\]
Standardizing this distribution gives the known law of $W_A$. The polynomial $\mathcal P_d$ of degree at most $d$ interpolating $\mathcal P_d(a_i)=\operatorname{sign}(\omega_i)$ has degree exactly $d$ since the signs alternate. At one comparison point take the competing means $t+e \mathcal P_d(A)$ and $t-e \mathcal P_d(A)$ for fixed $e>0$. Keep all other comparison means constant and take independent residuals as above with unchanged scale factors. For any comparison count pattern the difference in its conditional probabilities given $A=a_i$ is a constant times $\operatorname{sign}(\omega_i)$ because the two means exchange places when the sign changes. The probability of any reference success count is a polynomial in $u_i$ of degree at most $N_0$. Comparing leading coefficients in Lagrange interpolation of each monomial of degree less than $d$ gives $\sum_i\omega_i u_i^l=0$ for $0\le l<d$. Thus all cell probabilities agree if $N_0<d$, although the slope regressions have different coefficients of degree $d$. The lower bounds for the comparison points follow from the same rescaling argument as above, using a nonzero degree-$d$ coefficient. The minimum totals for this uniform guarantee are therefore $d+p,d+p+1,d+2p$, respectively. For $d>2$ the construction does not assert necessity for any particular continuous shape such as the normal.
\end{proof}

\subsection{Estimation and standard errors}

\par\smallskip\noindent\emph{Estimation with discrete or continuous cluster characteristics.}
Write $F^{\rm fac}_{j\ell}=(K_j)_\ell/(N_j)_\ell$ and $F^{\rm fac}_{j0}=1$. For one cluster, stack in $S$ the reference statistics $F^{\rm fac}_{0\ell}$ for $\ell=1,\ldots,k_0$, the products $F^{\rm fac}_{0\ell}F^{\rm fac}_{j1}$ for $\ell=0,\ldots,d$ and $j=1,\ldots,p$, and one $F^{\rm fac}_{j2}$ per unknown scale factor. For quadratic adjustment in Theorem~2(ii) with one unknown factor per comparison point this gives $2+4p$ entries. The factorial moment identities make each entry unbiased for its corresponding probability moment. Recovering the regression coefficients from these moments involves a nonlinear transformation.

When $Z$ is continuous, the observed values of $Z$ may all differ. In that case we cannot estimate the conditional moments by averaging over clusters with the same value of $Z$. Specify a finite-dimensional model indexed by $\vartheta$ for the conditional law $F_z$, the comparison polynomials and the scale factors, respecting any common parameters. Write $\mu_S(z;\vartheta)$ for the resulting conditional mean of $S$. For example, in part (ii) model the location, log standard deviation, polynomial coefficients and logits of scale factors in $(0,1)$ by fixed bases in $z$. Denote the corresponding averages of $r_dr_d^\tp$ and $r_d v(A,z)^\tp$ under this model for $A\mid Z=z$ by $Q(z;\vartheta)$ and $T_B(z;\vartheta)$. Estimate $\vartheta$ by minimizing
\[
 G^{-1}\sum_{g=1}^G\|S_g-\mu_S(Z_g;\vartheta)\|^2
\]
over a compact parameter set. Evaluate $Q,T_B$ at the fitted parameter, average each over the observed $Z_g$ and solve $\bar Q\widehat\Theta=\bar T_B$ when $\bar Q$ is nonsingular, assigning any fixed value otherwise.

Suppose the clusters are independent and identically distributed, the conditional model is correct at $\vartheta_0$, and equality $\mu_S(Z;\vartheta)=\mu_S(Z;\vartheta_0)$ almost surely implies $\vartheta=\vartheta_0$. Assume $\mu_S,Q,T_B$ are measurable in $z$ and continuous in $\vartheta$ almost surely with integrable envelopes for $Q,T_B$. The entries of $S,\mu_S$ are bounded. The population objective differs from its minimum by $\E\|\mu_S(Z;\vartheta)-\mu_S(Z;\vartheta_0)\|^2$. Uniform laws of large numbers on the compact set and the unique minimum give consistency for $\vartheta_0$. Applying the same laws to $Q,T_B$ and using $\Gm_d>0$ gives consistency for $\Theta$.

For an interior $\vartheta_0$, write $J_{\rm mom}(z;\vartheta)=\partial \mu_S(z;\vartheta)/\partial\vartheta^\tp$ and let $\operatorname{vec}$ stack columns. With $\omega=(\vartheta^\tp,\operatorname{vec}(\Theta)^\tp)^\tp$ form
\[
 \varphi(S,Z;\omega)=
 \begin{pmatrix}
 J_{\rm mom}(Z;\vartheta)^\tp\{S-\mu_S(Z;\vartheta)\}\\
 \operatorname{vec}\{T_B(Z;\vartheta)-Q(Z;\vartheta)\Theta\}
 \end{pmatrix}.
\]
Assume $\varphi$ has a continuous first derivative near the truth with an integrable envelope, $\varphi$ at the truth has finite second moments and $\E(J_{\rm mom}^\tp J_{\rm mom})$ there is positive definite. The negative expected derivative $\mathcal J=-\E\{\partial\varphi(S,Z;\omega_0)/\partial\omega^\tp\}$ at the true parameter $\omega_0$ is block lower triangular with diagonal blocks $\E(J_{\rm mom}^\tp J_{\rm mom})$ and $I_p\otimes\Gm_d$. The first block follows by conditioning on $Z$ and the second by linearity. Here $I_p$ is the identity matrix of order $p$ and $\otimes$ denotes the Kronecker product. Expanding the stacked sample equations at the truth $\omega_0$ gives
\[
 \sqrt G(\hat\omega-\omega_0)
  =\mathcal J^{-1}G^{-1/2}\sum_g \varphi(S_g,Z_g;\omega_0)+o_p(1).
\]
The multivariate central limit theorem gives a centred normal limit. Estimate its covariance by the empirical covariance of the fitted contributions $\varphi(S_g,Z_g;\hat\omega)$ after premultiplying each by the inverse of the estimated $\mathcal J$. Estimate $\mathcal J$ by the negative sample mean of the derivatives at $\hat\omega$. The derivative envelope gives uniform convergence of the derivative, and also convergence in empirical mean square of the fitted contributions to those at the truth when the envelope is square integrable. We impose this latter sufficient condition for the covariance estimator. The lower block includes both the fitted conditional model and the empirical distribution of $Z$.

\par\smallskip\noindent\emph{Checking the rank condition for several slopes.}
In Theorem~2(ii), let $d\ge1$ and use the first two reference moments. At each $z$ collect in $\chi_z$ the location and scale parameters of the intercept $\mu_z,\sigma_z$, the $d+1$ coefficients of each $\widetilde b_{jz}$ and the $q_\kappa$ unknown comparison scale factors, counting each shared parameter once. Write $s_z(\chi_z)$ for the vector of $2+p(d+1)+q_\kappa$ conditional moments. Assume finite absolute moments of $W_A$ through order $2d$ and unknown comparison scale factors in $(0,1)$. The Jacobian of $s_z$ is block lower triangular. Bounded derivatives of the inverse link $\Lambda$ and the moment bound permit differentiation under the integral. In the probit formula the correlation stays in a compact subinterval of $(-1,1)$ locally at an unknown scale factor.

The determinant of the reference block with respect to $\mu_z,\sigma_z$ is
\[
 2\{\E_z \Lambda'(A)\}^2\,\mathrm{cov}_w\{W_A,\Lambda(A)\}>0,
 \qquad w=\Lambda'(A)/\E_z \Lambda'(A).
\]
The covariance under the weighted law is positive by strict monotonicity of $\Lambda(\mu_z+\sigma_z W_A)$ in the nondegenerate $W_A$. The block for the coefficients of $\widetilde b_{jz}$ is
\[
 \left[\E_z\{\varpi_0^i \Lambda'(\widetilde b_{jz}(A))A^l\}\right]_{i,l=0}^d .
\]
A nonzero null vector would give a nonzero polynomial $\mathcal P$ of degree at most $d$ with $\Lambda'(\widetilde b_{jz}(A))\mathcal P(A)$ orthogonal to $1,\varpi_0,\ldots,\varpi_0^d$. The sign argument of \S\,S8.1 rules this out since $\Lambda'>0$ and $F_z$ has at least $d+1$ support points. For each unknown scale factor choose one replicated comparison point $j$ with that factor. Holding $F_z,\widetilde b_{jz}$ fixed, the corresponding diagonal entry of the last block, in the notation of \S\,S8.2 with the point index suppressed, is
\[
 -2\kappa_z\E_z[\phi_2\{\widetilde b_z(A),\widetilde b_z(A);1-\kappa_z^2\}]
 \quad\hbox{or}\quad -\E_z\{\bar\varpi_z(1-\bar\varpi_z)\}
\]
for probit or logit, respectively. Both are negative. The off-diagonal entries in this block vanish. Thus the Jacobian is nonsingular, including when all comparison scale factors are known and the last block is absent.

For a differentiable parametrization $\chi_z(\vartheta)$ we have
\[
 J_{\rm mom}(z;\vartheta)=\frac{\partial s_z(\chi_z)}{\partial\chi_z^\tp}
              \frac{\partial\chi_z(\vartheta)}{\partial\vartheta^\tp}.
\]
The left factor is nonsingular and $\mathbf u^\tp\E(J_{\rm mom}^\tp J_{\rm mom})\mathbf u=\E\|J_{\rm mom}\mathbf u\|^2$. Thus, whenever finite, $\E(J_{\rm mom}^\tp J_{\rm mom})$ is positive definite if and only if the only constant vector $\mathbf u$ satisfying $(\partial\chi_Z/\partial\vartheta^\tp)\mathbf u=0$ almost surely is $\mathbf u=0$. The criterion checks local rank. Global identification in the consistency argument follows from Theorem~2 when equality of $\chi_Z(\vartheta)$ almost surely implies equality of $\vartheta$. Section S5.2 verifies both properties with nine conditional moments and 16 parameters.

\par\smallskip\noindent\emph{The six moments for two strata.}
For binary $Z$, take $x_0=0,x_1=1$, $d=2$ and one unknown comparison scale factor per category. Put $N_0=N,N_1=M$, both at least two. In each category $z$ form
\[
 S=(F^{\rm fac}_{01},F^{\rm fac}_{02},F^{\rm fac}_{11},F^{\rm fac}_{01}F^{\rm fac}_{11},F^{\rm fac}_{02}F^{\rm fac}_{11},F^{\rm fac}_{12})^\tp .
\]
Conditionally on $(A,H,Z)$, with $H=H_1$, its expectation is $(\varpi_0,\varpi_0^2,\varpi_1,\varpi_0\varpi_1,\varpi_0^2\varpi_1,\varpi_1^2)^\tp$. Write $\widetilde b_z(a)=\sum_{j=0}^2 c_{jz}a^j$ and $\vartheta_z=(\mu_z,\sigma_z,c_{0z},c_{1z},c_{2z},\kappa_z)^\tp$. Estimate each category separately, allowing the two quadratic coefficients to differ at this stage. Let $\bar S_z$ be the mean of $S$ over the $G_z$ clusters with $Z=z$. Minimize $\|\bar S_z-s_z(\vartheta)\|^2$ over a compact parameter set containing $\vartheta_z$. If both category probabilities are positive, $G_z$ diverges almost surely under independent, identically distributed sampling. The consistency argument above applies separately to each category, including under part (i) whenever the compact parametrization is identified and the moment map and target are continuous.

At an interior parameter under part (ii), the preceding rank calculation gives a nonsingular Jacobian $J_{{\rm mom},z}$ of $s_z$ at $\vartheta_z$. The inverse function theorem gives a local exact solution with probability tending to one, and consistency places the minimizer there. Thus
\[
 G_z^{1/2}(\hat\vartheta_z-\vartheta_z)
 =J_{{\rm mom},z}^{-1}G_z^{1/2}\{\bar S_z-s_z(\vartheta_z)\}+o_p(1).
\]
The central limit theorem conditional on the categories gives a centred normal limit with covariance $J_{{\rm mom},z}^{-1}\V(S\mid Z=z)(J_{{\rm mom},z}^{-1})^\tp$. The same argument applies to independent samples of prespecified sizes $G_z\to\infty$ from the respective conditional laws. Estimate this limiting covariance by plugging in $\hat\vartheta_z$ and the sample covariance of $S$. For a common quadratic term, the category intercept and linear coefficient for $B$ are $c_{0z}/\kappa_z$ and $c_{1z}/\kappa_z-1$. Differences between categories give $\delta,\eta$. The two estimates of $c_{2z}/\kappa_z$ may be averaged. These functions have standard errors by the delta method using independent category samples. If the quadratic coefficients differ, project the fitted $b_z(A)-A$ as in the main paper, including the category proportions in the delta method when estimated.

For $N=M=2$ the six averages and category counts suffice for model-based standard errors. Write $F_{\rm cell}$ for the matrix whose columns are the nine values of $S$ indexed by the count pair and $\hat\pi$ for the fitted cell probabilities in a category. Use
$F_{\rm cell}\{\operatorname{diag}(\hat\pi)-\hat\pi\hat\pi^\tp\}F_{\rm cell}^\tp$
for the covariance of $S$. For the empirical covariance, adding the averages of $F^{\rm fac}_{01}F^{\rm fac}_{12}$ and $F^{\rm fac}_{02}F^{\rm fac}_{12}$ determines all nine empirical cell proportions. Indeed, together with the constant these nine functions span the tensor product of the two univariate factorial bases on $\{0,1,2\}$.

\subsection{Two normal specifications}

For related results see \citet{frederic} on logitnormal moments, \citet{price} on Gaussian differentiation and \citet{jin} on quadratic regression with ordinal indicators.

\emph{Joint normality.} Suppose $(A,H)$ is nonsingular bivariate normal within category, with standard deviations $\sigma_A,\sigma_H$ and correlation $\rho$. Under either link, the first two marginal moments of each probability identify the normal means and standard deviations by \S\,S8.2. Applying the normal density identity there and integrating by parts twice gives
\[
 \frac{\partial}{\partial\rho}\E_z\{\Lambda(A)\Lambda(H)\}
 =\sigma_A\sigma_H\E_z\{\Lambda'(A)\Lambda'(H)\}>0 .
\]
The inverse links and their first derivatives are bounded, so the boundary terms vanish. The remaining moment $\E_z(\varpi_0\varpi_1)$ identifies $\rho$. Thus four marginal moments and this cross-moment suffice. The extra moment $\E_z(\varpi_0^2\varpi_1)$ used for quadratic adjustment can be omitted here. The linear coefficient for $B$ on $A$ is $\rho\sigma_H/\sigma_A-1$ and the quadratic coefficient is zero.

\emph{Logit with a normal residual.} For $H=b_z(A)+\tau W_H$, where $W_H$ is standard normal independent of $A$ and $\tau>0$ is unknown, the bridge identity no longer applies. With the intercept model of Theorem~2(ii) and constant $b_z(a)=t$ the six moments of \S\,S8.3 give local identification. Indeed, hold the reference distribution fixed. The three cross-moments have a nonsingular Jacobian with respect to the polynomial coefficients by the middle-block argument with $\Lambda'$ replaced by $\E \Lambda'(t+\tau W_H)>0$. As $\tau$ varies, adjusting only $t$ to keep $\E \Lambda(t+\tau W_H)$ fixed preserves all three cross-moments. This is the unique local adjustment by the implicit function theorem. Along this path the derivative of $\E\{\Lambda(t+\tau W_H)^2\}$ with respect to $\tau$ is strictly positive by the weighted covariance calculation in \S\,S8.3, with $W_H$ in place of $W_A$. The full Jacobian is therefore nonsingular, and remains so in a neighbourhood containing nonzero quadratic coefficients. This argument is local and leaves global identification for an arbitrary quadratic unresolved.

\section{Regression from binary responses at assigned thresholds}
\subsection{Recovering the powers}

Use the measurement model of \S\,7.4 of the main paper and set $H=A+B$. For $\zeta=A$ or $H$, the success probability given $\zeta,T$ is $\Lambda(\zeta-\lambda T)$ by symmetry. The common threshold scale $\lambda>0$ converts thresholds to the units of the reading. With binary $Z$, suppose $\E(|A|^{2d}+H^2)<\infty$ and $\Gm_d>0$. The same sufficient construction applies to vector $Z$ when all products entering the estimating equations, including the weights in $Z$, are absolutely integrable and $\Gm_d>0$. Put $\mathcal A_0(x)=1$ and for $j\ge1$ define
\[
 \mathcal A_j(x)=x^j-\sum_{k=0}^{j-1}\binom jk \E(\varepsilon^{j-k})\mathcal A_k(x).
\]
Induction using the binomial expansion gives $\E\{\mathcal A_j(\zeta+\varepsilon)\}=\zeta^j$. Write $Y^*=\zeta+\varepsilon$. Given $Y^*$ and $\zeta$, the two indicators in $\mathcal W_j$ differ only between 0 and $Y^*/\lambda$. Their difference has the sign of $Y^*$ there. Consequently
\[
 \E(\mathcal W_j\mid Y^*,\zeta)=\mathcal A_j(0)+\int_0^{Y^*/\lambda}\lambda \mathcal A'_j(\lambda t)\,\mathrm dt=\mathcal A_j(Y^*).
\]
The corresponding absolute integral is at most a constant times $1+|Y^*|^j$. Hence $\E(\mathcal W_j\mid \zeta)=\zeta^j$. The first absolute moments of the reference statistics through order $2d$, of the first-order comparison statistic and of their required products exist under $\E(|A|^{2d}+H^2)<\infty$. For the products use conditional independence across strata and the Cauchy--Schwarz inequality for $|A|^j|H|$ with $j\le d$. A common threshold within a stratum allows $Y$ to be replaced by the proportion positive there, by linearity. The calculation uses positivity of $f_T$ on the entire real line. For known threshold scale, inserting the reference $\mathcal W_j$ through order $2d$ and its products for $0\le j\le d$ with the independent comparison statistic $\mathcal W_1$ conditional on $(A,H,Z)$ recovers the normal equations for $H$. Subtracting the coefficient vector for $A$ gives the target for $B$. The law of large numbers and continuity of matrix inversion give consistency as the number of independent, identically distributed clusters grows. For a vector $Z$, the same argument applies provided the entries after multiplication by the required functions of $Z$ are absolutely integrable.

\subsection{Estimating the common threshold scale}

For two individuals in a stratum with shared threshold $T=t$, let $K$ be the number of successes in the pair. Put $\varpi(t)=\Lambda(\zeta-\lambda t)$ and $\mathcal U_{\rm s}=K(2-K)/\{2f_T(T)\}$. Conditional on $T=t,\zeta$ the disagreement probability is $2\varpi(t)(1-\varpi(t))$. Thus
\[
 \E(\mathcal U_{\rm s}\mid \zeta)=\int_{\R} \varpi(t)(1-\varpi(t))\,\mathrm dt=C_\Lambda/\lambda,\qquad
 C_\Lambda=\int_{\R} \Lambda(x)\{1-\Lambda(x)\}\,\mathrm dx .
\]
For the logistic distribution the integrand in $C_\Lambda$ equals $\Lambda'(x)$. For independent standard normal variables $e,e'$ it equals $\Pr(e\le x<e')$ in the probit case. Integrating gives $\E\{\max(e'-e,0)\}=1/\sqrt{\pi}$ since $e'-e$ is normal with variance 2.

Alternatively, assign independent thresholds $T_1,T_2$ to the pair. Subtracting the two latent readings removes their common location $\zeta$. Their mean squared difference in threshold units then identifies $\lambda$. To recover it from the binary responses $Y_1,Y_2$, define
\[
 \mathcal B_{ji}=\frac{jT_i^{j-1}}{f_T(T_i)}\{Y_i-\one(T_i\le0)\},\quad j,i=1,2,\qquad
 \mathcal U_{\rm i}=\mathcal B_{21}+\mathcal B_{22}-2\mathcal B_{11}\mathcal B_{12}.
\]
Integrating over $T_i$ given $\zeta,\varepsilon_i$ yields $(\zeta+\varepsilon_i)^j/\lambda^j$ for $\mathcal B_{ji}$. Independence of the two thresholds gives $\E(\mathcal U_{\rm i}\mid \zeta)=\E\{(\varepsilon_1-\varepsilon_2)^2\}/\lambda^2=2\V(\varepsilon)/\lambda^2$. For either assignment of thresholds, average the two values of $\mathcal W_j$ to estimate $\zeta^j$ in the stratum with two individuals.

Let $\mathcal U$ denote the statistic $\mathcal U_{\rm s}$ for shared thresholds or $\mathcal U_{\rm i}$ for independent thresholds and set $\mathcal M(\lambda)=\E \mathcal U$. We estimate $\lambda$ by $\mathcal M^{-1}(\overline{\mathcal U})$, where $\overline{\mathcal U}$ is the sample mean of $\mathcal U$. We assign a fixed positive value if $\overline{\mathcal U}\le0$, an event of probability tending to zero. A growing representative subsample of clusters with replicate measurements suffices for consistent estimation of the common threshold scale, possibly at a different rate.

\subsection{One observation per stratum with unknown threshold scale}

Even with the same joint distribution of the two thresholds, the two binary responses and $Z$, the coefficient of $A$ in the projection of $B$ can have either sign. Take $\lambda_1=1,\lambda_2=2$ and let $Z$ be Bernoulli with probability $1/2$. Independently of $Z$, draw a centred normal variable $\mathcal G_0$ with variance $\V(\varepsilon)$. Put $\mathcal G_1=3\mathcal G_0/2+Z$. Let $E,E'$ be independent vectors each containing two independent errors with distribution function $\Lambda$, independent of $(\mathcal G_0,Z)$ and the thresholds. In population $i=1,2$ set
\[
 (A_i,H_i)=\lambda_i\{(\mathcal G_0,\mathcal G_1)+E'/\lambda_{3-i}\}.
\]
With one individual per stratum the responses compare the two thresholds with the coordinates of
\[
 (A_i,H_i)/\lambda_i+E/\lambda_i
       =(\mathcal G_0,\mathcal G_1)+E'/\lambda_{3-i}+E/\lambda_i.
\]
Exchanging $E,E'$ preserves the joint distribution with $Z$ and the thresholds. Thus the observable laws agree. Within either category, $(A_i,H_i-\lambda_i Z)$ is centrally symmetric with the same distribution in both categories. Since $A_i$ has a positive density on $\R$, the quadratic regression is unique. Symmetry makes $A_i^2$ uncorrelated with $A_i$ and $H_i-\lambda_i Z$ within categories. Hence the coefficients of $A_i^2$ and $ZA_i$ both vanish in the projection of $H_i-A_i$. The coefficients of $Z$ and $A_i$ in this projection are
\[
 \delta^{(i)}=\lambda_i,\qquad
 \beta^{(i)}=\frac{\E\{A_i(H_i-\lambda_i Z)\}}{\E(A_i^2)}-1
        =\frac{3/2}{1+\lambda_{3-i}^{-2}}-1.
\]
This gives $\beta^{(1)}=1/5$ and $\beta^{(2)}=-1/4$. The construction requires no polynomial restriction on the true conditional mean.

\subsection{Aggregate inference}

Use the basis $r_d$ of \S\,2.1 for scalar or vector $Z$. Denote the estimates of $r_dr_d^\tp,r_dH$ by $Q(\lambda),t_H(\lambda)$, respectively. Replace $A^j$ by the reference $\mathcal W_j$ and $H$ by the comparison $\mathcal W_1$. With these substitutions, the entries of both $Q(\lambda)$ and $t_H(\lambda)$ are polynomials in $\lambda$. Include the observed weights in $Z$ when forming the polynomial coefficients. The number of clusters, sums of these coefficients and the sum of $\mathcal U$ suffice for point estimation. With categorical $Z$ one can instead sum the unweighted coefficients by category. For standard errors also retain sums of all pairwise products of the coefficients and $\mathcal U$ within clusters, including squares.

For independent, identically distributed clusters with replication in each, put $\psi(\lambda)=t_H(\lambda)-Q(\lambda)(\theta_d+\mathbf e_A)$, with $\mathbf e_A$ selecting $A$ in $r_d$. Use a dot for differentiation in $\lambda$ holding $\theta_d$ fixed. When the polynomial coefficients and $\mathcal U$ have finite second moments, the law of large numbers and continuity of inversion imply consistency. The multivariate central limit theorem and differentiation of the two sample equations yield the cluster influence function
\[
 \Gm_d^{-1}\left[
   \psi(\lambda)+\E\{\dot\psi(\lambda)\}
        \frac{\mathcal U-\mathcal M(\lambda)}{\mathcal M'(\lambda)}\right].
\]
Indeed $\mathcal M'(\lambda)\ne0$ and $\E Q(\lambda)=\Gm_d>0$. With known threshold scale omit the second term. The empirical covariance of the estimated influence functions divided by the number of clusters consistently estimates the first-order covariance.

To verify the moment conditions for bounded $Z$, take $f_T(t)=1/\{\pi(1+t^2)\}$. Conditional on $Y^*,\zeta$ the second moment of $\mathcal W_j-\mathcal A_j(0)$ for $j\ge1$ is
\[
 \int_{\min(0,Y^*/\lambda)}^{\max(0,Y^*/\lambda)}
       \frac{\lambda^2 \mathcal A'_j(\lambda t)^2}{f_T(t)}\,\mathrm dt
 \le C_j(1+|Y^*|^{2j+1}),
\]
where the finite constant $C_j$ may depend on $\lambda$. The same bound holds for each polynomial coefficient, by applying it to each monomial separately. Products across strata therefore require at most $\E\{(1+|A|^{2d+1})(1+|H|^3)\}<\infty$. For independent replicates the bound for $\mathcal B_{11}\mathcal B_{12}$ requires at most a sixth absolute moment of $\zeta$. For common thresholds,
\[
 \E(\mathcal U_{\rm s}^2\mid \zeta)=\tfrac12\int_{\R}\varpi(t)(1-\varpi(t))/f_T(t)\,\mathrm dt
       \le C_{\rm s}(1+\zeta^2)
\]
for a finite constant $C_{\rm s}$, by changing variables to $\zeta-\lambda t$ and using the tails of $\Lambda$. Thus finite absolute moments of $A,H$ of order $\max(4d+1,2d+4)$ suffice, by H\"older's inequality. In particular, ninth absolute moments suffice for the quadratic model. For unbounded $Z$, a sufficient condition is
\[
 \E\bigl[(1+\|Z\|^4)(1+|A|^l+|H|^l)\bigr]<\infty,\qquad l=\max(4d+1,2d+4),
\]
since $Z$ enters the coefficients to degree at most two and the preceding bounds hold conditionally on $A,H,Z$.

\section{Estimation with serially correlated measurements}
\subsection{Recovery from successive conditional means}

Use two strata and the degree-$d$ basis $r_d$ in \S\,2.1, $d\ge1$, with scalar or vector $Z$. Let $\mathbf e_A$ select $A$ in $r_d$. The measurement schedule specifies the times of observation and the stratum at each time. The cluster state $s_{\rm ser}$ includes this schedule, $Z$, $A$ and the comparison means $H_1,\ldots,H_M$. Write $H=M^{-1}\sum_h H_h$ and $B=H-A$. For any list $W$ let $V_j(W)$ average products of $j$ distinct entries, as in (7) of the main paper, with $V_0=1$. The following result allows serial dependence within a cluster. With unbounded $Z$, require absolute integrability also after multiplying by the corresponding functions of $Z$ in the equations.

\begin{theorem}\label{serialgeneral}
Suppose the following ordered lists are computable from a cluster record, with positions fixed by the schedule. Each conditional mean below is given $s_{\rm ser}$ and the preceding entries of that list. The lists may overlap and need not be independent.

\noindent (i) A list $W$ contains at least $2d$ entries, each with conditional mean $A$.

\noindent (ii) For each $h$, a list consists of one entry $C_h^{\rm cmp}$ with conditional mean $H_h-\zeta_h A$ and at least $d$ other entries, each with conditional mean $A$. The schedule may place $C_h^{\rm cmp}$ anywhere in the list. Removing it gives $R_h$. The coefficient $\zeta_h$ may depend on $Z$ and the schedule. We call the coefficients $\zeta_h$ and those used to adjust for serial dependence in forming the lists, such as $\rho_Z$ in \S\,S10.2, the serial coefficients. Initially take them as known.

Assume all products used and their subproducts are integrable. When lengths vary, also assume integrability of the averages of absolute products, including the weighted terms. Put
\[
 U_j=V_j(W)\quad(0\le j\le 2d),\qquad
 T_j=M^{-1}\sum_{h=1}^M\{C_h^{\rm cmp} V_j(R_h)+\zeta_h U_{j+1}\}\quad(0\le j\le d).
\]
Then $\E(U_j\mid s_{\rm ser})=A^j$ and $\E(T_j\mid s_{\rm ser})=A^j H$ over the respective ranges. Replacing $A^j$ in $r_dr_d^\tp$ by $U_j$ and $A^jH$ in $r_dH$ by $T_j$ gives $Q,t$. For independent identically distributed clusters with $\Gm_d>0$, $\bar Q^{-1}\bar t-\mathbf e_A$ converges in probability to $\theta_d$ as $G$ grows, even with finite cluster sizes. Consistency also holds for consistently estimated serial coefficients if $Q,t$ are continuous at the truth with integrable local envelopes.
\end{theorem}

\begin{proof}
Take the lists at the true values of any serial coefficients. For the product identities condition on $s_{\rm ser}$. The lengths, positions and coefficients are then fixed. For an ordered list $X_1,\ldots,X_{n_{\rm list}}$ of length $n_{\rm list}$ let $\mu_\ell$ denote the stipulated mean of $X_\ell$ given $s_{\rm ser}$ and $X_1,\ldots,X_{\ell-1}$. Each $\mu_\ell$ is a function of $s_{\rm ser}$. For $i_1<\cdots<i_k$, conditioning first through position $i_k-1$ gives
\[
 \E\left(\prod_{j=1}^k X_{i_j}\,\bigg|\,s_{\rm ser}\right)
 =\mu_{i_k}\E\left(\prod_{j=1}^{k-1} X_{i_j}\,\bigg|\,s_{\rm ser}\right)
 =\prod_{j=1}^k\mu_{i_j}
\]
by induction. The indices refer to positions, so factors may use overlapping observations. Averaging in the first list gives $\E(U_j\mid s_{\rm ser})=A^j$. Apply the identity in the second list to sets containing the position of $C_h^{\rm cmp}$ and $j$ other positions. As $j+1\le d+1\le2d$,
\[
 \E\{C_h^{\rm cmp} V_j(R_h)+\zeta_h U_{j+1}\mid s_{\rm ser}\}
 =(H_h-\zeta_h A)A^j+\zeta_h A^{j+1}=A^j H_h .
\]
Averaging over $h$ gives the assertion for $T_j$. When list lengths vary we require the averages of the absolute products to be integrable. No independence between lists is required.

Write entry $\ell$ of $r_d$ as $r_{d,\ell}=z_\ell A^{j_\ell}$, where $z_\ell$ is 1 or a component of $Z$. Set
\[
 Q_{\ell i}=z_\ell z_i U_{j_\ell+j_i},\quad
 t_\ell=z_\ell T_{j_\ell},\quad
 \psi(\theta_d)=t-Q(\theta_d+\mathbf e_A).
\]
The conditional means of $Q,t$ are $r_dr_d^\tp,r_dH$, respectively. Since $H=B+A$, the law of large numbers and continuity of inversion at $\Gm_d>0$ give $\bar Q^{-1}\bar t-\mathbf e_A\to\theta_d$ in probability. Proposition~1(i) gives the limiting distribution for known coefficients under its second moment condition. The consistency assertion for estimated serial coefficients follows from the local envelope argument in \S\,S10.4.
\end{proof}

More generally, suppose a schedule specifies ordered transformed measurements $W_i$ with conditional means $w_i^\tp b$ given the state and the past, where the rows $w_i^\tp$ are determined by the state and observed covariate design. The same induction gives the products of distinct linear forms used in \S\,4.1. Every recoverable polynomial in the span of these products therefore has the same conditional correction, provided the weighted products are integrable. This sufficiency argument does not assert necessity under a restricted dependence model. Products from separate lists require a valid common order or an additional conditional moment restriction.

The same product identities follow from a finite set of conditional moment restrictions for each schedule. In the first list it suffices that, given $s_{\rm ser}$, $X_\ell-\mu_\ell$ be orthogonal to every product of at most $2d-1$ distinct earlier entries, including the empty product. In each comparison list the corresponding bound is $d$. For linear transformations of the observed history it suffices to impose these restrictions on polynomials of that history up to the corresponding degrees. A restriction on covariances alone does not in general give the higher moments.

\subsection{Seven consecutive days}

Consider a complete record of five weekdays and two weekend days, starting on any day of the week. Order the measurements as recorded, without joining the ends. Given $s_{\rm ser}$ each weekday has mean $A$, Saturday and Sunday have respective means $H_1,H_2$, and $H=(H_1+H_2)/2$. The regression therefore describes how the mean change at weekends varies with $Z$ and $A$. All assumptions refer to the population retained for analysis, including any requirement for complete records.

Let $\mathcal F_\ell=\sigma(s_{\rm ser},Y_1,\ldots,Y_\ell)$. For consecutive weekdays assume the conditional mean equation of \S\,4.5 of the main paper,
\[
 \E(Y_\ell-A\mid\mathcal F_{\ell-1})=\rho_Z(Y_{\ell-1}-A),
\]
with $|1-\rho_Z|$ bounded away from zero. The first entry of $W$ is the first recorded weekday count. For every weekday $\ell$ immediately preceded by a weekday, append $(Y_\ell-\rho_ZY_{\ell-1})/(1-\rho_Z)$ in recording order. If the weekdays form $n_{\rm run}$ runs of consecutive days, the list has $1+5-n_{\rm run}$ entries. Since $n_{\rm run}$ is one or two, there are always at least four. The first weekday of a second run does not enter as a separate factor.

Let $t_h$ be the position of weekend day $h$. When Friday at position $F$ precedes $t_h$, assume
\[
 \E(Y_{t_h}-H_h\mid\mathcal F_F)=\zeta_{hZ}(Y_F-A).
\]
Insert $C_h^{\rm cmp}=Y_{t_h}-\zeta_{hZ}Y_F$ in $W$ at its chronological position and use $\zeta_h=\zeta_{hZ}$. All earlier entries are measurable at $F$, and all later entries have mean $A$ given their full past. This verifies (ii) with $R_h=W$. Each such conditional mean uses the history through Friday, even for Sunday. The two coefficients may differ. No equation for the transition from Saturday to Sunday is needed.

Otherwise $t_h$ precedes the first weekday. Take $C_h^{\rm cmp}=Y_{t_h}$, $\zeta_h=0$ and follow $C_h^{\rm cmp}$ by all entries of $W$ except the first. The raw first weekday need not have mean $A$ given this weekend count. The remaining entries do, successively, and there are at least three. This verifies (ii) without modelling the transition from Sunday to Monday. Thus $d=2$ is feasible for all seven starting days.

For example, for a Wednesday start the four entries of $W$ are Wednesday's count and the adjusted counts for Thursday, Friday and Tuesday. In a product containing Sunday's $C_h^{\rm cmp}$, first integrate out Tuesday's adjusted count if present. The remaining weekday factors are then known on Friday. This explains why the Sunday equation conditions only through Friday.

\subsection{Estimating the serial coefficients from short records}

Suppose $\rho_z,\zeta_{1z},\zeta_{2z}$ are common across schedules conditional on $Z=z$. For three consecutive weekdays let $\ell$ be the middle day, $t_{\rm tar}=\ell+1$ and $\omega_{\rm ser}=\rho_z$. For a weekend day take $\ell=F$, $t_{\rm tar}=t_h>F$ and $\omega_{\rm ser}=\zeta_{hz}$, requiring Thursday immediately before Friday. For $\Delta Y_\ell=Y_\ell-Y_{\ell-1}$ and any constant $a_0$,
\[
 \E\{\Delta Y_\ell(Y_{t_{\rm tar}}-a_0)\mid s_{\rm ser}\}
 =\omega_{\rm ser}\,\E\{\Delta Y_\ell(Y_\ell-a_0)\mid s_{\rm ser}\}.
\]
Indeed $\Delta Y_\ell$ is known at $\ell$ and has mean zero given $s_{\rm ser}$. The conditional mean of $Y_{t_{\rm tar}}-\omega_{\rm ser} Y_\ell$ at $\ell$ is $(1-\omega_{\rm ser})A$ or $H_h-\omega_{\rm ser} A$, both functions of $s_{\rm ser}$.

For each conditional mean equation average the products $\Delta Y_\ell(Y_{t_{\rm tar}}-a_0)$ and $\Delta Y_\ell(Y_\ell-a_0)$ separately over eligible positions within a cluster, calling the results $P_*,D_*$ and setting both to zero for an ineligible schedule. For categorical $Z$, if $\E\{\one(Z=z)D_*\}\ne0$ and the products are integrable, the ratio of category totals of $P_*$ and $D_*$ consistently estimates $\omega_{\rm ser}$. A Friday start permits both weekend adjustments but lacks the preceding Thursday. The common coefficients can be estimated from eligible schedules without lengthening individual records.

For continuous or multivariate $Z$, suppose a serial coefficient has the form $\omega_{\rm ser}(Z)=\phi(Z)^\tp\beta_{\rm ser}$ for a specified vector of functions $\phi$. The conditional identity gives
\[
 \E\bigl[\phi(Z)\{P_*-D_*\phi(Z)^\tp\beta_{\rm ser}\}\bigr]=0,\qquad
 \hat\beta_{\rm ser}=\left\{\sum_g D_{*g}\phi(Z_g)\phi(Z_g)^\tp\right\}^{-1}
               \sum_g \phi(Z_g)P_{*g}.
\]
For independent, identically distributed clusters, integrability of these summands and nonsingularity of $\E\{D_*\phi(Z)\phi(Z)^\tp\}$ give consistency by the law of large numbers. Assign a fixed value on singular samples. Category indicators recover the preceding ratios. Each equation may have its own basis. For each conditional mean equation the weighted population matrix must be nonsingular among eligible clusters. Their schedules need not differ.

\subsection{Inference and storage}

Let $\vartheta^{\rm ser}$ collect the parameters of the conditional mean equations. Write $\varphi(\vartheta^{\rm ser})$ for a vector of estimating functions of the same dimension with mean zero at the true value $\vartheta^{\rm ser}_0$. For the linear specifications in \S\,S10.3 stack $\phi(Z)\{P_*-D_*\phi(Z)^\tp\beta_{\rm ser}\}$ across equations. For category ratios these components are $\one(Z=z)(P_*-\omega_{\rm ser} D_*)$. Suppose a consistent root $\hat\vartheta^{\rm ser}$ of $\bar\varphi(\vartheta^{\rm ser})=0$ is available. For the expansion below assume independent identically distributed clusters and continuously differentiable $Q(\vartheta^{\rm ser}),t(\vartheta^{\rm ser}),\varphi(\vartheta^{\rm ser})$ near $\vartheta^{\rm ser}_0$, with integrable local envelopes for the functions and their first derivatives. For consistency of the regression alone, continuity of $Q,t$ at $\vartheta^{\rm ser}_0$ and an integrable local envelope suffice. For either function the average difference after substitution is bounded in norm, whenever $\|\hat\vartheta^{\rm ser}-\vartheta^{\rm ser}_0\|\le\epsilon$, by the average of the supremum of its change over this ball. The latter converges to its expectation for each sufficiently small $\epsilon$, and this expectation tends to zero by dominated convergence. We assume measurability of the suprema. For the seven-day schedule with $d=2$, bounded $Z$ and bounded basis functions in \S\,S10.3, finite fourth absolute moments of the observations suffice for these envelopes. Indeed, $|1-\rho_Z|$ then stays uniformly away from zero in a sufficiently small parameter neighbourhood, and the responses enter to degree at most four.

For asymptotic normality let $Q,t,\varphi$ have finite second moments at $\vartheta^{\rm ser}_0$, and write $J_{\rm ser}=\E(\partial_{\vartheta^{\rm ser}}\varphi)$ and $J_\psi=\E(\partial_{\vartheta^{\rm ser}}\psi)$ at the truth. Suppose $J_{\rm ser}$ is nonsingular. Expanding $\bar\varphi$ and then $\bar\psi$ gives
\[
 \begin{aligned}
 \sqrt G(\hat\vartheta^{\rm ser}-\vartheta^{\rm ser}_0)&=-J_{\rm ser}^{-1}\sqrt G\,\bar\varphi(\vartheta^{\rm ser}_0)+o_p(1),\\
 \sqrt G(\hat\theta_d-\theta_d)
 &=\Gm_d^{-1}\sqrt G\,\{\bar\psi-J_\psi J_{\rm ser}^{-1}\bar\varphi\}+o_p(1),
 \end{aligned}
\]
where the functions on the right are evaluated at the truth. The joint central limit theorem gives the limiting normal law. For a consistent estimate of its covariance use the sample covariance of the estimated cluster contributions $\Gm_d^{-1}(\psi-J_\psi J_{\rm ser}^{-1}\varphi)$, replacing expectations by averages and parameters by estimates. For this last step assume also square-integrable local envelopes for $Q,t,\varphi$, as provided by finite eighth absolute moments in the same bounded-covariate example with $d=2$.

The data holder can calculate both product averages locally and sum the weighted terms in \S\,S10.3 after linkage to $Z$. Once the coefficients are available, the holder can return the sums of $Q,t$ and the derivatives, followed by sums of outer products of the fitted contributions. If the records have to be discarded before linkage, the seven-day schedule allows another procedure. Multiply $U_j$ by $(1-\rho_Z)^j$ and $T_j$ by $(1-\rho_Z)^{j+1}$. Both are polynomials in the serial coefficients. Store their coefficients, $P_*,D_*$ for each conditional mean equation and a linkage key for each cluster. This permits later evaluation, including differentiation, without the original time series. Such summaries can still disclose individual measurements.

\subsection{A limit of identification under dependence at lag one}

Suppose blocks separated by at least two time steps are independent given $s_{\rm ser}$. Nonadjacent weekday pairs and nonadjacent weekday and weekend pairs then suffice for linear adjustment in the seven-day schedule. For quadratic adjustment even the full record may fail to identify the sign of the cross-level interaction $\delta+\eta a$ in weekend changes between categories at a common weekday mean $a$.

Let $Z$ be a fair binary variable. Pair consecutive weekdays from the beginning of each weekday run, leaving any last unpaired day as a singleton. Given $A,H,Z$ and a fixed schedule, take independent Bernoulli draws with probability $A$ for the pairs and singletons, using the same draw on both days of a pair. Independently take two Bernoulli draws with probability $H$ for the weekend. The blocks have the required independence. The five weekdays form one run or two runs whose lengths sum to five. Either way there are exactly three independent weekday draws.

For $Z=0$ fix $H=1/2$ and give $A$ support $0,1/4,1/2,3/4,1$ with probabilities
\[
 \{w,4(1-w),6w,4(1-w),w\}/8,\qquad 0<w<1.
\]
For $Z=1$ let $(A,H)$ take $(0,1),(1/4,0),(1/2,1)$ with equal probabilities. In category zero the first three moments of $A$ are $1/2,5/16,7/32$ for every $w$. The probability of each sequence of three draws depends only on these moments. Hence the entire observed law is constant in $w$. The regressor matrix has full column rank on the support, so $\Gm_2>0$. Solving the population equations gives
\[
 \delta=\frac{9w-10}{2(27w+2)},\qquad
 \eta=\frac{16}{27w+2},\qquad
 \delta+\eta/4=\frac{9w-2}{2(27w+2)}.
\]
The contrast at $A=1/4$ is $5/62$ for $w=1/2$ and $-7/86$ for $w=1/8$. The coefficient $\eta$ itself is positive in both populations. The value $A=1/4$ has positive mass in both categories under both laws. Thus restricting dependence to adjacent days alone does not identify the quadratic projection.

\begingroup
\small
\pdfbookmark[1]{Supplementary references}{supp.bib}

\endgroup

\begin{thebibliography}{99}
\bibitem[Ardila \& Postnikov(2010)]{ardila}
\textsc{Ardila, F. \& Postnikov, A.} (2010). Combinatorics and geometry of power ideals. \textit{Trans. Am. Math. Soc.} \textbf{362}, 4357--84.
\bibitem[Arellano \& Bonhomme(2012)]{arellano}
\textsc{Arellano, M. \& Bonhomme, S.} (2012). Identifying distributional characteristics in random coefficients panel data models. \textit{Rev. Econ. Stud.} \textbf{79}, 987--1020.
\bibitem[Brazilian Ministry of Health(2026)]{sinasc}
{[dataset]} \textsc{Brazilian Ministry of Health} (2026). Sistema de Informa\c{c}\~oes sobre Nascidos Vivos (SINASC). Public live birth files, 2017 and 2018. Accessed 26--27 December 2026. \url{https://dadosabertos.saude.gov.br/dataset/sistema-de-informacao-sobre-nascidos-vivos-sinasc}.
\bibitem[Cheng \& Schneeweiss(1998)]{cheng}
\textsc{Cheng, C.-L. \& Schneeweiss, H.} (1998).
Polynomial regression with errors in the variables. \textit{J. R. Statist. Soc. B} \textbf{60}, 189--99.
\bibitem[Curtis et al.(2013)]{curtis}
\textsc{Curtis, J. R., Back, A. L., Ford, D. W., Downey, L., Shannon, S. E., Doorenbos, A. Z., Kross, E. K., Reinke, L. F., Feemster, L. C., Edlund, B., Arnold, R. W., O'Connor, K. \& Engelberg, R. A.} (2013).
Effect of communication skills training for residents and nurse practitioners on quality of communication with patients with serious illness: a randomized trial. \textit{JAMA} \textbf{310}, 2271--81.
\bibitem[de Chaisemartin \& Deeb(2026)]{deeb}
\textsc{de Chaisemartin, C. \& Deeb, A.} (2026).
Estimating treatment-effect heterogeneity across sites, in multi-site randomized experiments with few units per site. \textit{arXiv}:2405.17254v5.
\bibitem[Glasser(1961)]{glasser}
\textsc{Glasser, G. J.} (1961). An unbiased estimator for powers of the arithmetic mean. \textit{J. R. Statist. Soc. B} \textbf{23}, 154--9.
\bibitem[Hausman et al.(1991)]{hausman}
\textsc{Hausman, J. A., Newey, W. K., Ichimura, H. \& Powell, J. L.} (1991).
Identification and estimation of polynomial errors-in-variables models. \textit{J. Economet.} \textbf{50}, 273--95.
\bibitem[Hoshino \& Bentler(2013)]{hb}
\textsc{Hoshino, T. \& Bentler, P. M.} (2013).
Bias in factor score regression and a simple solution. In \textit{Analysis of Mixed Data: Methods \& Applications}, A. R. de Leon \& K. C. Chough, eds., pp. 43--61. Boca Raton, FL: CRC Press.
\bibitem[Humberg et al.(2024)]{humberg}
\textsc{Humberg, S., Grund, S. \& Nestler, S.} (2024).
Estimating nonlinear effects of random slopes: a comparison of multilevel structural equation modeling with a two-step, a single-indicator, and a plausible values approach.
\textit{Behav. Res. Methods} \textbf{56}, 7912--38.
\bibitem[Janson(2021)]{janson}
\textsc{Janson, S.} (2021). Tensor norms on ordered normed spaces, polarization constants, and exchangeable distributions. \textit{Math. Nachr.} \textbf{294}, 1484--1522.
\bibitem[Jiao \& Han(2020)]{jiao}
\textsc{Jiao, J. \& Han, Y.} (2020). Bias correction with jackknife, bootstrap, and Taylor series. \textit{IEEE Trans. Inf. Theory} \textbf{66}, 4392--4418.
\bibitem[Kenward \& Molenberghs(2016)]{kenward}
\textsc{Kenward, M. G. \& Molenberghs, G.} (2016). A taxonomy of mixing and outcome distributions based on conjugacy and bridging. \textit{Commun. Statist. Theory Methods} \textbf{45}, 1953--68.
\bibitem[Kline \& Walters(2021)]{kline}
\textsc{Kline, P. \& Walters, C.} (2021). Reasonable doubt: experimental detection of job-level employment discrimination. \textit{Econometrica} \textbf{89}, 765--92.
\bibitem[Lai \& Liu(2026)]{lai}
\textsc{Lai, M. H. C. \& Liu, S.} (2026).
A two-stage approach to account for measurement error when using empirical Bayes estimates of random slopes. \textit{Psychol. Methods}, advance online publication, doi:10.1037/met0000838.
\bibitem[Lewbel et al.(2011)]{lewbel}
\textsc{Lewbel, A., McFadden, D. \& Linton, O.} (2011). Estimating features of a distribution from binomial data. \textit{J. Economet.} \textbf{162}, 170--88.
\bibitem[Murta et al.(2006)]{murta}
\textsc{Murta, E. F. C., Freire, G. C., Fabri, D. C. \& Fabri, R. H.} (2006).
Could elective cesarean sections influence the birth weight of full-term infants? \textit{Sao Paulo Med. J.} \textbf{124}, 313--5.
\bibitem[Nakamura(1990)]{nakamura}
\textsc{Nakamura, T.} (1990).
Corrected score function for errors-in-variables models: methodology and application to generalized linear models. \textit{Biometrika} \textbf{77}, 127--37.
\bibitem[Perrino et al.(2014)]{perrino}
\textsc{Perrino, T., Pantin, H., Prado, G., Huang, S., Brincks, A., Howe, G., Beardslee, W., Sandler, I. \& Brown, C. H.} (2014).
Preventing internalizing symptoms among Hispanic adolescents: a synthesis across Familias Unidas trials. \textit{Prev. Sci.} \textbf{15}, 917--28.
\bibitem[Shang et al.(2026)]{shang}
\textsc{Shang, H., Zang, D., Yue, Q., Ma, J., Xu, L., Ma, L., Zhao, S. \& Wang, K.} (2026).
Associations of remnant cholesterol and apolipoprotein B with kidney function decline and progression to kidney failure in hospitalized patients with type 2 diabetic kidney disease: a retrospective cohort study. \textit{BMC Nephrol.} \textbf{27}, 704.
\bibitem[Sikorska et al.(2015)]{sikorska}
\textsc{Sikorska, K., Mostafavi Montazeri, N., Uitterlinden, A., Rivadeneira, F., Eilers, P. H. C. \& Lesaffre, E.} (2015).
GWAS with longitudinal phenotypes: performance of approximate procedures. \textit{Eur. J. Hum. Genet.} \textbf{23}, 1384--91.
\bibitem[Ta(2015)]{ta}
\textsc{Ta, B. Q.} (2015). Probabilistic approach to Appell polynomials. \textit{Expo. Math.} \textbf{33}, 269--94.
\bibitem[Wang \& Louis(2003)]{wanglouis}
\textsc{Wang, Z. \& Louis, T. A.} (2003). Matching conditional and marginal shapes in binary random intercept models using a bridge distribution function. \textit{Biometrika} \textbf{90}, 765--75.
\bibitem[WASH Benefits(2026)]{washdata}
{[dataset]} \textsc{WASH Benefits} (2026). Bangladesh anthropometry analysis. File \path{washb_bangladesh_anthro.rda} in the \texttt{washb} repository. Accessed 26 December 2026. \url{https://github.com/ben-arnold/washb}.
\bibitem[Wood(1999)]{wood}
\textsc{Wood, G. R.} (1999). Binomial mixtures: geometric estimation of the mixing distribution. \textit{Ann. Statist.} \textbf{27}, 1706--21.
\end{thebibliography}

\begin{thebibliography}{99}
\bibitem[Ardila \& Postnikov(2010)]{ardilaS}
\textsc{Ardila, F. \& Postnikov, A.} (2010). Combinatorics and geometry of power ideals. \textit{Trans. Am. Math. Soc.} \textbf{362}, 4357--84.
\bibitem[Comendeiro-Maal{\o}e et al.(2020)]{echo}
\textsc{Comendeiro-Maal{\o}e, M., Estupi{\~n}{\'a}n-Romero, F., Thygesen, L. C., Mateus, C., Merlo, J., Bernal-Delgado, E. \& ECHO Consortium} (2020).
Acknowledging the role of patient heterogeneity in hospital outcome reporting: mortality after acute myocardial infarction in five European countries. \textit{PLoS ONE} \textbf{15}, e0228425.
\bibitem[Frederic \& Lad(2008)]{frederic}
\textsc{Frederic, P. \& Lad, F.} (2008). Two moments of the logitnormal distribution. \textit{Commun. Statist. Simul. Comput.} \textbf{37}, 1263--9.
\bibitem[Goda(2017)]{goda}
\textsc{Goda, T.} (2017).
Computing the variance of a conditional expectation via non-nested Monte Carlo. \textit{Oper. Res. Lett.} \textbf{45}, 63--7.
\bibitem[Jin et al.(2020)]{jin}
\textsc{Jin, S., Vegelius, J. \& Yang-Wallentin, F.} (2020). A marginal maximum likelihood approach for extended quadratic structural equation modeling with ordinal data. \textit{Struct. Equ. Model.} \textbf{27}, 864--73.
\bibitem[Luby et al.(2018)]{luby}
\textsc{Luby, S. P., Rahman, M., Arnold, B. F., Unicomb, L., Ashraf, S., Winch, P. J., Stewart, C. P., Begum, F., Hussain, F., Benjamin-Chung, J., Leontsini, E., Naser, A. M., Parvez, S. M., Hubbard, A. E., Lin, A., Nizame, F. A., Jannat, K., Ercumen, A., Ram, P. K., Das, K. K., Abedin, J., Clasen, T. F., Dewey, K. G., Fernald, L. C., Null, C., Ahmed, T. \& Colford, J. M., Jr} (2018).
Effects of water quality, sanitation, handwashing, and nutritional interventions on diarrhoea and child growth in rural Bangladesh: a cluster randomised controlled trial. \textit{Lancet Glob. Health} \textbf{6}, e302--15.
\bibitem[Luo et al.(2022)]{luo}
\textsc{Luo, C., Islam, M. N., Sheils, N. E., Buresh, J., Reps, J., Schuemie, M. J., Ryan, P. B., Edmondson, M., Duan, R., Tong, J., Marks-Anglin, A., Bian, J., Chen, Z., Duarte-Salles, T., Fern\'andez-Bertol\'in, S., Falconer, T., Kim, C., Park, R. W., Pfohl, S. R., Shah, N. H., Williams, A. E., Xu, H., Zhou, Y., Lautenbach, E., Doshi, J. A., Werner, R. M., Asch, D. A. \& Chen, Y.} (2022).
DLMM as a lossless one-shot algorithm for collaborative multi-site distributed linear mixed models. \textit{Nat. Commun.} \textbf{13}, 1678.
\bibitem[Meijer et al.(2022)]{meijer}
\textsc{Meijer, E., Spierdijk, L. \& Wansbeek, T.} (2022).
Moment conditions for the quadratic regression model with measurement error. \textit{Economet. Rev.} \textbf{41}, 749--74.
\bibitem[Miller(1974)]{miller}
\textsc{Miller, R. G.} (1974). The jackknife---a review. \textit{Biometrika} \textbf{61}, 1--15.
\bibitem[Paixao et al.(2022)]{paixao}
\textsc{Paixao, E. S., Cardim, L. L., Costa, M. C. N., Brickley, E. B., de Carvalho-Sauer, R. C. O., Carmo, E. H., Andrade, R. F. S., Rodrigues, M. S., Veiga, R. V., Costa, L. C., Moore, C. A., Fran\c{c}a, G. V. A., Smeeth, L., Rodrigues, L. C., Barreto, M. L. \& Teixeira, M. G.} (2022).
Mortality from congenital Zika syndrome --- nationwide cohort study in Brazil. \textit{New Engl. J. Med.} \textbf{386}, 757--67.
\bibitem[Papadimitropoulou et al.(2019)]{papa}
\textsc{Papadimitropoulou, K., Stijnen, T., Dekkers, O. M. \& le Cessie, S.} (2019).
One-stage random effects meta-analysis using linear mixed models for aggregate continuous outcome data. \textit{Res. Synth. Methods} \textbf{10}, 360--75.
\bibitem[Polyanskiy \& Wu(2026)]{pw}
\textsc{Polyanskiy, Y. \& Wu, Y.} (2026). Dualizing Le Cam's method for functional estimation I: general theory. \textit{Ann. Statist.} \textbf{54}, 1--24.
\bibitem[Thomas et al.(2011)]{thomas}
\textsc{Thomas, L., Stefanski, L. \& Davidian, M.} (2011).
A moment-adjusted imputation method for measurement error models. \textit{Biometrics} \textbf{67}, 1461--70.
\bibitem[Voigtlaender(2021)]{price}
\textsc{Voigtlaender, F.} (2021). A general version of Price's theorem. \textit{J. Theoret. Probab.} \textbf{34}, 1474--85.
\bibitem[Wall \& Amemiya(2000)]{wall}
\textsc{Wall, M. M. \& Amemiya, Y.} (2000).
Estimation for polynomial structural equation models. \textit{J. Am. Statist. Assoc.} \textbf{95}, 929--40.
\end{thebibliography}
\end{document}